\documentclass[aps,10pt,reprint,groupedaddress,superscriptaddress, prx, nofootinbib]{revtex4-2}

\usepackage[dvipsnames]{xcolor}
\usepackage{amssymb}
\usepackage{phfqit}
\usepackage{graphicx}
\usepackage{dcolumn}
\usepackage{bm}
\usepackage{tikz}
\usetikzlibrary{shadings, decorations.pathreplacing, arrows.meta, decorations.text, decorations.pathmorphing, decorations.markings, calc, patterns, bending}
\usepackage{pgfplots}
\pgfplotsset{compat=1.18}
\usepackage[colorlinks,bookmarks=false,citecolor=NavyBlue,urlcolor=blue]{hyperref} 
\usepackage[capitalize]{cleveref}

\definecolor{scblue}{HTML}{2A78D6}   % superconductor / exchange
\definecolor{accent}{HTML}{d51414}   % kappa
\definecolor{gradient}{HTML}{3cb41e}   % gradient
\definecolor{dotgray}{HTML}{E9E8E3}
\definecolor{inkgray}{HTML}{55554F}
\definecolor{Red}{rgb}{1,0,0}
\definecolor{Blue}{rgb}{0.5,0,0.9}
\definecolor{Green}{rgb}{0,0.5,0}
\definecolor{Magenta}{rgb}{1,0,0.56}
\definecolor{Orange}{rgb}{1,0.64,0}

\begin{document}
\preprint{APS/123-QED}

\title{\textbf{The Andreev Singlet-Triplet Qubit}}

\author{Markus Plautz}
\thanks{These authors contributed equally to this work}
\affiliation{Department of Physics, Norwegian University of Science and Technology, Trondheim, Norway}

\author{William Samuelson}
\thanks{These authors contributed equally to this work}
\affiliation{Division of Solid State Physics and NanoLund, Lund University, Lund, Sweden}

\author{Martin Leijnse}
\affiliation{Division of Solid State Physics and NanoLund, Lund University, Lund, Sweden}

\author{Jeroen Danon}
\affiliation{Department of Physics, Norwegian University of Science and Technology, Trondheim, Norway}
\date{\today}

\begin{abstract}
We propose the Andreev singlet-triplet (AST) qubit, in which two quantum dots are connected in series between superconducting leads to form a Josephson junction. As in Andreev spin qubits, the supercurrent through the junction depends on the qubit state. We show that, in the presence of spin-orbit coupling, crossed Andreev reflection via excited dot orbitals gives rise
to a phase-dependent effective field that couples the singlet and triplet states. At a fixed phase difference, the AST qubit can be operated as a conventional singlet-triplet qubit, with initialization and readout by Pauli spin blockade and electrically controlled single-qubit gates. First-order protection against slow detuning and phase noise is maintained both at the idle point and during all gate operations. For two-qubit gates, we exploit the electrical tunability of the effective field to selectively couple any pair of qubits sharing a common Josephson junction, regardless of their
separation and without changing the superconducting phase biases. The AST qubit thus combines the established operation of singlet-triplet qubits with the long-range connectivity of superconducting circuits.
\end{abstract}

\maketitle

\section{\label{sec:intro}Introduction}

Scalable quantum processors require qubits that are compact enough to be
densely integrated and yet can be connected over long distances. Spin
qubits in semiconductor quantum dots meet the first requirement~\cite{burkardSemiconductorSpinQubits2023}. Among
them, singlet-triplet qubits store quantum information in the joint spin state of
two electrons in a double quantum dot
(DQD)~\cite{levyUniversalQuantumComputation2002,pettaCoherentManipulationCoupled2005}.
They are operated by fast voltage pulses and have reached high gate
fidelities in GaAs, Si and
Ge~\cite{mauneCoherentSinglettripletOscillations2012,cerfontaineClosedloopControlGaAsbased2020,jirovecSinglettripletHoleSpin2021,zhangUniversalControlFour2025,tsoukalasDressedSinglettripletQubit2026}.
Their two-qubit gates, however,
rely on exchange or capacitive coupling between neighboring
dots~\cite{shulmanDemonstrationEntanglementElectrostatically2012,nicholHighfidelityEntanglingGate2017}. Both interactions are short-ranged and restrict the
connectivity to nearest neighbors.

For spin qubits in
general, long-range links are pursued by shuttling
spins~\cite{millsShuttlingSingleCharge2019,noiriShuttlingbasedTwoqubitLogic2022,seidlerConveyormodeSingleelectronShuttling2022,langrockBlueprintScalableSpin2023,struckSpinEPRpairSeparationConveyormode2024}
or by exchanging microwave photons through superconducting
resonators~\cite{miCoherentSpinPhoton2018,samkharadzeStrongSpinphotonCoupling2018,borjansResonantMicrowavemediatedInteractions2020,harvey-collardCoherentSpinSpinCoupling2022,dijkemaCavitymediatedISWAPOscillations2025}.
Singlet-triplet qubits have been coupled strongly to such
resonators~\cite{bottcherParametricLongitudinalCoupling2022,ungererStrongCouplingMicrowave2024},
following proposals for resonator-mediated two-qubit
gates~\cite{harveyCouplingTwoSpin2018}. A long-range coupling of
singlet-triplet qubits that can be switched on between any pair, however,
remains an open challenge.

Embedding the spins in a superconducting circuit offers a different route. A spin in a quantum dot that forms a
Josephson junction couples to the supercurrent through
it~\cite{chtchelkatchevAndreevQuantumDots2003,padurariuTheoreticalProposalSuperconducting2010}, thus enabling the use of the superconducting part of the circuit for, e.g., qubit-qubit coupling and readout.
Such Andreev spin qubits (ASQs) have been manipulated
coherently~\cite{haysCoherentManipulationAndreev2021}, coupled strongly to a
transmon~\cite{pita-vidalDirectManipulationSuperconducting2023} and coupled
to each other through a shared Josephson
junction~\cite{pita-vidalStrongTunableCoupling2024}.
Since the interaction is
carried by supercurrents, many qubits can share a single coupling element,
which provides long-range and all-to-all
connectivity~\cite{pita-vidalBlueprintAlltoAllConnectedSuperconducting2025a}.

In this work, we propose a singlet-triplet qubit in a double quantum dot placed in series between two superconducting leads [Fig.~\ref{fig:AST_setup}(a)].
Cooper pairs tunnel between the leads through both dots, which makes the
supercurrent depend on the spin state. An additional path arises from a process in which a Cooper pair from one lead splits between two orbitals of the same dot and one electron then tunnels to the other dot. The net effect resembles crossed Andreev reflection (CAR), in which a pair splits directly from one superconductor into two different dots~\cite{dvirRealizationMinimalKitaev2023,wangSingletTripletCooper2022}. We therefore refer to this process as effective CAR. Combined with spin-orbit coupling,
this path produces a coupling between the two qubit states that is odd in
the phase, which we call the phase-induced field. This field can be switched on and off via the dot levels. When it is switched off and the phase difference is fixed
at~$\varphi=\pi$, the device operates as a conventional singlet-triplet qubit
at a double sweet spot, protected to first order against detuning and phase
noise. Initialization, single-qubit gates and readout by Pauli spin blockade
then proceed as usual. Switching the phase-induced field on makes the supercurrent depend on the
qubit state. Qubits connected in parallel to a common Josephson junction
then interact independently of their distance. The coupling of any pair is switched on electrically by periodically
modulating its dot levels, while all phases stay fixed. This modulation
retains the first-order protection of the idle qubit. The qubit thus combines the established operation of
singlet-triplet qubits, based on fast local electric gating, with the long-range connectivity of superconducting
circuits.

\newsavebox{\figAbox}\newsavebox{\figBCbox}
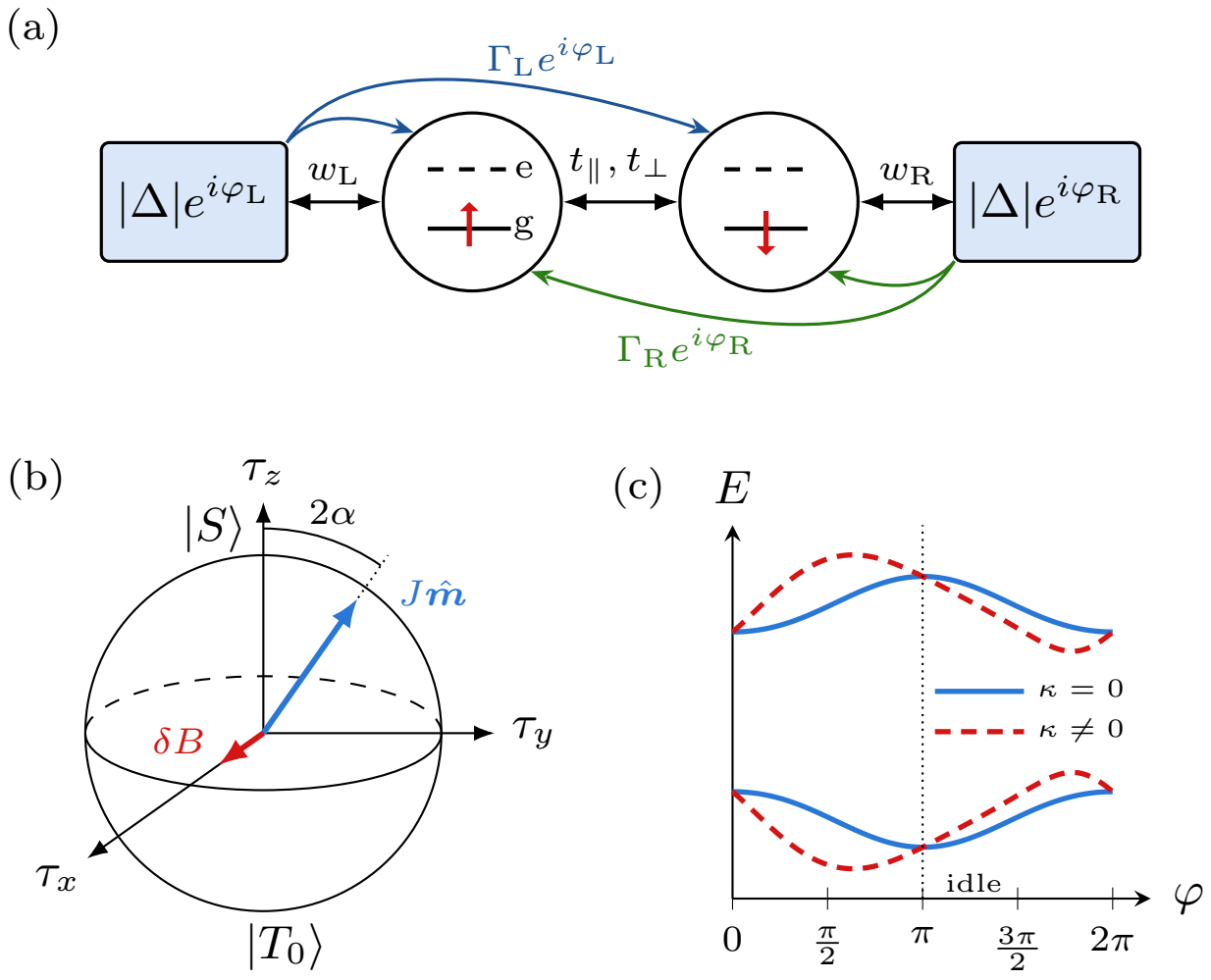
\begin{figure}[t]
    \centering
    % (a)
    \sbox{\figAbox}{
    \begin{tikzpicture}[
        sc/.style={fill=scblue!18,draw=black,line width=0.6pt,rounded corners=1.5pt},
        dot/.style={circle,draw=black,line width=0.6pt,minimum size=1.2cm,inner sep=0pt},
        gate/.style={fill=inkgray!35,draw=inkgray,line width=0.4pt,rounded corners=0.8pt},
        tun/.style={{Latex[length=1.6mm]}-{Latex[length=1.6mm]},line width=0.6pt,black},
        lvl/.style={line width=0.8pt,black},
        spin/.style={-{Stealth[inset=0pt, angle=90:2.5pt]},line width=1pt,accent},
        carL/.style={-{Stealth[length=1.5mm]},line width=0.6pt,scblue!70!black},
        carR/.style={-{Stealth[length=1.5mm]},line width=0.6pt,gradient!70!black}]
        % --- superconducting leads
        \draw[sc] (0,0.5) rectangle ++(1.25,0.8);
        \draw[sc] (5.75,0.5) rectangle ++(1.25,0.8);
        \node[font=\small] at (0.625,0.9) {$\abs{\Delta}e^{i\varphi_{\rm L}}$};
        \node[font=\small] at (6.37,0.9) {$\abs{\Delta}e^{i\varphi_{\rm R}}$};
        % --- dots with two orbitals each
        \node[dot] (DL) at (2.5,0.9) {};
        \node[dot] (DR) at (4.5,0.9) {};
        \foreach \c in {DL,DR}{
            \draw[lvl] ($(\c)+(-0.3,-0.18)$) -- ++(0.56,0);          % ground orbital g
            \draw[lvl, dashed] ($(\c)+(-0.3,0.22)$) -- ++(0.56,0);    % excited orbital e
        }
        \node[font=\scriptsize] at ($(DL)+(0.35,-0.18)$) {$\rm g$};
        \node[font=\scriptsize] at ($(DL)+(0.35,0.22)$) {$\rm e$};
        \draw[spin] ($(DL)+(-0.02,-0.3)$) -- ++(0,0.3);                % spin up, left
        \draw[spin] ($(DR)+(-0.02,-0.06)$) -- ++(0,-0.3);               % spin down, right
        % --- tunnel couplings
        \draw[tun] (1.25,0.9) -- (DL.west) node[midway,above,font=\scriptsize] {$w_{\rm L}$};
        \draw[tun] (DR.east) -- ++(0.65, 0) node[midway,above,font=\scriptsize] {$w_{\rm R}$};
        \draw[tun] (DL.east) -- (DR.west) node[midway,above,font=\scriptsize] {$t_{\parallel},t_{\perp}$};
        % crossed Andreev reflection from the left lead (above) and the right lead (below)
        \coordinate (carl) at (1.25,1.3);
        \draw[carL] (carl) .. controls (1.5,1.6) and (2,1.4) .. (DL.130);
        \draw[carL] (carl) .. controls (1.8,2.2) and (4,1.4) .. (DR.130);
        \node[font=\scriptsize,scblue!70!black] at (3.05,1.88) {$\Gamma_{\rm L} e^{i\varphi_{\rm L}}$};
        \coordinate (carr) at (5.75,0.5);
        \draw[carR] (carr) .. controls (5.5,0.2) and (5,0.4) .. (DR.310);
        \draw[carR] (carr) .. controls (5.2,-0.4) and (3,0.4) .. (DL.310);
        \node[font=\scriptsize,gradient!70!black] at (3.95,-0.08) {$\Gamma_{\rm R} e^{i\varphi_{\rm R}}$};
    \end{tikzpicture}}%
    % row 2: panels (b) and (c)
    \sbox{\figBCbox}{%
    \begin{tikzpicture}[scale=1.2,trim left=-1.74cm, 
        ax/.style={-{Latex[length=1.4mm]},line width=0.4pt,black},
        vec/.style={-{Latex[length=2mm]},line width=1.1pt}]
        \def\R{1}
        \def\tw{35} % 2 alpha in degrees
        \coordinate (O) at (0,0);
        \coordinate (ex) at (-0.45,-0.32);
        \draw[black,line width=0.4pt] (O) circle (\R);
        \draw[black,line width=0.4pt] (\R,0) arc (0:-180:\R cm and 0.32cm);
        \draw[black,dashed,line width=0.4pt] (\R,0) arc (0:180:\R cm and 0.32cm);
        % axes
        \draw[ax] (O) -- (0,1.3) node[above,font=\small] {$\tau_z$};
        \draw[ax] (O) -- (1.3,0) node[right,font=\small] {$\tau_y$};
        \draw[ax] (O) -- ($2.2*(ex)$) node[below left=-2pt,font=\small] {$\tau_x$};
        \node[font=\small,black,left] at (0,1.15) {$\ket{S}$};
        \node[font=\small,black,right] at (-0.2,-1.2) {$\ket{T_0}$};
        % exchange axis m (yz plane) and gradient along x
        % components of the unit vector h/R
        \def\costh{0.928}  % cos(theta) = J/R
        \def\sinth{0.571}  % sin(theta) = dB/R
        \coordinate (m) at ({\costh*sin(\tw)},{\costh*cos(\tw)});
        \coordinate (b) at ($\sinth*(ex)$);
        \draw[vec,scblue] (O) -- (m) node[right=4pt,yshift=1pt,font=\scriptsize] {$J\hat{\bm m}$};
        \draw[vec,accent] (O) -- (b);
        \node[font=\scriptsize,accent,above left=-1pt] at (b) {$\delta B$};
        % angle 2 alpha
        \draw[densely dotted,line width=0.4pt,black] (m) -- ({1.22*sin(\tw)},{1.22*cos(\tw)});
        \draw[line width=0.4pt,black] (0,1.15) arc (90:90-\tw:1.15);
        \node[font=\scriptsize,black] at ({1.3*sin(\tw/2)},{1.3*cos(\tw/2)}) {$2\alpha$};
        \node[font=\footnotesize,anchor=north west,inner sep=0pt] at (-1.45,1.55) {(b)};
    \end{tikzpicture}\hspace{1.5mm}% horizontal gap between (b) and (c)
    \begin{tikzpicture}
        \begin{axis}[
            width=4.4cm, height=4.1cm, scale only axis=false,
            xmin=0, xmax=2.2, ymin=-1.75, ymax=1.75,
            xtick={0,0.5,1,1.5,2}, xticklabels={$0$,$\frac{\pi}{2}$,$\pi$,$\frac{3\pi}{2}$,$2\pi$},
            ytick=\empty,
            xlabel={$\varphi$}, ylabel={$E$},
            xlabel style={font=\small,at={(ticklabel* cs:1)},anchor=west,xshift=1pt},
            ylabel style={font=\small,at={(ticklabel* cs:1)},anchor=south,rotate=-90,yshift=1pt},
            tick label style={font=\scriptsize},
            axis line style={black,line width=0.4pt}, tick style={black},
            axis lines=left, clip=false, samples=121, domain=0:2,
            legend style={font=\tiny,draw=none,fill=none,at={(0.72,0.5)},anchor=center,legend columns=1,row sep=-1pt},
            legend cell align=left,
        ]
        % Jex = -0.7, Jz = 0.3, L0 = -0.35, Ly = 0.15, dB = 0.6
        \pgfmathdeclarefunction{hh}{1}{%
            \pgfmathparse{sqrt((0.6+\kap*sin(180*#1))^2+(-0.35+0.15*cos(180*#1))^2+(-0.7+0.3*cos(180*#1))^2)}}
        \def\kap{0}
        \addplot[scblue,line width=1pt] {hh(x)};
        \addlegendentry{$\kappa=0$}
        \def\kap{0.6}
        \addplot[accent,line width=1pt,densely dashed] {hh(x)};
        \addlegendentry{$\kappa\neq0$}
        \def\kap{0}
        \addplot[scblue,line width=1pt,forget plot] {-hh(x)};
        \def\kap{0.6}
        \addplot[accent,line width=1pt,densely dashed,forget plot] {-hh(x)};
        \draw[black,densely dotted,line width=0.4pt] (axis cs:1,-1.75) -- (axis cs:1,1.75);
        \node[font=\tiny,black,anchor=west] at (axis cs:1.03,-1.6) {idle};
        \node[font=\footnotesize,anchor=north east] at (rel axis cs:-0.12,1.2) {(c)};
        \end{axis}
    \end{tikzpicture}}%
    \makebox[\wd\figBCbox][l]{%
        \rlap{\raisebox{\dimexpr\ht\figAbox-\height\relax}{\footnotesize(a)}}%
        \hfill\usebox{\figAbox}\hfill}\par
    \vspace{8pt}% vertical gap between (a) and (b,c)
    \usebox{\figBCbox}
    \caption{
        (a) Device schematic. Each dot has a ground orbital~$\rm g$ and an excited
        orbital~$\rm e$ and is tunnel coupled with amplitude~$w$ to a
        superconducting contact.
        Spin-orbit coupling gives the interdot tunneling a spin-conserving
        amplitude~$t_\parallel$ and a spin-rotating amplitude
        $t_\perp$. Effective CAR, depicted as blue and green arrows, 
        via the excited orbitals transfers a Cooper pair from either lead onto the two dots.
        The two CAR amplitudes carry the phases~$\varphi_{\rm L}$
        and~$\varphi_{\rm R}$ and interfere. The qubit states
        $\ket{S}$ and~$\ket{T_0}$ lie in the~$(1,1)$ charge sector.
        (b) Bloch sphere at the idle point~$\varphi=\pi$ and
        $\xi_{\rm L,R}=0$. The exchange points along~$\hat{\bm m}$, tilted by
        $2\alpha$ in the~$\tau_y\tau_z$ plane, where~$\tan\alpha=t_\perp/t_\parallel$ is the
        spin-orbit angle of interdot tunneling. The Zeeman gradient~$\delta B$ points
        along~$\tau_x$.
        (c) Illustrative qubit energies as a function of~$\varphi$, obtained from
        Eq.~\eqref{eq:eff_ham} after omitting the common shift
        $h_0\cos\varphi$. For a vanishing phase-induced field~$\kappa$, both
        energies have an extremum at~$\varphi=\pi$. A finite~$\kappa$ gives the
        levels opposite slopes there and thus opposite supercurrents.}
    \label{fig:AST_setup}
\end{figure}

Our proposal builds on earlier work on proximitized DQDs. A spin-dependent
supercurrent through two dots was predicted early
on~\cite{choiSpindependentJosephsonCurrent2000} and later observed as a
triplet blockade of the Josephson
current~\cite{boumanTripletblockadedJosephsonSupercurrent2020}. 
For two dots connected in parallel, spin-orbit coupling
has been shown to generate a phase-dependent magnetic
field gradient~\cite{spethmannCoupledSuperconductingSpin2022},
which can give rise to a quantum-state-dependent
superconducting diode effect~\cite{smithsonQuantumStateSuperconducting2026}.
Superconductors
have also been proposed to mediate exchange between singlet-triplet
qubits~\cite{leijnseCouplingSpinQubits2013,spethmannHighfidelityTwoqubitGates2024}
and to form new qubits from proximitized
DQDs~\cite{geierFermionparityQubitProximitized2024,steffensenYuShibaRusinovBondQubitDouble2025}.
Most closely related is the superconducting singlet-triplet qubit of
Ref.~\cite{lotkovSuperconductingSinglettripletQubits2026}, in which two dots
are placed in parallel in a single Josephson junction and gates are performed
by flux control. 

The paper is organized as follows. Section~\ref{sec:AST_heff}
introduces the qubit and establishes the form of its effective
Hamiltonian from symmetry arguments. Section~\ref{sec:operating_point}
discusses qubit operation. We first show how a fixed superconducting
phase allows operation as a conventional singlet-triplet qubit,
with the added benefit of long-range coupling. We then consider
single-qubit gates driven by a time-dependent phase.
Section~\ref{sec:model} derives the effective Hamiltonian from a
microscopic model and relates its coefficients to the underlying
device parameters. Section~\ref{sec:conclusion} discusses limitations and
related proposals.

\section{Andreev singlet-triplet qubit}\label{sec:AST}

The device we consider consists of a DQD, with each dot tunnel coupled to 
its own superconducting lead, as shown in Fig.~\ref{fig:AST_setup}(a). The leads have the 
superconducting phases~$\varphi_{\rm L}$ and~$\varphi_{\rm R}$, 
with phase difference~$\varphi\equiv\varphi_{\rm L}-\varphi_{\rm R}$.

We consider a regime in which the low-energy states lie predominantly in the~$(1,1)$ charge configuration, 
with one electron in the lowest orbital of each dot. Higher orbitals contribute only through virtual
processes.
Virtual Andreev processes transfer Cooper pairs between the leads, with amplitudes that depend on the spin state of 
the DQD. These processes give rise to a phase-dependent qubit Hamiltonian
and a supercurrent that depends on the qubit state. This connection between spin and superconducting phase 
resembles that of the ASQ~\cite{chtchelkatchevAndreevQuantumDots2003, padurariuTheoreticalProposalSuperconducting2010}. 
We therefore refer to the proposed qubit as an \emph{Andreev singlet-triplet} (AST) qubit.

\subsection{Symmetry-based effective Hamiltonian}\label{sec:AST_heff}

In this section, we use symmetry arguments to establish the form of the effective qubit Hamiltonian. 
Its implications for qubit operation are discussed in Sec.~\ref{sec:operating_point}.

After eliminating the charge excitations, the four~$(1,1)$ states of the DQD describe
two spins,~$\bm\sigma_{\rm L}$ and~$\bm\sigma_{\rm R}$, one on each dot. Apart from a
term proportional to the identity, their most general Hamiltonian is
\begin{equation}\label{eq:two_spin}
    H_{(1,1)} = \sum_{j=\rm L,R}\bm b_j\cdot\bm\sigma_j
    + \bm\sigma_{\rm L}\cdot\mathcal J\bm\sigma_{\rm R} .
\end{equation}
Here~$\bm b_j$ is the effective field acting on the spin in dot~$j$, while
the~$3\times3$ tensor~$\mathcal J$ describes exchange between the dots.
The tensor contains an isotropic Heisenberg term
$J\bm\sigma_{\rm L}\cdot\bm\sigma_{\rm R}$~\cite{burkardCoupledQuantumDots1999},
an antisymmetric Dzyaloshinskii-Moriya (DM) term
$\bm D\cdot(\bm\sigma_{\rm L}\times\bm\sigma_{\rm R})$
\cite{dzyaloshinskyThermodynamicTheoryWeak1958,moriyaAnisotropicSuperexchangeInteraction1960},
and a traceless symmetric anisotropic term $\Xi_{\alpha\beta} \sigma_{\rm L}^\alpha\sigma_{\rm R}^\beta$ with $\Xi_{\alpha\beta} = \Xi_{\beta\alpha}$ and $\sum_\alpha \Xi_{\alpha\alpha} = 0$, where $\alpha,\beta \in \{x,y,z\}$.

To establish the form of the effective Hamiltonian in the presence of coupling to the superconducting leads, we use that time reversal constrains how each term of Eq.~\eqref{eq:two_spin} depends
on the superconducting phase and the magnetic field~$\bm B$. 
The time-reversal operator~$\mathcal T$ flips both
spins,~$\bm\sigma_j\to-\bm\sigma_j$. It thus leaves the exchange terms
invariant but reverses the sign of the local terms. On the other hand, the
time-reversed Hamiltonian describes the same device with opposite phase and
magnetic
field,~$\mathcal T H_{(1,1)}(\varphi,\bm B)\mathcal T^{-1}=H_{(1,1)}(-\varphi,-\bm B)$.
Comparing the two yields~$\mathcal J(-\varphi,-\bm B)=\mathcal J(\varphi,\bm B)$ and~$\bm b_j(-\varphi,-\bm B)=-\bm b_j(\varphi,\bm B)$.
To zeroth order in the magnetic field, the exchange terms must therefore be
even in~$\varphi$, whereas the local fields must be odd.
For contributions linear in the magnetic field, this assignment is reversed.

We expand the phase dependence of~$H_{(1,1)}$ in Josephson harmonics. Each Cooper pair
transferred between the leads contributes a factor~$e^{\pm i\varphi}$.
Assuming weak tunnel coupling between the dots and the leads, we retain only the first harmonic, which describes the transfer of a single Cooper pair.
Higher harmonics describe the coherent transfer of several Cooper pairs and
are suppressed, since they are of higher order in the tunnel couplings. To
linear order in the field, the most general form consistent with time reversal is then
\begin{equation}\label{eq:first_harmonic}
\begin{aligned}
    \mathcal J(\varphi)&=\mathcal J^{(0)}+\mathcal J^{(1)}\cos\varphi
        +\mathcal J_B\sin\varphi,\\
    \bm b_j(\varphi)&=\bm b_j^{\rm Z}+\bm b_j^{\rm Z(1)}\cos\varphi
        +\bm\kappa_j\sin\varphi .
\end{aligned}
\end{equation}
Here,~$\bm b_j^{\rm Z}$ are the Zeeman fields acting on the two spins.
The terms~$\mathcal J_B$ and~$\bm b_j^{\rm Z(1)}$ are linear in the magnetic
field as well and are small corrections to~$\mathcal J^{(1)}$
and~$\bm b_j^{\rm Z}$. We neglect them in the following. \footnote{The term~$\mathcal J_B$ requires
the field to enter the virtual charge excitations that mediate exchange.
It does so only through the Zeeman shifts of their energies, which
suppresses~$\mathcal J_B$ relative to~$\mathcal J^{(1)}$ by the ratio of the
Zeeman energy to the charge excitation energy. The Zeeman field acts only on
the~$(1,1)$ part of the low-energy states whose phase dependence stems from
the small admixture of other charge states. This
suppresses~$\bm b_j^{\rm Z(1)}$ relative to~$\bm b_j^{\rm Z}$. For the AST
qubit,~$\mathcal J_B$ shifts the phase sweet spot slightly away
from~$\varphi=\pi$, while~$\bm b_j^{\rm Z(1)}$ renormalizes the Zeeman
gradient at the operating phase.} The terms proportional to~$\bm\kappa_j$ have the same form as
the spin-dependent Josephson energy~$\bm\epsilon_{\rm so}\cdot\bm\sigma\sin\varphi$ of the Andreev spin
qubit~\cite{padurariuTheoreticalProposalSuperconducting2010}.

The qubit is encoded in the two-spin singlet~$\ket{S}$ and triplet~$\ket{T_0}$ states.
The average effective field~$\bar{\bm b}^{\rm Z}=(\bm b^{\rm Z}_{\rm L}+\bm b^{\rm Z}_{\rm R})/2$ acting on the two spins sets the polarization axis of the triplet states, which we take as
the~$z$ axis.
This field also splits off the polarized triplets~$\ket{T_\pm}$ by a Zeeman energy, which we assume to be large enough such that we can neglect terms that couple the qubit to~$\ket{T_\pm}$.
Projecting Eq.~\eqref{eq:two_spin} onto the qubit subspace and restoring the scalar Josephson energy gives
\begin{equation}\label{eq:eff_ham}
    \begin{aligned}
        H_{\rm eff} &= h_0\cos\varphi\openone
        + (J_{\rm ex}+J_z\cos\varphi)\tau_z \\
        &\quad+ (\delta B + \kappa\sin\varphi)\tau_x
        + (\Lambda_0 + \Lambda_y\cos\varphi)\tau_y,
    \end{aligned}
\end{equation}
where the Pauli matrices $\boldsymbol \tau$ act in the qubit subspace.
The form of Eq.~\eqref{eq:eff_ham} follows from time reversal alone and
does not depend on microscopic details. These details enter only through
the coefficients, which we derive for a specific model
in Sec.~\ref{sec:model}, but first discuss their physical interpretation here:

Exchange interaction distinguishes~$\ket{S}$ from~$\ket{T_0}$ and produces the
$\tau_z$ terms. Virtual interdot tunneling through the~$(2,0)$ and~$(0,2)$ states gives the
usual exchange, which dominates~$J_{\rm ex}$, while Andreev processes add smaller
contributions (see Appendix~\ref{app:coefficients}). Cooper-pair
transfer through the DQD adds the phase-dependent contribution
$J_z\cos\varphi$, analogous to the superconducting exchange in
Refs.~\cite{choiSpindependentJosephsonCurrent2000,lotkovSuperconductingSinglettripletQubits2026}.
Spin-orbit coupling in the interdot tunneling generates the DM
term~\cite{kavokinAnisotropicExchangeInteraction2001,stepanenkoSpinorbitCouplingTimereversal2003}.
Only the~$z$~component of~$\bm D$ couples~$\ket{S}$ and~$\ket{T_0}$. It does
so through an imaginary matrix element and thus produces the~$\tau_y$ terms
in Eq.~\eqref{eq:eff_ham}, which tilt the exchange axis. As for~$J_z$,
Cooper-pair transfer gives this component the phase-dependent
part~$\Lambda_y\cos\varphi$ in addition to~$\Lambda_0$.
Of the local fields, only the difference between their~$z$ components
couples~$\ket{S}$ and~$\ket{T_0}$. Their sum couples to the total spin
projection, which vanishes for both states. The field difference thus
produces the~$\tau_x$ terms, including the Zeeman gradient~$\delta B=b^{\rm Z}_{\rm L,z}-b^{\rm Z}_{\rm R,z}$ and the
phase-induced field~$\kappa=\kappa_{\rm L,z}-\kappa_{\rm R,z}$. The gradient~$\delta B$
can arise from a micromagnet or from different effective~$g$ factors on the two
dots~\cite{jockSiliconMetaloxidesemiconductorElectron2018,jirovecDynamicsHoleSinglettriplet2022}. 
Finally, the scalar term~$h_0\cos\varphi$ is the qubit-state-independent Josephson energy.

The term~$\kappa\sin\varphi \, \tau_x$ is the distinctive ingredient of the AST qubit.
Like the Zeeman gradient, it depends on the difference between the
effective fields~$\boldsymbol \kappa_{\rm L,R}$ on the two dots. As we will derive below, a finite~$\kappa$ requires spin-orbit coupling together with two transfer
processes whose spin rotations differ. In our model, these are
interdot tunneling and crossed Andreev reflection mediated by excited dot
orbitals.
Consequently,~$\kappa$ vanishes in the single-orbital
limit of our model.
Without spin-orbit coupling, spin-rotation symmetry also removes~$\bm D$, the
anisotropic exchange and~$\bm\kappa_j$. The remaining phase dependence then
acts along a single qubit axis, as in
Ref.~\cite{lotkovSuperconductingSinglettripletQubits2026}. Such a device can
still be operated as a singlet-triplet qubit. Its coupling to the phase,
however, can then no longer be tuned via the dot levels and vanishes at the
phase sweet spots~$\varphi=0,\pi$ (see Sec.~\ref{sec:conclusion}).

All coefficients discussed above depend on the levels of the two dots. We characterize each dot by the offset of its ground-orbital level from the particle-hole symmetric point, at which the states with an empty and
with a doubly occupied ground orbital have the same energy. We denote the offsets~$\xi_{\rm L}$
and~$\xi_{\rm R}$. Their difference is the
detuning~$\delta\xi=\xi_{\rm L}-\xi_{\rm R}$, the usual control parameter
of singlet-triplet qubits, while~$\bar\xi=(\xi_{\rm L}+\xi_{\rm R})/2$ is the
mean offset.

\begin{table}[t]
  \begin{ruledtabular}
    \begin{tabular}{llcl}
    Coeff. & Origin & $\delta\xi$ & Requires \\
    \hline
    $J_{\rm ex}$ & interdot exchange & even & interdot tunneling \\
    $J_z$ & pair-assisted exchange & even & induced pairing \\
    $\Lambda_0,\Lambda_y$ & DM exchange & even & SOC in tunneling \\
    $\kappa$ & phase-induced gradient & odd & CAR via excited \\
    & & & orbitals, relative \\
    & & & spin rotation \\
    $h_0$ & Josephson energy & even & induced pairing \\
    $\delta B$ & Zeeman gradient & -- & $b^{\rm Z}_{\rm L,z}\neq b^{\rm Z}_{\rm R,z}$ \\
    \end{tabular}
  \end{ruledtabular}
  \caption{\label{tab:AST_coefficients}
        Coefficients of Eq.~\eqref{eq:eff_ham}. The third column gives their
        parity under~$\delta\xi\to-\delta\xi$ for a
        $C_2$-symmetric device. The last column lists the microscopic
        ingredients needed for each term. The derivation is given in
        Sec.~\ref{sec:model}.}
\end{table}

The dependence of the field-independent coefficients on
the dot levels is further constrained by the spatial
symmetries of the device. We consider a twofold
rotation~$C_2$ that interchanges the dots and their
superconducting leads. Since this rotation reverses
the direction of interdot tunneling, its axis must be
perpendicular to the associated spin-orbit field.
We take the average Zeeman field to be perpendicular
to the rotation axis as well. The rotation
maps~$\xi_{\rm L}\leftrightarrow\xi_{\rm R}$, so
that~$\delta\xi\to-\delta\xi$ while~$\bar\xi$ is unchanged. As a spatial rotation,~$C_2$ also rotates the spins by~$\pi$. It thus maps~$\sigma_{\rm L}^z\leftrightarrow-\sigma_{\rm R}^z$
and~$\varphi\to-\varphi$, while acting trivially within
the~$\{\ket{S},\ket{T_0}\}$ subspace. This has the most important consequence
for the distinctive term~$\kappa$. Since the sign change of the spin
compensates that of the phase, the phase-induced fields
obey~$\kappa_{\mathrm{L},z}(\delta\xi,\bar\xi)=\kappa_{\mathrm{R},z}(-\delta\xi,\bar\xi)$.
Thus~$\kappa$ is odd in the detuning, while~$h_0$,~$J_{\rm ex}$,~$J_z$,~$\Lambda_0$
and~$\Lambda_y$ are even, as summarized in Table~\ref{tab:AST_coefficients}.

The dependence of~$\kappa$ on the mean offset follows from the virtual
processes that generate it. Processes via the empty and via the fully
occupied DQD contribute with opposite signs. For~$\bar\xi=0$ both
intermediate states cost the same energy. Their amplitudes still differ in
general since the excited orbitals that mediate CAR have charge-dependent
energies (see Sec.~\ref{sec:induced_pairing}). The two contributions thus
cancel at a shifted mean level~$\bar\xi^*$, which vanishes for a
particle-hole symmetric device. To leading order, we obtain
\begin{equation}\label{eq:kappa_xi}
    \kappa\simeq\tilde\kappa\,\delta\xi\,(\bar\xi-\bar\xi^*)
    =\frac{\tilde\kappa}{2}\big[(\xi_{\rm L}-\bar\xi^*)^2-(\xi_{\rm R}-\bar\xi^*)^2\big],
\end{equation}
where~$\tilde\kappa$ has units of inverse energy.
The phase-induced gradient thus vanishes along the two
diagonals~$\xi_{\rm L}-\bar\xi^*=\pm(\xi_{\rm R}-\bar\xi^*)$, which cross
at~$\xi_{\rm L}=\xi_{\rm R}=\bar\xi^*$. Moving the dot levels away from these
lines switches the~$\kappa$ term on, providing an electrical control knob for
the AST qubit. We consider a~$C_2$-symmetric device in the
following. Small deviations from this symmetry leave a residual phase-induced field at the idle point, which would weakly couple idle qubits. 
This residual coupling, however, can be compensated by appropriately tuning the lead barriers, as discussed in Appendix~\ref{app:asymmetry}.

\subsection{Operation}\label{sec:operating_point}

The AST qubit permits several modes of operation. Here we focus on a
particularly convenient one, in which we consider the phase difference to be fixed at~$\varphi=\pi$
during all operations. In this regime, the qubit works like a conventional
singlet-triplet qubit, so that established techniques for initialization,
single-qubit gates and readout carry over. The additional benefit then comes from the term~$\kappa$,
which provides a long-range coupling that can be controlled electrically.
An alternative scheme, in which the phase serves as an additional control
knob, is discussed in Sec.~\ref{sec:phase_operation}.

\subsubsection{Idle point}\label{sec:idle}

At~$\varphi=\pi$, all~$\cos\varphi$ terms of Eq.~\eqref{eq:eff_ham} are at an
extremum with respect to the phase. The only term that responds linearly to a
phase deviation is~$\kappa\sin\varphi\,\tau_x$. As shown in Sec.~\ref{sec:AST_heff}, for a~$C_2$-symmetric device,
all other coefficients are even in the detuning and thus have zero slope at~$\delta\xi=0$, while $\kappa$ is odd in~$\delta\xi$ and vanishes there. At~$\varphi=\pi$
and~$\delta\xi=0$, we therefore obtain
\begin{equation}\label{eq:idle_sweet_spot}
    \partial_\varphi H_{\rm eff}\big|_{\varphi=\pi,\delta\xi=0}
    = \partial_{\delta\xi} H_{\rm eff}\big|_{\varphi=\pi,\delta\xi=0} = 0.
\end{equation}
To first order, the qubit is thus protected against dephasing and relaxation
due to detuning noise and phase noise.
We place the idle point at~$\xi_{\rm L}=\xi_{\rm R}=\bar\xi^*$, where the two lines of
vanishing~$\kappa$ intersect [Eq.~\eqref{eq:kappa_xi}]. There,~$\kappa$ is of
second order in deviations of the dot levels. Small fluctuations in the levels of
an idle qubit therefore leave it decoupled from the phase to first order.

Equation~\eqref{eq:idle_sweet_spot} does not cover noise of the mean
offset~$\bar\xi$. In the microscopic model presented below in Sec.~\ref{sec:model}, the qubit frequency
at~$\delta\xi=0$ does not depend on~$\bar\xi$ at all, even for unequal
CAR amplitudes. Further sources of particle-hole asymmetry, not included in our model, can introduce a first-order dependence.
Magnetic noise, for instance from nuclear spins, affects the AST qubit in
the same manner as conventional singlet-triplet qubits. It can be reduced in materials with nuclear-spin-free isotopes, such as Ge,
which also provides strong spin-orbit coupling for holes~\cite{scappucciGermaniumQuantumInformation2021a}.

At the operating phase $\varphi=\pi$, Eq.~\eqref{eq:eff_ham} takes the standard form of a singlet-triplet qubit, up to a constant,
\begin{equation}\label{eq:H_pi}
    H_\pi = J\bar\tau_z + \delta B\,\tau_x,
\end{equation}
where~$\bar\tau_a=e^{i\alpha\tau_x}\tau_a e^{-i\alpha\tau_x}$ are rotated Pauli matrices, i.e.,~$\bar\tau_x=\tau_x$ and~$\bar\tau_z=\hat{\bm m}\cdot\bm\tau$ with~$\hat{\bm m}=(0,\sin2\alpha,\cos2\alpha)$. 
The effective exchange term~$J$ and the angle~$\alpha$ are defined
by~$J\cos2\alpha=J_{\rm ex}-J_z$ and~$J\sin2\alpha=\Lambda_0-\Lambda_y$.
The exchange coupling thus acts along
an axis tilted by~$2\alpha$ in the~$yz$ plane [see Fig.~\ref{fig:AST_setup}(b)]. 
In the microscopic model of Sec.~\ref{sec:model},~$\alpha$ is the
spin-rotation angle of the interdot tunneling. At~$\varphi=\pi$, the contributions of Cooper-pair processes to the
exchange cancel, since the processes via the two leads interfere
destructively (Sec.~\ref{sec:eff_ham}), and the exchange~$J$ thus reduces to
that of a conventional singlet-triplet qubit, mediated by virtual interdot
tunneling~\cite{burkardCoupledQuantumDots1999}.
We denote the eigenstates of~$\bar\tau_z$ by
\begin{equation}\label{eq:bright_dark}
    \begin{aligned}
        \ket{B}&=\cos\alpha\ket{S}+i\sin\alpha\ket{T_0},\\
        \ket{D}&=i\sin\alpha\ket{S}+\cos\alpha\ket{T_0}.
    \end{aligned}
\end{equation}
These two orthogonal states are the bright and dark combinations
of~$\ket{S}$ and~$\ket{T_0}$, which can and cannot tunnel into the doubly
occupied charge states~$\ket{S_{20}}$ and~$\ket{S_{02}}$, respectively. They
therefore set the basis of initialization and readout. Since the Zeeman
gradient~$\delta B$ is always present, however,~$\ket{B}$ and~$\ket{D}$ are
not eigenstates of~$H_\pi$. We define the qubit states~$\ket{0}$
and~$\ket{1}$ as the eigenstates of~$H_\pi$, which are stationary at the
idle point. On the Bloch sphere, their axis is tilted away from~$\hat{\bm m}$
by the angle~$\beta=\arctan(\delta B/J)$, and the qubit splitting
is~$\hbar\omega_{\rm q}=2\sqrt{J^2+\delta B^2}$. For~$\abs{J}\gg\abs{\delta B}$,
the qubit states approach~$\ket{B}$ and~$\ket{D}$.

\subsubsection{Initialization, readout and single-qubit gates}\label{sec:initialization}

Initialization, readout and single-qubit gates can all be done in the same way as with conventional singlet-triplet qubits, as we will outline here.

\paragraph*{Initialization.} \label{sec:init_par}
To initialize the qubit, the detuning is pulsed into the~$(0,2)$ or the~$(2,0)$ charge configuration, where the DQD relaxes into
the corresponding doubly occupied singlet, dressed by local Andreev processes.
An adiabatic return to~$\delta\xi=0$ with~$\abs{J}\gg\abs{\delta B}$ maps
this state onto~$\ket{B}$. Lowering~$\abs{J}$ adiabatically to its idle value
then leaves the qubit in the ground state of~$H_\pi$. This scheme requires an
even fermion parity of the DQD.

If the DQD starts in a spin-blocked state such as~$\ket{D}$, it first has to
relax, as in any DQD in Pauli spin
blockade~\cite{johnsonTripletSingletSpin2005,nadj-pergeDisentanglingEffectsSpinorbit2010}.
The superconducting leads do not speed up this relaxation, since they exchange
only spin-singlet Cooper pairs with the dots. Alternatively, the qubit can be
initialized by a projective readout followed by a conditional gate.

\begin{figure}[t]
    \centering
    \includegraphics[width=\columnwidth]{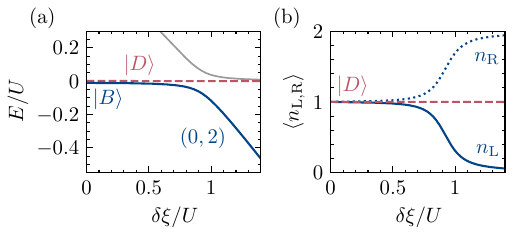}
    \caption{Pauli spin blockade readout at~$\varphi=\pi$
        and~$\bar\xi=\bar\xi^*$, obtained by exact diagonalization of the six-state
        model of Sec.~\ref{sec:eff_ham} with the parameters of
        App.~\ref{app:parameters}.
        (a) Lowest energies versus detuning toward the~$(0,2)$ configuration,
        measured from the energy of the~$(1,1)$ configuration. The bright
        state hybridizes with~$(0,2)$ (blue) while the dark state remains
        in~$(1,1)$ (red, dashed). The gray line is the upper branch of the
        anticrossing.
        (b) Occupations of the left (blue, solid) and right (blue, dotted) dot in the
        lowest-energy branch of~(a), and of either dot in the dark
        state (red, dashed). Local Andreev processes admix the empty and the
        fully occupied DQD into~$(0,2)$, so that the charge transferred between
        the dots stays slightly below one electron. At~$\varphi=\pi$, the
        results do not depend on the crossed Andreev amplitude.}
    \label{fig:readout}
\end{figure}

\paragraph*{Readout.} \label{sec:readout} 
Each qubit can be read out locally by Pauli spin blockade at the fixed
phase~$\varphi=\pi$, as in conventional singlet-triplet
qubits~\cite{johnsonSinglettripletSpinBlockade2005,pettaCoherentManipulationCoupled2005}.
The detuning is ramped from the idle point toward the~$(0,2)$ charge
configuration at fixed~$\bar\xi=\bar\xi^*$ [Fig.~\ref{fig:readout}(a)]. Only the
bright state~$\ket{B}$ tunnels into~$(0,2)$, while the dark
state~$\ket{D}$ remains blocked in~$(1,1)$.
The two outcomes are then distinguished by a nearby charge sensor, or by the
dispersive response of a resonator connected to one of the gates, which is
sensitive to the hybridization of~$\ket{B}$ with~$(0,2)$ near the interdot
transition~\cite{peterssonChargeSpinState2010,westGatebasedSingleshotReadout2019}.

Along the ramp, the bright state hybridizes with~$(0,2)$ and moves away
from~$\ket{D}$. Their splitting soon exceeds~$\abs{\delta B}$ by far,
so~$\ket{B}$ and~$\ket{D}$ become the eigenstates. A ramp that is slow
compared with the inverse qubit frequency thus maps the ground state of~$H_\pi$
onto~$(0,2)$ and the excited state onto~$\ket{D}$. This is the reverse of the
initialization sequence above.

The superconducting leads modify this picture in two ways. First, crossed
Andreev reflection could couple~$\ket{D}$ to the empty and the fully occupied
states of the DQD and thereby lift the blockade. At~$\varphi=\pi$, however,
the crossed Andreev amplitudes of the two leads cancel in a~$C_2$-symmetric
device, as they do in the exchange~$J$. The spin blockade is thus not lifted
by the superconducting leads. In a device without this symmetry, the residual crossed Andreev amplitude
couples the dark state only weakly to the empty and the fully occupied DQD,
which leaves the blockade intact to a good approximation
(Appendix~\ref{app:asymmetry}). Second, local Andreev processes admix the empty and the fully occupied DQD
into the~$(0,2)$ state, so that the total charge of the DQD is not fixed.
At~$\bar\xi=0$, these admixtures are equal and small. 
As in conventional DQDs, the bright state then differs from the dark state by a change in the
charge distribution, with the left dot losing and the right dot gaining
almost one electron by the same amount [Fig.~\ref{fig:readout}(b)]. A
charge sensor coupled to either dot therefore retains most of the contrast. A dispersive readout of the
quantum capacitance does not depend on this distribution, since it detects
the curvature of the energy at the interdot transition.

Along the readout ramp,~$\bar\xi=\bar\xi^*$ and thus~$\kappa=0$
[Eq.~\eqref{eq:kappa_xi}]. Like the idle qubits, the measured qubit therefore remains
decoupled from the common junction. Each qubit can thus be
read out individually while the others idle. As in conventional singlet-triplet qubits, its
fidelity is limited by the relaxation of the blocked state during the
measurement.

\paragraph*{Single-qubit gates.} \label{sec:single_qubit_gates}
Single-qubit gates are implemented electrically at the fixed
phase~$\varphi=\pi$, as in conventional singlet-triplet
qubits~\cite{pettaCoherentManipulationCoupled2005,folettiUniversalQuantumControl2009}.
Tuning the interdot tunnel coupling changes the exchange~$J$ while the dot
levels stay at the idle point~\cite{martinsNoiseSuppressionUsing2016,reedReducedSensitivityCharge2016}.
The qubit thus remains at the double sweet spot of
Eq.~\eqref{eq:idle_sweet_spot} throughout the gate.

Since the qubit axis is tilted away from~$\hat{\bm m}$ by the angle~$\beta$,
the exchange operator~$\bar\tau_z$ has the component~$\sin\beta$ transverse
to the qubit axis. A resonant modulation~$J(t)=J+J_{\rm ac}\cos\omega_{\rm q}t$
therefore drives Rabi oscillations between~$\ket{0}$ and~$\ket{1}$ with
frequency
\begin{equation}\label{eq:rabi}
    \Omega_{\rm R}=\frac{\abs{J_{\rm ac}}}{\hbar}
    \frac{\abs{\delta B}}{\sqrt{J^2+\delta B^2}}
\end{equation}
within the rotating-wave approximation. Together with virtual~$Z$
rotations~\cite{mckayEfficient$Z$Gates2017}, this provides full
single-qubit control.

\subsubsection{Two-qubit gates}\label{sec:two_qubit_gates}

So far, the AST qubit behaves as a conventional singlet-triplet qubit. For
two-qubit gates, we now use the distinctive ingredient of the AST qubit, the
phase-induced field~$\kappa$. 
At the idle point, the supercurrent through the qubit does not depend on
the qubit state, since~$\partial_\varphi H_{\rm eff}$ vanishes there. Detuning the dot levels away from the idle point
turns on~$\kappa$ [Eq.~\eqref{eq:kappa_xi}], which makes the supercurrent state
dependent [see Fig.~\ref{fig:AST_setup}(c)]. Qubits that share a Josephson
element then interact through their supercurrents, as known from ASQs~\cite{padurariuTheoreticalProposalSuperconducting2010,pita-vidalDirectManipulationSuperconducting2023,pita-vidalStrongTunableCoupling2024}.

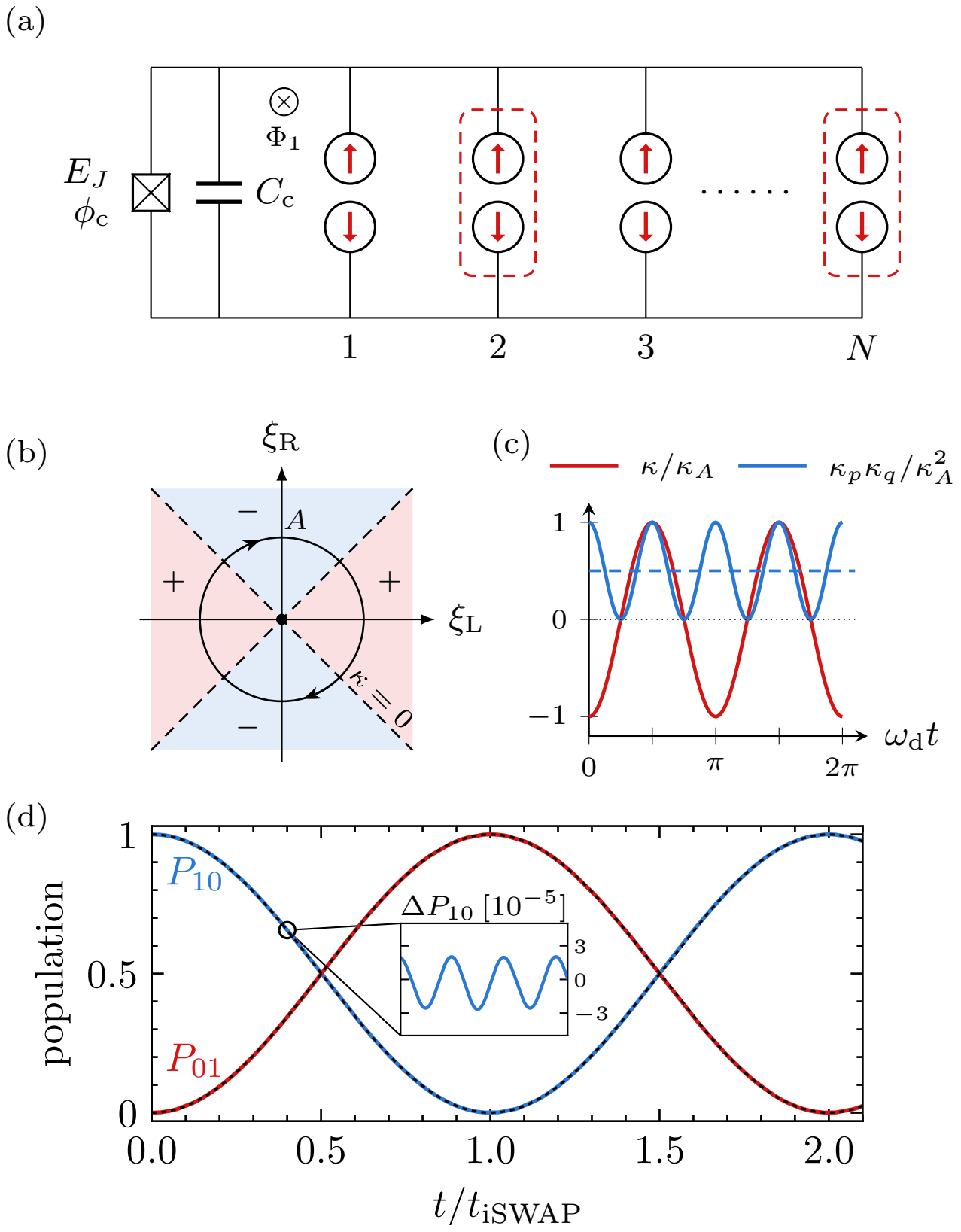
\begin{figure}[!t]
    \centering
    \begin{tikzpicture}[
        qdot/.style={circle,draw=black,fill=white,line width=0.6pt,minimum size=0.44cm,inner sep=0pt},
        wire/.style={line width=0.4pt,black},
        rail/.style={line width=0.4pt,black},
        spin/.style={-{Stealth[inset=0pt, angle=90:2.5pt]},line width=1pt,accent},
        act/.style={draw=accent,line width=0.6pt,densely dashed,rounded corners=3pt},
        ax/.style={-{Latex[length=1.3mm]},line width=0.4pt,black},
        plab/.style={font=\footnotesize,anchor=north west,inner sep=0pt}]
        \def\lx{-1.3}     % x of the panel labels
        \def\yb{-2.45}    % centre of panel (b)
        \def\yd{-4.25}    % top edge of the axes in panel (d)
        % ----------------------------------------------- (a)
        \begin{scope}[shift={(-0.45,0)}]
        \def\yt{2.4}
        \draw[rail] (0.45,\yt) -- (6.7,\yt);
        \draw[rail] (0.45,0.2) -- (6.7,0.2);
        % ---- common transmon
        \draw[wire] (0.45,0.2) -- (0.45,\yt);
        \node[draw=black,fill=white,line width=0.6pt,minimum size=0.32cm,inner sep=0pt] (JC) at (0.45,1.3) {};
        \draw[wire] (JC.north west) -- (JC.south east) (JC.north east) -- (JC.south west);
        \node[font=\small,left=2pt,yshift=5pt] at (JC.west) {$E_{J}$};
        \node[font=\small,left=2pt,yshift=-5pt] at (JC.west) {$\phi_{\rm c}$};
        \draw[wire] (1.05,0.2) -- (1.05,1.22) (1.05,1.38) -- (1.05,\yt);
        \draw[line width=1pt] (0.85,1.22) -- (1.25,1.22) (0.85,1.38) -- (1.25,1.38);
        \node[font=\small,right=0pt] at (1.25,1.3) {$C_{\rm c}$};
        % ---- AST qubit branch
        \newcommand{\astbranch}[3]{
            \begin{scope}[shift={(#1,0)}]
                \draw[wire] (0,0.2) -- (0,1);
                \draw[wire] (0,1.6) -- (0,\yt);
                \node[qdot] at (0,1.6) {};
                \node[qdot] at (0,1.0) {};
                \draw[spin] (0,1.47) -- ++(0,0.26);
                \draw[spin] (0,1.13) -- ++(0,-0.26);
                \node[font=\small,below=1pt] at (0,0.2) {#2};
                \ifx#3a
                    \draw[act] (-0.33,0.57) rectangle (0.33,2.03);
                \fi
            \end{scope}}
        \astbranch{2.2}{$1$}{n}
        \astbranch{3.5}{$2$}{a}
        \astbranch{4.8}{$3$}{n}
        \node at (5.7,1.3) {$\cdots\cdots$};
        \astbranch{6.7}{$N$}{a}
        % ---- fluxes
        \foreach \x/\l in {1.62/1}{
            \node[circle,draw=black,line width=0.4pt,inner sep=0pt,minimum size=0.22cm,font=\tiny] at (\x,2.1) {$\times$};
            \node[font=\scriptsize] at (\x,1.78) {$\Phi_{\l}$};
        }
        \end{scope}
        \node[plab] at (\lx,2.95) {(a)};
        % ----------------------------------------------- (b)
        \begin{scope}[shift={(1.15,\yb)}]
        \def\R{0.72}   % circle radius A
        \def\L{1.15}   % half width of the panel
        \fill[accent!13] (0,0) -- (\L,\L) -- (\L,-\L) -- cycle;
        \fill[accent!13] (0,0) -- (-\L,\L) -- (-\L,-\L) -- cycle;
        \fill[scblue!13] (0,0) -- (\L,\L) -- (-\L,\L) -- cycle;
        \fill[scblue!13] (0,0) -- (\L,-\L) -- (-\L,-\L) -- cycle;
        \node[font=\scriptsize,black] at (0.95,0.33) {$+$};
        \node[font=\scriptsize,black] at (-0.95,0.33) {$+$};
        \node[font=\scriptsize,black] at (-0.3,0.95) {$-$};
        \node[font=\scriptsize,black] at (-0.3,-0.95) {$-$};
        \draw[black,line width=0.5pt,densely dashed] (-\L,-\L) -- (\L,\L);
        \draw[black,line width=0.5pt,densely dashed] (-\L,\L) -- (\L,-\L);
        \node[font=\scriptsize,anchor=south,inner sep=1.5pt,rotate=-45] at (0.78,-0.78) {$\kappa=0$};
        \draw[ax] (-\L-0.1,0) -- (\L+0.2,0) node[right,font=\small] {$\xi_{\rm L}$};
        \draw[ax] (0,-\L-0.1) -- (0,\L+0.2) node[above,font=\small] {$\xi_{\rm R}$};
        \draw[black,line width=0.5pt] (0,0) circle (\R);
        \draw[-{Stealth[length=1.5mm,bend]},black,line width=0.5pt] (125:\R) arc (125:105:\R);
        \draw[-{Stealth[length=1.5mm,bend]},black,line width=0.5pt] (-50:\R) arc (-50:-75:\R);
        \node[font=\scriptsize,black] at (0.12,0.88) {$A$};
        \fill[black] (0,0) circle (1.4pt);
        \end{scope}
        \node[plab] at (\lx,\yb+1.6) {(b)};
        % ----------------------------------------------- (c)
        \begin{axis}[at={(3.85cm,\yb cm-1.025cm)}, anchor=south west,
            scale only axis, width=2.45cm, height=2.05cm,
            xmin=0, xmax=2.2, ymin=-1.2, ymax=1.2,
            xtick={0,0.5,1,1.5,2}, xticklabels={$0$,,$\pi$,,$2\pi$},
            ytick={-1,0,1}, yticklabels={$-1$,$0$,$1$},
            xlabel={$\omega_{\rm d}t$},
            xlabel style={font=\small,at={(ticklabel* cs:1)},anchor=west,xshift=1pt},
            tick label style={font=\scriptsize},
            axis line style={black,line width=0.4pt}, tick style={black},
            axis x line=bottom, axis y line=left, clip=false, samples=161, domain=0:2,
            legend style={font=\scriptsize,draw=none,fill=none,at={(0.6,1.02)},anchor=south,
                legend columns=3,column sep=3pt},
            legend cell align=left]
            \addplot[accent,line width=0.9pt] {-cos(360*x)};
            \addlegendentry{$\kappa/\kappa_A$}
            \addplot[scblue,line width=0.9pt] {cos(360*x)^2};
            \addlegendentry{$\kappa_p\kappa_q/\kappa_A^2$}
            \addplot[scblue,line width=0.7pt,densely dashed,domain=0:2.1] {0.5};
            \draw[black,line width=0.3pt,densely dotted] (axis cs:0,0) -- (axis cs:2.1,0);
            \node[font=\footnotesize,anchor=north east,inner sep=0pt] at (rel axis cs:-0.2,1.32) {(c)};
        \end{axis}
        % ----------------------------------------------- (d)
        \node[inner sep=0pt,anchor=north west] at ($(0,\yd)+(-0.50in,0.05in)$)
            {\includegraphics{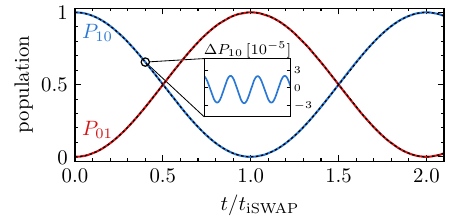}};
        \node[plab] at (\lx,\yd+0.2) {(d)};
    \end{tikzpicture}
    \caption{
        (a) Architecture with~$N$ AST qubits connected in parallel to a common
        transmon with Josephson energy~$E_{J}$ and
        capacitance~$C_{\rm c}$. A
        flux~$\Phi_1=\Phi_0/2$ through the first loop sets the phase across each qubit
        to~$\varphi_i=\pi+\phi_{\rm c}$. The other loops carry no flux.
        Modulating the dot levels of two qubits, here~$2$
        and~$N$ (dashed), couples the pair.
        (b) Dot levels of an active qubit in the plane of the dot-level offsets.
        The phase-induced field vanishes on the diagonals (dashed) and has
        opposite signs in the shaded sectors. The levels follow a circle of
        radius~$A$ around~$\xi_{\rm L,R} = 0$ [Eq.~\eqref{eq:circle}].
        (c) Resulting field~$\kappa$ of one qubit for the parameters of
        Appendix~\ref{app:parameters} ($\bar\xi^*=0$), together with the
        product~$\kappa_p\kappa_q$ of two qubits driven in phase. Its finite
        average (dashed) sets the coupling.
        (d) Excitation exchange between two modulated qubits. Solid lines show
        a numerical integration of Eq.~\eqref{eq:H_int} for levels following
        Eq.~\eqref{eq:circle}, without the rotating-wave approximation. Dashed lines show the prediction of the excitation-exchange
        term in Eq.~\eqref{eq:H_pq}. The inset shows the deviation~$\Delta P_{10}$ between the two near the middle of the transfer (circle).}
    \label{fig:architecture}
\end{figure}

We adapt the architecture proposed for ASQs in
Ref.~\cite{pita-vidalBlueprintAlltoAllConnectedSuperconducting2025a}, in
which~$N$ qubits are connected in parallel to a common transmon with
Josephson energy~$E_J$ and charging energy~$E_C=e^2/2C_{\rm c}$
[Fig.~\ref{fig:architecture}(a)]. Its plasma frequency is~$\omega_p=\sqrt{8E_JE_C}/\hbar$.
In Ref.~\cite{pita-vidalBlueprintAlltoAllConnectedSuperconducting2025a}
qubit-qubit couplings are tuned on and off by changing fluxes. In our setup, all fluxes stay fixed and the
couplings are controlled \emph{electrically}. A flux~$\Phi_0/2$, with~$\Phi_0=h/2e$ the superconducting flux quantum,  through the loop formed by the common junction and the
first qubit sets the phase across every qubit to~$\varphi_i=\pi+\phi_{\rm c}$, where~$\phi_{\rm c}$ is the phase across the common junction. Unlike in
Ref.~\cite{pita-vidalBlueprintAlltoAllConnectedSuperconducting2025a}, the
qubits thus require no individual flux control.
The array is described by
\begin{equation}\label{eq:array}
    H_{\rm array}=-E_{J}\cos\phi_{\rm c}+\sum_i H_i(\pi+\phi_{\rm c}),
\end{equation}
where~$H_i$ is the effective Hamiltonian of qubit~$i$. 
We take the common junction to be stiff, with a Josephson energy~$E_J$ that
exceeds its charging energy~$E_C$.
The qubits then displace the phase~$\phi_{\rm c}$ only slightly. Since this
displacement depends on the qubit states, it mediates an interaction
between them. Treating~$\phi_{\rm c}$ as a classical variable that follows
the qubits instantaneously, we expand Eq.~\eqref{eq:array} to second order
in~$\phi_{\rm c}$ and eliminate it\footnote{Treating the common junction as a quantum mode enhances the
coupling through virtual excitations of its plasma mode, by a factor of
order unity for our parameters.} to obtain
\begin{equation}\label{eq:H_int}
    H_{\rm int}=-\frac{1}{E_{J}}\sum_{i<j}K_iK_j ,
    \quad
    K_i\equiv\partial_\varphi H_i\big|_{\pi}=-\kappa_i\tau_{x,i},
\end{equation}
up to single-qubit terms. The operator~$K_i$ is proportional to the
supercurrent through qubit~$i$,~$I_i=(2e/\hbar)K_i$.

Idle qubits have~$\kappa_i=0$ and decouple from the array. The coupling of a
selected pair~$p$ and~$q$ is switched on by moving their dot levels away from
the lines of vanishing~$\kappa$. The simplest choice is a static shift for
the duration of the gate. Both qubits are then sensitive to noise in the
dot levels and to phase noise to first order, but only while the gate is
applied. To retain the first-order protection also during the gate, the dot
levels can instead be moved along a circle around~$\xi_{\rm L,R} = 0$,
\begin{equation}\label{eq:circle}
    \xi_{\rm L}(t)=A\sin\omega_{\rm d}t,\qquad
    \xi_{\rm R}(t)=A\cos\omega_{\rm d}t ,
\end{equation}
as shown in Fig.~\ref{fig:architecture}(b). 
Inserting this path into Eq.~\eqref{eq:kappa_xi} shows that the
phase-induced field oscillates with zero mean [Fig.~\ref{fig:architecture}(c)],
\begin{equation}\label{eq:kappa_t}
    \kappa(t)=-\kappa_A\cos2\omega_{\rm d}t
        -\kappa_B\left(\sin\omega_{\rm d}t-\cos\omega_{\rm d}t\right),
\end{equation}
with~$\kappa_A = \tilde\kappa A^2/2$ and~$\kappa_B = \tilde\kappa\,\bar\xi^*A$.
We take the drive frequency~$\omega_{\rm d}$ small compared with the qubit
frequency, so that the qubits follow the modulation adiabatically, but large
compared with the coupling between the qubits, so that the coupling can be
averaged over one period.
 
This modulation retains the first-order protection of the idle point. In the
model of Sec.~\ref{sec:model}, the qubit frequency is even under a
simultaneous sign change of both dot-level offsets. Since the circle is
centered on~$\xi_{\rm L,R}=0$, its derivatives with respect
to~$\xi_{\rm L}$ and~$\xi_{\rm R}$ are odd along the circle and average to
zero over one period. The first-order sensitivity to slow noise in the dot
levels is therefore removed~\cite{huangEngineeringDynamicalSweet2021}. The
same holds for slow phase noise, which couples to the qubit
through~$\kappa(t)$. Further breaking of particle-hole symmetry can make the qubit frequency
depend on~$\bar\xi$ to first order.
The sensitivity to fluctuations of the detuning, in contrast,
still averages to zero. This only requires that the qubit frequency is unchanged
when the two dots are exchanged, as for a~$C_2$-symmetric device, and that
the circle is symmetric under this exchange.
While each~$\kappa_i$ averages to zero, the product~$\kappa_p\kappa_q$ keeps a
finite average. For two qubits modulated in phase,
$\langle\kappa_p\kappa_q\rangle=\kappa_{A,p}\kappa_{A,q}/2+\kappa_{B,p}\kappa_{B,q}$.
If the modulation of qubit~$q$ is delayed by~$\vartheta/2\omega_{\rm d}$,
the average becomes~$\langle\kappa_p\kappa_q\rangle
    =\kappa_{A,p}\kappa_{A,q}\cos(\vartheta)/2
    +\kappa_{B,p}\kappa_{B,q}\cos(\vartheta/2).$
The coupling can thus also be tuned by the relative timing of the two
modulations.

In the instantaneous eigenbasis of each qubit, we
write~$\tau_x=\cos\beta\,\tilde\tau_x+\sin\beta\,\tilde\tau_z$,
where~$\tan\beta=\delta B/J$ is the tilt of the qubit axis
away from~$\hat{\bm m}$. Averaging over one drive period
and applying the rotating-wave approximation to
Eq.~\eqref{eq:H_int} yields
\begin{equation}\label{eq:H_pq}
    H_{pq}=g_{xx}\left(\tilde\tau_{+,p}\tilde\tau_{-,q}
    +\tilde\tau_{-,p}\tilde\tau_{+,q}\right)\\
    +g_{zz}\,\tilde\tau_{z,p}\tilde\tau_{z,q},
\end{equation}
with~$g_{xx}=-\langle\kappa_p\kappa_q\cos\beta_p\cos\beta_q\rangle/E_{J}$
and~$g_{zz}=-\langle\kappa_p\kappa_q\sin\beta_p\sin\beta_q\rangle/E_{J}$.
The mixed~$XZ$ and~$ZX$ terms and the counter-rotating
contributions of the~$XX$ interaction oscillate at the
qubit frequency and twice the qubit frequency,
respectively, and are neglected.
For a static shift, the averages are replaced by the static values of~$\kappa_p$ and~$\kappa_q$.

For resonant qubits, the first term in Eq.~\eqref{eq:H_pq} exchanges an excitation between them and produces an iSWAP gate after~$t_{\rm iSWAP}=\pi\hbar/(2\abs{g_{xx}})$. Since~$\kappa$ arises from virtual processes that combine several tunneling
and pairing amplitudes (Sec.~\ref{sec:eff_ham}), it is small compared with
the exchange~$J$. With~$g_{xx}\propto\kappa_A^2/E_J$, the two-qubit gate is
therefore slow compared with single-qubit gates. Larger CAR amplitudes or
interdot tunneling increase~$\kappa_A$ and thus speed up the gate
quadratically. 

In practice, idle qubits may retain a weak residual coupling, for instance
due to deviations from the~$C_2$ symmetry. Tuning the lead barriers
asymmetrically restores a vanishing~$\kappa$ at the detuning sweet spot
(Appendix~\ref{app:asymmetry}), while detuning the idle qubits from each
other suppresses the effect of any remaining coupling. The pair to be
coupled can be brought into resonance by adjusting its exchange~$J$
electrically. Since~$\kappa$ acts along the same axis as the Zeeman gradient, the coupling is mainly transverse for~$\abs{J}\gg\abs{\delta B}$, where the excitation-exchange term yields an iSWAP gate on resonance and the~$ZZ$ term
is suppressed by~$(\delta B/J)^2$. Conversely, detuning the two qubits from each other suppresses excitation exchange and leaves the~$ZZ$ coupling, which yields a controlled-phase gate. Its strength is reduced by the same factor, so that a fast controlled-phase gate requires~$\abs{\delta B}$ comparable to~$\abs{J}$.

We tested Eq.~\eqref{eq:H_pq} against a numerical simulation [Fig.~\ref{fig:architecture}(d)]. Each qubit is described by the effective Hamiltonian obtained by projecting the ground-orbital model of Sec.~\ref{sec:model} onto the qubit states, evaluated along the modulation path without further approximation. The qubits are coupled through Eq.~\eqref{eq:H_int}. Their levels follow Eq.~\eqref{eq:circle}
with~$A=0.35\,U$ and~$\omega_{\rm d}\approx0.04\,\omega_{\rm q}$, which gives
a gradient amplitude~$\kappa_A\approx0.01\,\hbar\omega_{\rm q}$. We integrate
the time-dependent Schr\"odinger equation without averaging over the
modulation or applying the rotating-wave approximation.
The populations follow the predicted excitation exchange with deviations
below~$10^{-4}$. These deviations oscillate at~$4\omega_{\rm d}$, since the
product~$\kappa_p\kappa_q\propto1+\cos4\omega_{\rm d}t$ contains an
oscillating part that is dropped due to averaging in Eq.~\eqref{eq:H_pq}. 
Mixed terms, such as the~$XZ$ or~$ZX$ interaction, which are neglected in
Eq.~\eqref{eq:H_pq} as well, transfer less than~$10^{-5}$ of the population
to~$\ket{00}$ and~$\ket{11}$. The residual $ZZ$ interaction contributes an additional conditional phase that is invisible in the population
dynamics but can be suppressed by increasing the interdot
tunnel coupling $t$ and thereby the exchange $J$.

Only modulated qubits couple appreciably, so any pair can be entangled directly. The
array thus provides all-to-all connectivity without dedicated
couplers. Pairs whose levels are modulated at different drive frequencies remain
mutually decoupled, since the cross terms average to zero. Gates on
disjoint pairs can therefore in principle run in parallel.

\subsection{Operation via the phase}\label{sec:phase_operation}

The superconducting phase offers an additional control knob for single-qubit
gates. A phase drive~$\delta\varphi(t)$ couples to the qubit
through~$K=-\kappa\tau_x$. Since~$\kappa=0$ at the idle point, a phase drive
alone has no effect there. We therefore combine it with the level modulation
of Eq.~\eqref{eq:circle}, for which~$\kappa(t)$ oscillates
at~$2\omega_{\rm d}$. A phase
drive~$\delta\varphi(t)=\delta\varphi_0\cos[(\bar\omega_{\rm q}+2\omega_{\rm d})t]$
then has a resonant component, where~$\bar\omega_{\rm q}$ is the qubit
frequency averaged over one modulation period. To leading order, it drives
Rabi oscillations with
frequency~$\Omega_{\rm R}\simeq\abs{\delta\varphi_0\kappa_A\cos\beta}/2\hbar$.
As for the two-qubit gates, the first-order protection against slow level
noise and phase noise is retained. Unlike the exchange modulation of
Sec.~\ref{sec:single_qubit_gates}, the phase drive does not rely on the
gradient~$\delta B$. 

In the architecture of Fig.~\ref{fig:architecture}(a), a phase drive applied
to the common junction reaches all qubits. Since idle qubits have~$\kappa=0$,
they do not respond to it to first order. A single drive can therefore remain
on permanently, while individual qubits are addressed by modulating their dot
levels. The phase of this modulation relative to the drive sets the rotation
axis. To second order in the drive amplitude, the phase dependence of the
remaining coefficients shifts the qubit frequencies, which can be calibrated.

The phase also allows a readout through the circuit, as for Andreev spin
qubits~\cite{haysCoherentManipulationAndreev2021,pita-vidalDirectManipulationSuperconducting2023}.
The curvature of the qubit energy with respect to the phase depends on the
qubit state and thus shifts the frequency of the common transmon. In the
architecture of Fig.~\ref{fig:architecture}(a), however, all qubits
connected to the transmon contribute to this shift. A selective readout of 
individual qubits is therefore not possible in this way. 
It would require an additional circuit element, such as a resonator,
that couples to the phase across a single qubit.

\section{Microscopic model}\label{sec:model}

We now connect Eq.~\eqref{eq:eff_ham} to a minimal model of the device in Fig.~\ref{fig:AST_setup}(a). The model takes quantities that are typically known or tunable in experiment as inputs, such as the charging energy, the tunnel couplings and the induced pairing. 
We recover the general form of the Hamiltonian predicted in Sec.~\ref{sec:AST} and show how each coefficient arises from tunneling and Andreev processes and how it scales with these parameters. Given the approximations involved, the resulting values should be read as order-of-magnitude estimates rather than quantitative predictions.

\subsection{Model}\label{sec:model_ham}

Each dot~$j=\mathrm{L,R}$ hosts a ground orbital and an excited orbital,
labeled by~$\nu=\mathrm{g,e}$, with orbital energies~$\epsilon_{j\nu}$. Two electrons
in the same orbital cost the charging energy~$U$, while two electrons in
different orbitals of the same dot cost~$U'$. The level offsets of
Sec.~\ref{sec:AST_heff} are~$\xi_j=\epsilon_{j\rm g}+U/2$. The Zeeman
field~$\bm b_j^{\rm Z}$ acts on dot~$j$. We neglect the interdot charging energy, which only shifts the energies of
the charge states. We also neglect Hund's coupling. Within a dot, it acts
only when an excited orbital is occupied and thus modifies the effective
couplings derived below without changing their form. Between the dots, direct exchange can renormalize the phase-independent exchange coefficients~$J_{\rm ex}$ and~$\Lambda_0$. Interdot tunneling is described by
\begin{equation}\label{eq:interdot_tunneling}
    H_T=\sum_{\nu\nu'}t_{\nu\nu'}\,
    d^\dagger_{\mathrm{L}\nu}V_{\nu\nu'}\,d_{\mathrm{R}\nu'}
    +\mathrm{h.c.},
\end{equation}
where~$d^\dagger_{j\nu}=(d^\dagger_{j\nu\uparrow},d^\dagger_{j\nu\downarrow})$ and $d^\dagger_{j\nu\sigma}$ creates an electron with spin $\sigma$ in orbital $\nu$ on dot $j$.

Finite spin rotations~$V_{\nu\nu'}\in SU(2)$ can result
from spin-orbit coupling. We take the Zeeman fields to
be aligned with the spin-rotation axis of interdot
tunneling between the ground orbitals, such that
$V_{\rm gg}=e^{i\alpha\sigma_z}$.
This choice is consistent with the~$C_2$ symmetry of
Sec.~\ref{sec:AST_heff}, since the rotation reverses both
the tunneling direction and the sign of~$\sigma_z$.
With~$t\equiv t_{\rm gg}$, this yields the spin-conserving and spin-rotating
amplitudes~$t_\parallel=t\cos\alpha$ and~$t_\perp=t\sin\alpha$ of
Fig.~\ref{fig:AST_setup}(a). Interdot tunneling between the ground orbitals thus conserves the spin projection along~$z$.
A misalignment by an angle~$\vartheta_B$ lets interdot tunneling couple the doubly
occupied singlets to~$\ket{T_\pm}$ with an amplitude of
order~$t\sin\alpha\sin\vartheta_B$. The resulting anticrossings have to be
passed quickly during initialization and readout, as in conventional
singlet-triplet qubits with strong spin-orbit coupling.

Each dot couples to its own~$s$-wave superconducting lead, described by a BCS
Hamiltonian~$H_{\rm S}$ with gap~$\abs{\Delta}$ and phase~$\varphi_j$,
where~$\varphi=\varphi_{\rm L}-\varphi_{\rm R}$. The coupling reads
\begin{equation}\label{eq:lead_tunneling}
    H_{\rm SD}=\sum_{j\nu k}w_{j\nu}\,
    d^\dagger_{j\nu}U_{j\nu}\,c_{jk}+\mathrm{h.c.},
\end{equation}
where~$c^\dagger_{jk}=(c^\dagger_{jk\uparrow},c^\dagger_{jk\downarrow})$ and $c^\dagger_{jk\sigma}$ creates an electron with momentum~$k$ and spin $\sigma$ in lead~$j$.
The matrix~$U_{j\nu}\in SU(2)$ again describes a spin rotation from spin-orbit
coupling. The full Hamiltonian is given in Appendix~\ref{app:car}.

\subsection{Local and crossed Andreev pairing}\label{sec:induced_pairing}

We consider the superconducting atomic limit~$\abs{\Delta}\to\infty$,
which yields the local and crossed Andreev processes in closed
form~\cite{bauerSpectralPropertiesLocally2007, mengSelfconsistentDescriptionAndreev2009,steffensenYuShibaRusinovBondQubitDouble2025}.
The structure of the resulting effective Hamiltonian is fixed by the
symmetries of Sec.~\ref{sec:AST_heff} and does not rely on this limit, as
long as the low-energy states remain predominantly in the~$(1,1)$ sector. 
We verified with a zero-bandwidth description of the leads at finite gap that the qubit behaves qualitatively the same and can be operated as described.
In the atomic limit, the leads induce pairing on each dot,
\begin{equation}\label{eq:infinite_gap}
    H_{\rm ind}^j=\frac{e^{i\varphi_j}}{2}\sum_{\nu\nu'}\Delta_{j\nu\nu'}\,
    d^\dagger_{j\nu}U_{j\nu}U^\dagger_{j\nu'}(i\sigma_y)
    (d^\dagger_{j\nu'})^T+\mathrm{h.c.},
\end{equation}
with~$\Delta_{j\nu\nu'}=\pi\rho_jw_{j\nu}w_{j\nu'}$ and~$\rho_j$ the
normal-state density of states of lead~$j$. Pairing within one orbital is a
pure spin singlet, since~$U_{j\nu}U^\dagger_{j\nu}=\openone$. Pairing
between the two orbitals, in contrast, acquires a triplet component from the
relative spin rotation~$U_{j\rm g}U^\dagger_{j\rm e}$.

We next eliminate the excited orbitals. Occupying an excited orbital costs
the orbital splitting and the interorbital charging energy~$U'$ for each
electron in the ground orbital of the same dot. This cost therefore differs
between CAR processes that add a Cooper pair to the empty ground orbitals
and those that add it to ground orbitals holding two electrons. We denote
the two energies by~$E_0$ and~$E_2$ and assume that both exceed the
tunneling and pairing amplitudes. 

Apart from shifts of the levels and the charging energy, which we absorb
into~$\xi_j$ and~$U$, the elimination generates effective CAR between the ground orbitals [Fig.~\ref{fig:AST_setup}(a)].
A Cooper pair from lead~$j$ splits between the two orbitals of dot~$j$. The
electron in the excited orbital then tunnels into the ground orbital of the
other dot. Since the excited orbitals are integrated out, this second-order
process appears as a single CAR amplitude between the ground orbitals.
Analogous processes via the ground orbitals alone are not included in this
amplitude. A pair that enters the ground orbital of one dot, followed by
interdot tunneling, is described explicitly by local pairing and~$t$
via~$\ket{S_{20}}$ and~$\ket{S_{02}}$. 

Sequential tunneling of the two electrons of a pair leaves a quasiparticle in the lead and is absent in the atomic limit. Since the leads thus exchange only Cooper pairs with the dots, the Hamiltonian conserves the parity of the dot occupation. We restrict to the even sector, which contains the qubit states. The resulting Hamiltonian of the ground orbitals thus contains the local
pairing~$\Delta^{\rm loc}_j\equiv\Delta_{j\rm gg}$ together with the CAR term
\begin{equation}\label{eq:car}
    H_{\rm CAR}=\sum_j e^{i\varphi_j}\left(\Gamma_j^{(0)}\,\mathcal C_j^\dagger P_0
+\Gamma_j^{(2)}\,P_4\,\mathcal C_j^\dagger\right)+\mathrm{h.c.},
\end{equation}
where~$\mathcal C_j^\dagger=d^\dagger_{\rm Lg}R_j(i\sigma_y)(d^\dagger_{\rm Rg})^T$ creates one electron in each ground orbital, with the spin structure set by~$R_j$, and~$P_N$ projects onto states with~$N$ electrons in the ground orbitals. Thus~$\Gamma_j^{(0)}$ adds a pair to the empty ground orbitals, coupling~$\ket{0,0}$ to the~$(1,1)$ states, while~$\Gamma_j^{(2)}$ completes their filling, coupling the~$(1,1)$ states to~$\ket{2,2}$.
To leading order in the couplings to the excited orbitals, the amplitudes are~$\Gamma^{(N)}_{\rm R}=\Delta_{\rm Rge}t_{\rm ge}/E_N$ and~$\Gamma^{(N)}_{\rm L}=\Delta_{\rm Leg}t_{\rm eg}/E_N$. This holds for~$E_N$ large compared to these couplings and to the energy differences between the ground-orbital states involved. The spin
rotation~$R_j\in SU(2)$ combines the rotations of the lead tunneling and
the interorbital tunneling (see Appendix~\ref{app:car}). It therefore generally
differs from~$V_{\rm gg}$.

In the following, we consider a~$C_2$-symmetric device
with~$\Delta^{\rm loc}_{\rm L}=\Delta^{\rm loc}_{\rm R}\equiv\Delta_{0}$
and~$\Gamma^{(N)}_{\rm L}=\Gamma^{(N)}_{\rm R}\equiv\Gamma_N$. 
We further assume that all spin rotations share a common axis, as for a
spin-orbit field of uniform direction, which gives~$R_{\rm L}=R_{\rm R}
=e^{i\theta\sigma_z}$, where~$\theta$ is the combined spin-rotation angle of
the lead and the interorbital tunneling. Spin is then conserved along this
axis, so that~$\ket{T_\pm}$ decouple from the qubit states. Rotation axes
that differ between the tunneling paths couple~$\ket{T_\pm}$ weakly to the
qubit states, similar to a misaligned Zeeman field, but leave the mechanism
for~$\kappa$ intact.

\subsection{Effective qubit Hamiltonian}\label{sec:eff_ham}

The even-parity sector of the ground orbitals with~$S_z=0$ contains six
states. These are the qubit states~$\ket{S}$ and~$\ket{T_0}$, the doubly
occupied singlets~$\ket{S_{20}}$ and~$\ket{S_{02}}$, the empty
state~$\ket{0,0}$ and the fully occupied state~$\ket{2,2}$. Interdot tunneling admixes~$\ket{S_{20}}$ and~$\ket{S_{02}}$ into the qubit states. Local pairing admixes~$\ket{0,0}$ and~$\ket{2,2}$ into these
two states, while CAR admixes them directly into the qubit states. The two
lowest states thus remain well separated from the others and encode the
qubit, but are not purely in the~$(1,1)$ sector. We eliminate the four charge states~$\ket{S_{20}}$, $\ket{S_{02}}$, $\ket{0,0}$ and~$\ket{2,2}$ by a Schrieffer-Wolff transformation to second order in~$t$ and~$\Gamma_N$, which couple them to the~$(1,1)$ states. The local pairing~$\Delta_0$ acts only within the charge states and is treated exactly. This reproduces
Eq.~\eqref{eq:eff_ham}. All coefficients are listed in Appendix~\ref{app:coefficients} in terms of
the detuning~$\delta\xi$ and the mean offset~$\bar\xi$ introduced in
Sec.~\ref{sec:AST_heff}. Here, we discuss the two coefficients that are central for the qubit operation.

Both leads create the same pair of electrons in the two ground orbitals.
For a~$C_2$-symmetric device, their CAR amplitudes are equal up to the
relative phase factor~$e^{i\varphi}$ for each~$N$, so that the total CAR term in
Eq.~\eqref{eq:car} is proportional to~$1+e^{i\varphi}$. At~$\varphi=\pi$, the
two contributions cancel and CAR drops out of the Hamiltonian. The exchange
is then mediated by interdot tunneling alone,
\begin{equation}\label{eq:J_micro}
    J=-\frac{2t^2U\left(\bar\xi^2-U^2/4+\Delta^2_{0}\right)}{\mathcal D},
\end{equation}
with~$\mathcal D=(\bar\xi^2-U^2/4)(U^2-\delta\xi^2)+U^2\Delta^2_{0}$.
At~$\delta\xi=0$, it reduces to~$J=-2t^2/U$, independent of~$\bar\xi$,
$\Delta_{0}$ and the CAR amplitudes. In the atomic limit, this is the exchange of a DQD
without superconducting leads~\cite{burkardCoupledQuantumDots1999}. The
angle~$\alpha$ of the exchange axis~$\hat{\bm m}$ coincides with the
spin-orbit angle of the interdot tunneling.

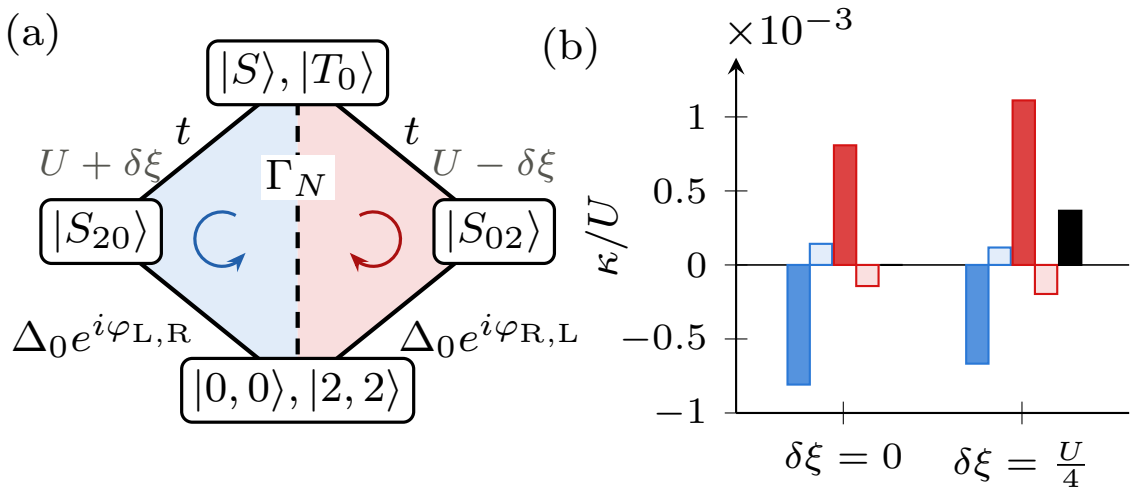
\begin{figure}[t]
    \centering
    \begin{tikzpicture}[
        st/.style={draw=black,fill=white,line width=0.6pt,rounded corners=2pt,
            inner sep=2pt,font=\footnotesize},
        cp/.style={line width=0.8pt},
        lb/.style={font=\footnotesize},
        en/.style={font=\scriptsize,inkgray}]
        \coordinate (Q) at (0,2.05);
        \coordinate (L) at (-1.3,1.0);
        \coordinate (R) at (1.3,1.0);
        \coordinate (B) at (0,-0.05);
        % loops
        \fill[scblue!14] (Q) -- (L) -- (B) -- cycle;
        \fill[accent!14] (Q) -- (R) -- (B) -- cycle;
        \draw[-{Stealth[length=1.3mm]},scblue!80!black,line width=0.6pt]
            (-0.5,0.95) ++(60:0.18) arc (60:330:0.18);
        \draw[-{Stealth[length=1.3mm]},accent!80!black,line width=0.6pt]
            (0.5,0.95) ++(120:0.18) arc (120:-150:0.18);
        % couplings
        \draw[cp] (Q) -- node[above left=-2pt,lb]{$t$} (L);
        \draw[cp] (Q) -- node[above right=-2pt,lb]{$t$} (R);
        \draw[cp] (L) -- node[below left=-3pt,lb]{$\Delta_0 e^{i\varphi_{\rm L,R}}$} (B);
        \draw[cp] (R) -- node[below right=-3pt,lb]{$\Delta_0 e^{i\varphi_{\rm R,L}}$} (B);
        \draw[cp,densely dashed] (Q) -- node[pos=0.33,fill=white,inner sep=0.8pt,lb]{$\Gamma_N$} (B);
        % states
        \node[st] at (Q) {$\ket{S},\ket{T_0}$};
        \node[st] at (L) {$\ket{S_{20}}$};
        \node[st] at (R) {$\ket{S_{02}}$};
        \node[st] at (B) {$\ket{0,0},\ket{2,2}$};
        \node[en,above=6pt] at (L) {$U+\delta\xi$};
        \node[en,above=6pt] at (R) {$U-\delta\xi$};
        \node[font=\footnotesize,anchor=north west,inner sep=0pt] at (-1.95,2.45) {(a)};
        % ---- (b) loop contributions
        \begin{axis}[at={(2.9cm,-0.2cm)}, anchor=south west,
            scale only axis, width=2.6cm, height=2.35cm,
            ybar=0pt, bar width=4.2pt, ymin=-1, ymax=1.4,
            xtick={0,1}, xticklabels={$\delta\xi=0$,$\delta\xi=\frac{U}{4}$},
            xmin=-0.6, xmax=1.6,
            ytick={-1,-0.5,0,0.5,1}, yticklabels={$-1$,$-0.5$,$0$,$0.5$,$1$}, ylabel={$\kappa/U$},
            ylabel style={font=\footnotesize,yshift=-8pt},
            tick label style={font=\scriptsize},
            axis line style={black,line width=0.4pt}, tick style={black},
            axis x line=bottom, axis y line=left, x axis line style={-},
            enlarge x limits=false, clip=false]
            \draw[black,line width=0.3pt] (axis cs:-0.6,0) -- (axis cs:1.6,0);
            \node[font=\footnotesize] at (-0.3,1.6) {$\times 10^{-3}$};
            \addplot[fill=scblue!80,draw=scblue] coordinates {(0,-0.8082) (1,-0.6669)};
            \addplot[fill=scblue!13,draw=scblue] coordinates {(0,0.1426) (1,0.1177)};
            \addplot[fill=accent!80,draw=accent] coordinates {(0.01,0.8082) (1.01,1.1115)};
            \addplot[fill=accent!13,draw=accent] coordinates {(0.01,-0.1426) (1.01,-0.1961)};
            \addplot[fill=black,draw=black] coordinates {(0.02,0) (1.02,0.3661)};
            \node[font=\footnotesize,anchor=north west,inner sep=0pt] at (rel axis cs:-0.5,1.09) {(b)};
        \end{axis}
    \end{tikzpicture}
        \caption{Origin of the phase-induced field~$\kappa$.
        (a) Closed loops of interdot tunneling~$t$, local pairing~$\Delta_0$
        and CAR~$\Gamma_N$ (dashed) that couple~$\ket{S}$ and~$\ket{T_0}$. Blue
        (red) loops pass through~$\ket{S_{20}}$ ($\ket{S_{02}}$), whose charge
        excitation energy is~$U+\delta\xi$ ($U-\delta\xi$).
        (b) Contributions of the four loops for the parameters of
        App.~\ref{app:parameters} at a finite mean offset~$\bar\xi/U=0.35$ and for~$\Gamma_0 = \Gamma_2$.
        Dark (light) bars denote loops via~$\ket{0,0}$ ($\ket{2,2}$). The black
        bar is the total~$\kappa$.}
    \label{fig:kappa_loops}
\end{figure}

The phase-induced gradient~$\kappa$ is the difference between the
phase-induced fields on the two dots (see Sec.~\ref{sec:AST_heff}). We find
\begin{equation}\label{eq:kappa_micro}
    \kappa=\frac{4\Delta_0\bar\Gamma t\sin(\theta-\alpha)}{\mathcal D}\,
    \delta\xi\,(\bar\xi-\bar\xi^\ast),\qquad
    \bar\xi^\ast=\frac{U}{4}\,\frac{\delta\Gamma}{\bar\Gamma},
\end{equation}
with~$\bar\Gamma=(\Gamma_0+\Gamma_2)/2$ and~$\delta\Gamma = \Gamma_2 - \Gamma_0$.
The properties of~$\kappa$ follow from the loops in Fig.~\ref{fig:kappa_loops}(a).
The matrix element between~$\ket{S}$ and~$\ket{T_0}$ arises from closed
paths that combine interdot tunneling, local pairing and CAR. A finite~$\kappa$
thus requires all three processes. Each loop is proportional
to~$\sin(\theta-\alpha)$ and vanishes without a mismatch between the spin
rotations of CAR and interdot tunneling. The excited orbitals provide both
the CAR process and this mismatch. Loops via~$\ket{S_{20}}$ and~$\ket{S_{02}}$ are images of each other
under~$C_2$ and contribute with opposite signs [see Fig.~\ref{fig:kappa_loops}(b)]. They cancel at~$\delta\xi=0$,
while a finite detuning brings one of the two charge states closer in
energy. This makes~$\kappa$ odd in~$\delta\xi$, in agreement with the 
symmetry argument of Sec.~\ref{sec:AST_heff}. Loops via~$\ket{0,0}$ and~$\ket{2,2}$ likewise contribute with opposite
signs and carry the amplitudes~$\Gamma_0$ and~$\Gamma_2$, respectively. For
$\Gamma_0=\Gamma_2$, they cancel at~$\bar\xi=0$, where the two states cost
the same energy. Unequal amplitudes break particle-hole symmetry and shift
this cancellation rigidly to~$\bar\xi=\bar\xi^\ast$.

Equation~\eqref{eq:kappa_micro} captures the dependence of~$\kappa$ on all
parameters. For quantitative estimates, we instead diagonalize the
Hamiltonian of the six ground-orbital states introduced above, without the
Schrieffer-Wolff expansion. This yields a slightly smaller~$\kappa$.

\section{Conclusion}\label{sec:conclusion}

We have proposed the Andreev singlet-triplet qubit, a singlet-triplet qubit
in a series DQD Josephson junction. Symmetry arguments fix
the form of its effective Hamiltonian. The central term is the phase-induced
gradient~$\kappa$, which couples the two qubit states and is controlled by
the dot levels. At the phase~$\varphi=\pi$ and with~$\kappa$ switched off, the
device is a conventional singlet-triplet qubit that is protected to first
order against detuning and phase noise. Initialization, single-qubit gates
and readout by Pauli spin blockade then follow established protocols.
Modulating the dot levels switches on~$\kappa$ and couples any pair of qubits
connected to a common Josephson junction, while all phases stay fixed.

The phase-induced gradient requires spin-orbit coupling and crossed Andreev
reflection via excited orbitals. Without either of them,~$\kappa$ vanishes
and the phase enters only through the~$\cos\varphi$ terms of
Eq.~\eqref{eq:eff_ham}. The device then still operates as a singlet-triplet
qubit at~$\varphi=\pi$, but the qubits do not couple through the common
junction at this phase. A coupling then requires moving the phase away
from~$\pi$, where the exchange term~$J_z\cos\varphi\,\tau_z$ provides a
state-dependent supercurrent. This comes at the cost of a first-order
sensitivity to phase noise.

This limit connects our proposal to the superconducting singlet-triplet
qubit of Ref.~\cite{lotkovSuperconductingSinglettripletQubits2026}. There,
two dots with a single orbital each are placed in parallel in one Josephson
junction. The phase couples to the qubit through a Cooper-pair-mediated exchange and
thus acts along a single qubit axis. Gates are performed by moving the fluxes away from
the idle point~$\varphi=\pi$, while the qubits are read out jointly through a
transmon. In the series geometry considered here, the phase stays fixed,
gates are driven by gate voltages and each qubit is read out individually. In
turn, our mechanism requires spin-orbit coupling and excited dot orbitals.

Several aspects go beyond the model used here. We evaluated the
coefficients in the superconducting atomic limit. A finite gap leaves the
form of the effective Hamiltonian unchanged but modifies its coefficients.
It also reduces the range of dot levels over which each dot holds a single
electron, which limits the modulation amplitude and thereby the coupling
strength. More generally, the two-qubit gates are slow compared with those
based on direct exchange, since the phase-induced field is of higher order
in the tunneling and pairing amplitudes. Their fidelity therefore relies on
the protection against detuning and phase noise and on long spin
coherence, for instance in materials with nuclear-spin-free isotopes or
with dynamical decoupling during the gate. Unequal CAR amplitudes for the
empty and the fully occupied DQD shift the idle point to~$\bar\xi^*$. Further breaking of particle-hole
symmetry can leave a first-order sensitivity to noise of the mean offset
during two-qubit gates. Deviations from the~$C_2$ symmetry mainly leave a
weak residual coupling between idle qubits, which detuning them from each
other renders off-resonant (Appendix~\ref{app:asymmetry}). 

All ingredients of the AST qubit have been demonstrated individually.
Proximitized double quantum dots with crossed Andreev reflection have been realized in hybrid
nanowires~\cite{dvirRealizationMinimalKitaev2023,wangSingletTripletCooper2022}.
Andreev spin qubits have been coupled to transmons and to each
other~\cite{pita-vidalDirectManipulationSuperconducting2023,pita-vidalStrongTunableCoupling2024}.
The AST qubit combines these elements with the established operation of
singlet-triplet qubits. It thus offers a route toward arrays of spin qubits
with long-range, electrically switchable connectivity.

\begin{acknowledgments}
The authors thank Gorm Ole Steffensen for useful discussions. 
M.P. and J.D. acknowledge funding from the Research Council of Norway (RCN) through Grant No.~353894. M.L. and W.S. acknowledge funding from the European Research Council (ERC) under the European Union’s Horizon 2020 research and innovation program under Grant Agreement No. 856526, the Swedish Research Council under Grant Agreement No. 2024-05491, and NanoLund.
\paragraph*{AI disclosure.} We used Claude Opus 5.5 (Anthropic) to assist with the
numerical implementation of the Schrieffer-Wolff transformation, as well as with language editing and manuscript review.
\end{acknowledgments}

\appendix

\section{Crossed Andreev reflection via excited orbitals}\label{app:car}

The full Hamiltonian is~$H=H_{\rm D}+H_T+H_{\rm S}+H_{\rm SD}$, with the
interdot tunneling~$H_T$ of Eq.~\eqref{eq:interdot_tunneling}, the BCS
Hamiltonian~$H_{\rm S}$ of the leads and the lead tunneling~$H_{\rm SD}$ of
Eq.~\eqref{eq:lead_tunneling}. The isolated dots are described by
\begin{equation}\label{eq:H_dots_full}
    \begin{aligned}
        H_{\rm D}=&\sum_{j\nu\sigma}\epsilon_{j\nu}n_{j\nu\sigma}
        +\sum_{j\nu}b^{\rm Z}_{j,z}\left(n_{j\nu\uparrow}-n_{j\nu\downarrow}\right) \\
        &+U\sum_{j\nu}n_{j\nu\uparrow}n_{j\nu\downarrow}
        +U'\sum_jn_{j\rm g}n_{j\rm e},
    \end{aligned}
\end{equation}
where~$n_{j\nu\sigma}=d^\dagger_{j\nu\sigma}d_{j\nu\sigma}$
and~$n_{j\nu}=n_{j\nu\uparrow}+n_{j\nu\downarrow}$. In the
superconducting atomic limit, the leads are replaced by the induced
pairing~$H_{\rm ind}^j$ of Eq.~\eqref{eq:infinite_gap}. The dots are then
described by~$H_{\rm D}+V$ with~$V=H_T+\sum_jH_{\rm ind}^j$.

We split~$V=V_0+V_++V_-$ into terms that preserve, increase and decrease
the occupation of the excited orbitals. With the projector~$P_{\rm g}$ onto
states with empty excited orbitals, the effective Hamiltonian to second
order is
\begin{equation}\label{eq:H_g}
    H_{\rm g}=P_{\rm g}(H_{\rm D}+V_0)P_{\rm g}
    +P_{\rm g}V_-\frac{1-P_{\rm g}}{E-H_{\rm D}}V_+P_{\rm g}.
\end{equation}
The second-order term contains three types of processes. If both~$V_+$
and~$V_-$ stem from~$H_T$, an electron tunnels into an excited orbital and
back. Since~$V_{\nu\nu'}V^\dagger_{\nu\nu'}=\openone$, this only
renormalizes the levels. The same holds if both stem from~$H_{\rm ind}^j$,
where a pair is created and annihilated again. Mixed processes, in contrast,
combine interorbital pairing on one dot with interorbital tunneling to the
other dot, for instance~$\ket{0;0}\to\ket{0;\mathrm{g}\mathrm{e}}\to\ket{\mathrm{g};\mathrm{g}}$.
They generate the CAR term of Eq.~\eqref{eq:car}.

Let~$N=0,2$ denote the number of electrons occupying the two ground orbitals before a Cooper pair is added. We denote by~$P_N$ the projector onto states with exactly~$N$ electrons in these orbitals. As discussed in Sec.~\ref{sec:induced_pairing}, the energy cost~$E_N$ of the virtual intermediate state depends on~$N$ through the interorbital charging energy~$U'$. For~$E_N$ large compared with the energy differences
between the ground-orbital states involved, the CAR term originating from lead~$j$ is
\begin{equation}\label{eq:car_derivation}
    H_{\rm CAR}^j\simeq
    -\sum_{N=0,2}\frac{1}{E_N}P_{\rm g}
    H_T^{\rm ge}H_{\rm ind}^{j,\rm ge}
    P_N P_{\rm g}+\mathrm{h.c.},
\end{equation}
where~$H_T^{\rm ge}$ and~$H_{\rm ind}^{j,\rm ge}$ are the interorbital terms of Eqs.~\eqref{eq:interdot_tunneling} and~\eqref{eq:infinite_gap}, respectively.
Evaluating the product and using~$\mathcal C_j^\dagger P_2=P_4\mathcal C_j^\dagger$ yields Eq.~\eqref{eq:car} with the amplitudes given in
Sec.~\ref{sec:induced_pairing} and the spin rotations
\begin{equation}\label{eq:car_rotation}
    R_{\rm R}=-V_{\rm ge}U_{\rm Re}U^\dagger_{\rm Rg},\qquad
    R_{\rm L}=-U_{\rm Lg}U^\dagger_{\rm Le}V_{\rm eg}.
\end{equation}
For a~$C_2$-symmetric device with all spin rotations about the common~$z$ axis, as assumed in
Sec.~\ref{sec:induced_pairing}, we have~$V_{\rm ge}=V_{\rm eg}$ and~$U_{\rm L\nu}=U^\dagger_{\rm R\nu}$.
Since all spin rotations commute, it follows that~$R_{\rm L}=R_{\rm R}$.

For~$E_N$ comparable to the charging energy, as for the parameters of Appendix~\ref{app:parameters}, the excited orbitals and the charge states lie at similar energies. The ground-orbital model is then not a separate low-energy description but a convenient way to organize the processes. Our results only require the~$(1,1)$ states to lie well below both. The varying energy denominators renormalize the amplitudes~$\Gamma_N$ by factors of order unity but leave the operator form of the CAR term unchanged.

\section{Coefficients of the effective Hamiltonian}\label{app:coefficients}

For the~$C_2$-symmetric model of Sec.~\ref{sec:induced_pairing}, the
Schrieffer-Wolff transformation yields the coefficients of
Eq.~\eqref{eq:eff_ham}. With~$\mathcal D$ as in Eq.~\eqref{eq:J_micro},
$\bar\Gamma=(\Gamma_0+\Gamma_2)/2$ and~$\bar\xi^*$ as in
Eq.~\eqref{eq:kappa_micro}, we define~$X=U^2-\delta\xi^2-4\Delta_0^2$,
$\tilde X=X+4(U^2-\delta\xi^2)\,\bar\xi^*(\bar\xi^*-2\bar\xi)/U^2$
and~$Y=4\bar\xi^2-U^2+2\Delta_0^2$. The coefficients read
\begin{align}
    \begin{split}
        J_{\rm ex}=\frac{U}{\mathcal D}\big[\tilde X\bar\Gamma^2\cos2\theta &-\tfrac12Yt^2\cos2\alpha\\
        &-4\Delta_0(\bar\xi-\bar\xi^*)t\bar\Gamma\cos(\alpha+\theta)\big],
    \end{split}
\end{align}
\begin{align}
    \begin{split}
        J_z=\frac{U}{\mathcal D}\big[\tilde X\bar\Gamma^2\cos2\theta &+\Delta_0^2t^2\cos2\alpha\\
        &-4\Delta_0(\bar\xi-\bar\xi^*)t\bar\Gamma\cos(\alpha+\theta)\big],
    \end{split}
\end{align}
\begin{align}
    \begin{split}
        \Lambda_0=\frac{U}{\mathcal D}\big[\tilde X\bar\Gamma^2\sin2\theta &-\tfrac12Yt^2\sin2\alpha\\
        &-4\Delta_0(\bar\xi-\bar\xi^*)t\bar\Gamma\sin(\alpha+\theta)\big],
    \end{split}
\end{align}
\begin{align}
    \begin{split}
        \Lambda_y=\frac{U}{\mathcal D}\big[\tilde X\bar\Gamma^2\sin2\theta &+\Delta_0^2 t^2\sin2\alpha \\
        &-4\Delta_0(\bar\xi-\bar\xi^*)t\bar\Gamma\sin(\alpha+\theta)\big],
    \end{split}
\end{align}
\begin{align}
    \begin{split}
        h_0=\frac{U}{\mathcal D}\big[\tilde X\bar\Gamma^2 &+\Delta_0^2t^2 \\
        &-4\Delta_0(\bar\xi-\bar\xi^*)t\bar\Gamma\cos(\alpha-\theta)\big],
    \end{split}
\end{align}
together with~$\kappa$ of Eq.~\eqref{eq:kappa_micro}. The combinations
entering at~$\varphi=\pi$ are~$J_{\rm ex}-J_z=J\cos2\alpha$
and~$\Lambda_0-\Lambda_y=J\sin2\alpha$, with~$J$ of
Eq.~\eqref{eq:J_micro}. All terms that depend on the CAR amplitudes cancel
in these combinations. For~$\Gamma_0=\Gamma_2$, one
has~$\bar\xi^*=0$ and~$\tilde X=X$.

\section{Parameter values}\label{app:parameters}

We express all energies in units of the charging energy~$U$. Throughout
this work, we use~$\Delta_0=0.2\,U$, $t=0.052\,U$,
$\Gamma_0=\Gamma_2=0.008\,U$ and~$\delta B=0.002\,U$, together with the
spin-rotation angles~$\alpha=20^\circ$ and~$\theta=-70^\circ$. Only the
difference of the two angles is physical, and the
choice~$\theta-\alpha=-90^\circ$ maximizes~$\abs{\sin(\theta-\alpha)}$. We
take equal CAR amplitudes for simplicity, so that~$\bar\xi^*=0$ and the idle
point lies at~$\xi_{\rm L}=\xi_{\rm R}=0$. There, adding or removing an
electron on either dot costs~$U/2$, so that the odd occupation of each dot
is most stable. These parameters give~$\abs{J}\approx5\times10^{-3}\,U$
and~$\hbar\omega_{\rm q}\approx0.011\,U$ at the idle point, with an admixture of the ground-orbital charge states of~$0.5\%$. Admixtures of the excited orbitals are of similar order. For the common transmon, we
take~$E_J=0.19\,U$ and~$E_C=0.007\,E_J$. Its plasma frequency then
exceeds the qubit frequency by a factor of about four.

For a charging energy~$U=1\,$meV, these values correspond
to~$\Delta_0=200\,\mu$eV and~$t=52\,\mu$eV, typical for proximitized InAs and
InSb nanowire quantum
dots~\cite{estradasaldanaSupercurrentDoubleQuantum2018,estradasaldanaTwoimpurityYuShibaRusinovStates2020,bargerbosSingletDoubletTransitionsQuantum2022,tenhaafTwositeKitaevChain2024}.
The spin-orbit angle~$\alpha=20^\circ$ corresponds
to~$t_\perp/t_\parallel\approx0.36$, within the range reported for InSb
devices~\cite{liuTunableSuperconductingCoupling2022,tenhaafTwositeKitaevChain2024}.
The gradient~$\delta B=2\,\mu$eV corresponds to a~$g$-factor difference of a
few percent at~$100\,$mT~\cite{nadj-pergeSpinorbitQubitSemiconductor2010,schroerFieldTuning$g$2011}.
We take~$\Gamma_0=\Gamma_2=8\,\mu$eV. This is consistent in order of magnitude with~$\Delta_{\rm ge}t_{\rm ge}/E_N$ for~$\Delta_{\rm ge}\sim 200\,\mu$eV, $t_{\rm ge}\sim 40\,\mu$eV and~$E_N$ of the order of the orbital spacing of~$1$ meV~\cite{estradasaldanaSupercurrentDoubleQuantum2018}. They are similar
to CAR amplitudes measured between dots coupled through a shared
superconductor~\cite{dvirRealizationMinimalKitaev2023,wangSingletTripletCooper2022}.
The transmon parameters correspond to~$E_J/h=45\,$GHz
and~$E_C/h=0.3\,$GHz, which gives~$\omega_p/2\pi\approx10\,$GHz. The idle
point then has~$\abs{J}/h=1.31\,$GHz and~$\omega_{\rm q}/2\pi=2.76\,$GHz.

\section{Effects of deviations from~$C_2$ symmetry}
\label{app:asymmetry}

Here we discuss how deviations from~$C_2$ symmetry affect the
phase-induced field at the idle point. 
In a symmetric device, the amplitudes connecting~$\ket{S}$ and~$\ket{T_0}$ via~$\ket{S_{20}}$ and~$\ket{S_{02}}$ [red and blue in Fig.~\ref{fig:kappa_loops}(a)]
cancel at the detuning sweet spot, so that~$\kappa$ vanishes there.
Without~$C_2$ symmetry, they generally
leave a residual field~$\kappa_0$, with the exception of unequal
charging energies. With the offsets generalized
to~$\xi_j=\epsilon_{j\rm g}+U_j/2$, the six-state model of
Sec.~\ref{sec:eff_ham} depends only on the average charging
energy~$U=(U_{\rm L}+U_{\rm R})/2$, so that unequal charging energies
leave~$\kappa=0$ at the sweet spot.

To illustrate the other deviations, we take~$\bar\xi=0$
and~$\Gamma_j^{(0)}=\Gamma_j^{(2)}\equiv\Gamma_j$, with rotations
$R_j=e^{i\theta_j\sigma_z}$ about a common axis. With~$\Delta_j\equiv\Delta^{\rm loc}_j$ and~$r_j=(\Gamma_j/\Delta_j)\sin(\theta_j-\alpha)$, a
Schrieffer--Wolff transformation to first order in the
asymmetries gives
\begin{equation}\label{eq:kappa_asymmetry}
    \kappa_0\simeq
    \frac{4t\Delta_0^2}{U^2-4\Delta_0^2}
    \left[
    r_{\rm R}-r_{\rm L}
    -\frac{\Delta_{\rm L}^2-\Delta_{\rm R}^2}{U^2}
    (r_{\rm R}+r_{\rm L})
    \right],
\end{equation}
where~$\Delta_0$ now denotes the mean of~$\Delta^{\rm loc}_{\rm L}$
and~$\Delta^{\rm loc}_{\rm R}$. The residual field thus grows linearly with the asymmetry. The dominant contribution comes from the mismatch~$r_{\rm R}-r_{\rm L}$, while unequal pairing amplitudes contribute through the smaller second term.
This second term arises because local pairing shifts the energies of the virtual charge states. The lead barriers scale~$\Delta_j$ and~$\Gamma_j$ alike and thus leave~$r_j$ unchanged, but they change~$\Delta_{\rm L}^2-\Delta_{\rm R}^2$ in the second term. They can therefore restore~$\kappa_0=0$, which requires~$(\Delta_{\rm L}^2-\Delta_{\rm R}^2)/U^2=(r_{\rm R}-r_{\rm L})/(r_{\rm R}+r_{\rm L})$. For small mismatches, this condition is met while the qubit states remain predominantly in~$(1,1)$. For larger mismatches, the required pairing asymmetry grows until the local pairing on one side is no longer small compared with~$U$. The charge states then mix strongly with the qubit states, so that these leave the predominantly~$(1,1)$ regime. A compensation also fails if~$\sin(\theta_{\rm L}-\alpha)$ and~$\sin(\theta_{\rm R}-\alpha)$ have opposite signs. The paths via~$\ket{S_{20}}$ and~$\ket{S_{02}}$ then add instead of canceling, while the second term, proportional to~$r_{\rm R}+r_{\rm L}$, nearly vanishes and cannot balance them.

If not compensated, a finite~$\kappa_0$ together with the Zeeman gradient~$\delta B$ makes the qubit frequency sensitive to phase noise to first order. It also couples idle qubits through Eq.~\eqref{eq:H_int}, although this coupling can be rendered off-resonant by detuning their frequencies from each other. During readout, the empty and fully
occupied states remain off resonance, so that small CAR imbalances
only weakly perturb the spin blockade.

\bibliography{ref}

%apsrev4-2.bst 2019-01-14 (MD) hand-edited version of apsrev4-1.bst
%Control: key (0)
%Control: author (8) initials jnrlst
%Control: editor formatted (1) identically to author
%Control: production of article title (0) allowed
%Control: page (0) single
%Control: year (1) truncated
%Control: production of eprint (0) enabled
\begin{thebibliography}{67}%
\makeatletter
\providecommand \@ifxundefined [1]{%
 \@ifx{#1\undefined}
}%
\providecommand \@ifnum [1]{%
 \ifnum #1\expandafter \@firstoftwo
 \else \expandafter \@secondoftwo
 \fi
}%
\providecommand \@ifx [1]{%
 \ifx #1\expandafter \@firstoftwo
 \else \expandafter \@secondoftwo
 \fi
}%
\providecommand \natexlab [1]{#1}%
\providecommand \enquote  [1]{``#1''}%
\providecommand \bibnamefont  [1]{#1}%
\providecommand \bibfnamefont [1]{#1}%
\providecommand \citenamefont [1]{#1}%
\providecommand \href@noop [0]{\@secondoftwo}%
\providecommand \href [0]{\begingroup \@sanitize@url \@href}%
\providecommand \@href[1]{\@@startlink{#1}\@@href}%
\providecommand \@@href[1]{\endgroup#1\@@endlink}%
\providecommand \@sanitize@url [0]{\catcode `\\12\catcode `\$12\catcode
  `\&12\catcode `\#12\catcode `\^12\catcode `\_12\catcode `\%12\relax}%
\providecommand \@@startlink[1]{}%
\providecommand \@@endlink[0]{}%
\providecommand \url  [0]{\begingroup\@sanitize@url \@url }%
\providecommand \@url [1]{\endgroup\@href {#1}{\urlprefix }}%
\providecommand \urlprefix  [0]{URL }%
\providecommand \Eprint [0]{\href }%
\providecommand \doibase [0]{https://doi.org/}%
\providecommand \selectlanguage [0]{\@gobble}%
\providecommand \bibinfo  [0]{\@secondoftwo}%
\providecommand \bibfield  [0]{\@secondoftwo}%
\providecommand \translation [1]{[#1]}%
\providecommand \BibitemOpen [0]{}%
\providecommand \bibitemStop [0]{}%
\providecommand \bibitemNoStop [0]{.\EOS\space}%
\providecommand \EOS [0]{\spacefactor3000\relax}%
\providecommand \BibitemShut  [1]{\csname bibitem#1\endcsname}%
\let\auto@bib@innerbib\@empty
%</preamble>
\bibitem [{\citenamefont {Burkard}\ \emph {et~al.}(2023)\citenamefont
  {Burkard}, \citenamefont {Ladd}, \citenamefont {Pan}, \citenamefont
  {Nichol},\ and\ \citenamefont {Petta}}]{burkardSemiconductorSpinQubits2023}%
  \BibitemOpen
  \bibfield  {author} {\bibinfo {author} {\bibfnamefont {G.}~\bibnamefont
  {Burkard}}, \bibinfo {author} {\bibfnamefont {T.~D.}\ \bibnamefont {Ladd}},
  \bibinfo {author} {\bibfnamefont {A.}~\bibnamefont {Pan}}, \bibinfo {author}
  {\bibfnamefont {J.~M.}\ \bibnamefont {Nichol}},\ and\ \bibinfo {author}
  {\bibfnamefont {J.~R.}\ \bibnamefont {Petta}},\ }\bibfield  {title} {\bibinfo
  {title} {Semiconductor spin qubits},\ }\href
  {https://doi.org/10.1103/RevModPhys.95.025003} {\bibfield  {journal}
  {\bibinfo  {journal} {Reviews of Modern Physics}\ }\textbf {\bibinfo {volume}
  {95}},\ \bibinfo {pages} {025003} (\bibinfo {year} {2023})}\BibitemShut
  {NoStop}%
\bibitem [{\citenamefont {Levy}(2002)}]{levyUniversalQuantumComputation2002}%
  \BibitemOpen
  \bibfield  {author} {\bibinfo {author} {\bibfnamefont {J.}~\bibnamefont
  {Levy}},\ }\bibfield  {title} {\bibinfo {title} {Universal {{Quantum
  Computation}} with {{Spin}}-{$1/2$} {{Pairs}} and {{Heisenberg Exchange}}},\
  }\href {https://doi.org/10.1103/PhysRevLett.89.147902} {\bibfield  {journal}
  {\bibinfo  {journal} {Physical Review Letters}\ }\textbf {\bibinfo {volume}
  {89}},\ \bibinfo {pages} {147902} (\bibinfo {year} {2002})}\BibitemShut
  {NoStop}%
\bibitem [{\citenamefont {Petta}\ \emph {et~al.}(2005)\citenamefont {Petta},
  \citenamefont {Johnson}, \citenamefont {Taylor}, \citenamefont {Laird},
  \citenamefont {Yacoby}, \citenamefont {Lukin}, \citenamefont {Marcus},
  \citenamefont {Hanson},\ and\ \citenamefont
  {Gossard}}]{pettaCoherentManipulationCoupled2005}%
  \BibitemOpen
  \bibfield  {author} {\bibinfo {author} {\bibfnamefont {J.~R.}\ \bibnamefont
  {Petta}}, \bibinfo {author} {\bibfnamefont {A.~C.}\ \bibnamefont {Johnson}},
  \bibinfo {author} {\bibfnamefont {J.~M.}\ \bibnamefont {Taylor}}, \bibinfo
  {author} {\bibfnamefont {E.~A.}\ \bibnamefont {Laird}}, \bibinfo {author}
  {\bibfnamefont {A.}~\bibnamefont {Yacoby}}, \bibinfo {author} {\bibfnamefont
  {M.~D.}\ \bibnamefont {Lukin}}, \bibinfo {author} {\bibfnamefont {C.~M.}\
  \bibnamefont {Marcus}}, \bibinfo {author} {\bibfnamefont {M.~P.}\
  \bibnamefont {Hanson}},\ and\ \bibinfo {author} {\bibfnamefont {A.~C.}\
  \bibnamefont {Gossard}},\ }\bibfield  {title} {\bibinfo {title} {Coherent
  {{Manipulation}} of {{Coupled Electron Spins}} in {{Semiconductor Quantum
  Dots}}},\ }\href {https://doi.org/10.1126/science.1116955} {\bibfield
  {journal} {\bibinfo  {journal} {Science}\ }\textbf {\bibinfo {volume}
  {309}},\ \bibinfo {pages} {2180} (\bibinfo {year} {2005})}\BibitemShut
  {NoStop}%
\bibitem [{\citenamefont {Maune}\ \emph {et~al.}(2012)\citenamefont {Maune},
  \citenamefont {Borselli}, \citenamefont {Huang}, \citenamefont {Ladd},
  \citenamefont {Deelman}, \citenamefont {Holabird}, \citenamefont {Kiselev},
  \citenamefont {{Alvarado-Rodriguez}}, \citenamefont {Ross}, \citenamefont
  {Schmitz}, \citenamefont {Sokolich}, \citenamefont {Watson}, \citenamefont
  {Gyure},\ and\ \citenamefont
  {Hunter}}]{mauneCoherentSinglettripletOscillations2012}%
  \BibitemOpen
  \bibfield  {author} {\bibinfo {author} {\bibfnamefont {B.~M.}\ \bibnamefont
  {Maune}}, \bibinfo {author} {\bibfnamefont {M.~G.}\ \bibnamefont {Borselli}},
  \bibinfo {author} {\bibfnamefont {B.}~\bibnamefont {Huang}}, \bibinfo
  {author} {\bibfnamefont {T.~D.}\ \bibnamefont {Ladd}}, \bibinfo {author}
  {\bibfnamefont {P.~W.}\ \bibnamefont {Deelman}}, \bibinfo {author}
  {\bibfnamefont {K.~S.}\ \bibnamefont {Holabird}}, \bibinfo {author}
  {\bibfnamefont {A.~A.}\ \bibnamefont {Kiselev}}, \bibinfo {author}
  {\bibfnamefont {I.}~\bibnamefont {{Alvarado-Rodriguez}}}, \bibinfo {author}
  {\bibfnamefont {R.~S.}\ \bibnamefont {Ross}}, \bibinfo {author}
  {\bibfnamefont {A.~E.}\ \bibnamefont {Schmitz}}, \bibinfo {author}
  {\bibfnamefont {M.}~\bibnamefont {Sokolich}}, \bibinfo {author}
  {\bibfnamefont {C.~A.}\ \bibnamefont {Watson}}, \bibinfo {author}
  {\bibfnamefont {M.~F.}\ \bibnamefont {Gyure}},\ and\ \bibinfo {author}
  {\bibfnamefont {A.~T.}\ \bibnamefont {Hunter}},\ }\bibfield  {title}
  {\bibinfo {title} {Coherent singlet-triplet oscillations in a silicon-based
  double quantum dot},\ }\href {https://doi.org/10.1038/nature10707} {\bibfield
   {journal} {\bibinfo  {journal} {Nature}\ }\textbf {\bibinfo {volume}
  {481}},\ \bibinfo {pages} {344} (\bibinfo {year} {2012})}\BibitemShut
  {NoStop}%
\bibitem [{\citenamefont {Cerfontaine}\ \emph {et~al.}(2020)\citenamefont
  {Cerfontaine}, \citenamefont {Botzem}, \citenamefont {Ritzmann},
  \citenamefont {Humpohl}, \citenamefont {Ludwig}, \citenamefont {Schuh},
  \citenamefont {Bougeard}, \citenamefont {Wieck},\ and\ \citenamefont
  {Bluhm}}]{cerfontaineClosedloopControlGaAsbased2020}%
  \BibitemOpen
  \bibfield  {author} {\bibinfo {author} {\bibfnamefont {P.}~\bibnamefont
  {Cerfontaine}}, \bibinfo {author} {\bibfnamefont {T.}~\bibnamefont {Botzem}},
  \bibinfo {author} {\bibfnamefont {J.}~\bibnamefont {Ritzmann}}, \bibinfo
  {author} {\bibfnamefont {S.~S.}\ \bibnamefont {Humpohl}}, \bibinfo {author}
  {\bibfnamefont {A.}~\bibnamefont {Ludwig}}, \bibinfo {author} {\bibfnamefont
  {D.}~\bibnamefont {Schuh}}, \bibinfo {author} {\bibfnamefont
  {D.}~\bibnamefont {Bougeard}}, \bibinfo {author} {\bibfnamefont {A.~D.}\
  \bibnamefont {Wieck}},\ and\ \bibinfo {author} {\bibfnamefont
  {H.}~\bibnamefont {Bluhm}},\ }\bibfield  {title} {\bibinfo {title}
  {Closed-loop control of a {{GaAs}}-based singlet-triplet spin qubit with
  99.5\% gate fidelity and low leakage},\ }\href
  {https://doi.org/10.1038/s41467-020-17865-3} {\bibfield  {journal} {\bibinfo
  {journal} {Nature Communications}\ }\textbf {\bibinfo {volume} {11}},\
  \bibinfo {pages} {4144} (\bibinfo {year} {2020})}\BibitemShut {NoStop}%
\bibitem [{\citenamefont {Jirovec}\ \emph {et~al.}(2021)\citenamefont
  {Jirovec}, \citenamefont {Hofmann}, \citenamefont {Ballabio}, \citenamefont
  {Mutter}, \citenamefont {Tavani}, \citenamefont {Botifoll}, \citenamefont
  {Crippa}, \citenamefont {Kukucka}, \citenamefont {Sagi}, \citenamefont
  {Martins}, \citenamefont {{Saez-Mollejo}}, \citenamefont {Prieto},
  \citenamefont {Borovkov}, \citenamefont {Arbiol}, \citenamefont {Chrastina},
  \citenamefont {Isella},\ and\ \citenamefont
  {Katsaros}}]{jirovecSinglettripletHoleSpin2021}%
  \BibitemOpen
  \bibfield  {author} {\bibinfo {author} {\bibfnamefont {D.}~\bibnamefont
  {Jirovec}}, \bibinfo {author} {\bibfnamefont {A.}~\bibnamefont {Hofmann}},
  \bibinfo {author} {\bibfnamefont {A.}~\bibnamefont {Ballabio}}, \bibinfo
  {author} {\bibfnamefont {P.~M.}\ \bibnamefont {Mutter}}, \bibinfo {author}
  {\bibfnamefont {G.}~\bibnamefont {Tavani}}, \bibinfo {author} {\bibfnamefont
  {M.}~\bibnamefont {Botifoll}}, \bibinfo {author} {\bibfnamefont
  {A.}~\bibnamefont {Crippa}}, \bibinfo {author} {\bibfnamefont
  {J.}~\bibnamefont {Kukucka}}, \bibinfo {author} {\bibfnamefont
  {O.}~\bibnamefont {Sagi}}, \bibinfo {author} {\bibfnamefont {F.}~\bibnamefont
  {Martins}}, \bibinfo {author} {\bibfnamefont {J.}~\bibnamefont
  {{Saez-Mollejo}}}, \bibinfo {author} {\bibfnamefont {I.}~\bibnamefont
  {Prieto}}, \bibinfo {author} {\bibfnamefont {M.}~\bibnamefont {Borovkov}},
  \bibinfo {author} {\bibfnamefont {J.}~\bibnamefont {Arbiol}}, \bibinfo
  {author} {\bibfnamefont {D.}~\bibnamefont {Chrastina}}, \bibinfo {author}
  {\bibfnamefont {G.}~\bibnamefont {Isella}},\ and\ \bibinfo {author}
  {\bibfnamefont {G.}~\bibnamefont {Katsaros}},\ }\bibfield  {title} {\bibinfo
  {title} {A singlet-triplet hole spin qubit in planar {{Ge}}},\ }\href
  {https://doi.org/10.1038/s41563-021-01022-2} {\bibfield  {journal} {\bibinfo
  {journal} {Nature Materials}\ }\textbf {\bibinfo {volume} {20}},\ \bibinfo
  {pages} {1106} (\bibinfo {year} {2021})}\BibitemShut {NoStop}%
\bibitem [{\citenamefont {Zhang}\ \emph {et~al.}(2025)\citenamefont {Zhang},
  \citenamefont {Morozova}, \citenamefont {{Rimbach-Russ}}, \citenamefont
  {Jirovec}, \citenamefont {Hsiao}, \citenamefont {Fari{\~n}a}, \citenamefont
  {Wang}, \citenamefont {Oosterhout}, \citenamefont {Sammak}, \citenamefont
  {Scappucci}, \citenamefont {Veldhorst},\ and\ \citenamefont
  {Vandersypen}}]{zhangUniversalControlFour2025}%
  \BibitemOpen
  \bibfield  {author} {\bibinfo {author} {\bibfnamefont {X.}~\bibnamefont
  {Zhang}}, \bibinfo {author} {\bibfnamefont {E.}~\bibnamefont {Morozova}},
  \bibinfo {author} {\bibfnamefont {M.}~\bibnamefont {{Rimbach-Russ}}},
  \bibinfo {author} {\bibfnamefont {D.}~\bibnamefont {Jirovec}}, \bibinfo
  {author} {\bibfnamefont {T.-K.}\ \bibnamefont {Hsiao}}, \bibinfo {author}
  {\bibfnamefont {P.~C.}\ \bibnamefont {Fari{\~n}a}}, \bibinfo {author}
  {\bibfnamefont {C.-A.}\ \bibnamefont {Wang}}, \bibinfo {author}
  {\bibfnamefont {S.~D.}\ \bibnamefont {Oosterhout}}, \bibinfo {author}
  {\bibfnamefont {A.}~\bibnamefont {Sammak}}, \bibinfo {author} {\bibfnamefont
  {G.}~\bibnamefont {Scappucci}}, \bibinfo {author} {\bibfnamefont
  {M.}~\bibnamefont {Veldhorst}},\ and\ \bibinfo {author} {\bibfnamefont
  {L.~M.~K.}\ \bibnamefont {Vandersypen}},\ }\bibfield  {title} {\bibinfo
  {title} {Universal control of four singlet--triplet qubits},\ }\href
  {https://doi.org/10.1038/s41565-024-01817-9} {\bibfield  {journal} {\bibinfo
  {journal} {Nature Nanotechnology}\ }\textbf {\bibinfo {volume} {20}},\
  \bibinfo {pages} {209} (\bibinfo {year} {2025})}\BibitemShut {NoStop}%
\bibitem [{\citenamefont {Tsoukalas}\ \emph {et~al.}(2026)\citenamefont
  {Tsoukalas}, \citenamefont {{von L{\"u}pke}}, \citenamefont {Orekhov},
  \citenamefont {Het{\'e}nyi}, \citenamefont {Seidler}, \citenamefont {Sommer},
  \citenamefont {Kelly}, \citenamefont {Massai}, \citenamefont {Aldeghi},
  \citenamefont {{Pita-Vidal}}, \citenamefont {Hendrickx}, \citenamefont
  {Bedell}, \citenamefont {Paredes}, \citenamefont {Schupp}, \citenamefont
  {Mergenthaler}, \citenamefont {Salis}, \citenamefont {Fuhrer},\ and\
  \citenamefont {{Harvey-Collard}}}]{tsoukalasDressedSinglettripletQubit2026}%
  \BibitemOpen
  \bibfield  {author} {\bibinfo {author} {\bibfnamefont {K.}~\bibnamefont
  {Tsoukalas}}, \bibinfo {author} {\bibfnamefont {U.}~\bibnamefont {{von
  L{\"u}pke}}}, \bibinfo {author} {\bibfnamefont {A.}~\bibnamefont {Orekhov}},
  \bibinfo {author} {\bibfnamefont {B.}~\bibnamefont {Het{\'e}nyi}}, \bibinfo
  {author} {\bibfnamefont {I.}~\bibnamefont {Seidler}}, \bibinfo {author}
  {\bibfnamefont {L.}~\bibnamefont {Sommer}}, \bibinfo {author} {\bibfnamefont
  {E.~G.}\ \bibnamefont {Kelly}}, \bibinfo {author} {\bibfnamefont
  {L.}~\bibnamefont {Massai}}, \bibinfo {author} {\bibfnamefont
  {M.}~\bibnamefont {Aldeghi}}, \bibinfo {author} {\bibfnamefont
  {M.}~\bibnamefont {{Pita-Vidal}}}, \bibinfo {author} {\bibfnamefont {N.~W.}\
  \bibnamefont {Hendrickx}}, \bibinfo {author} {\bibfnamefont {S.~W.}\
  \bibnamefont {Bedell}}, \bibinfo {author} {\bibfnamefont {S.}~\bibnamefont
  {Paredes}}, \bibinfo {author} {\bibfnamefont {F.~J.}\ \bibnamefont {Schupp}},
  \bibinfo {author} {\bibfnamefont {M.}~\bibnamefont {Mergenthaler}}, \bibinfo
  {author} {\bibfnamefont {G.}~\bibnamefont {Salis}}, \bibinfo {author}
  {\bibfnamefont {A.}~\bibnamefont {Fuhrer}},\ and\ \bibinfo {author}
  {\bibfnamefont {P.}~\bibnamefont {{Harvey-Collard}}},\ }\bibfield  {title}
  {\bibinfo {title} {A dressed singlet-triplet qubit in germanium},\ }\href
  {https://doi.org/10.1038/s41467-025-65569-3} {\bibfield  {journal} {\bibinfo
  {journal} {Nature Communications}\ }\textbf {\bibinfo {volume} {17}},\
  \bibinfo {pages} {699} (\bibinfo {year} {2026})}\BibitemShut {NoStop}%
\bibitem [{\citenamefont {Shulman}\ \emph {et~al.}(2012)\citenamefont
  {Shulman}, \citenamefont {Dial}, \citenamefont {Harvey}, \citenamefont
  {Bluhm}, \citenamefont {Umansky},\ and\ \citenamefont
  {Yacoby}}]{shulmanDemonstrationEntanglementElectrostatically2012}%
  \BibitemOpen
  \bibfield  {author} {\bibinfo {author} {\bibfnamefont {M.~D.}\ \bibnamefont
  {Shulman}}, \bibinfo {author} {\bibfnamefont {O.~E.}\ \bibnamefont {Dial}},
  \bibinfo {author} {\bibfnamefont {S.~P.}\ \bibnamefont {Harvey}}, \bibinfo
  {author} {\bibfnamefont {H.}~\bibnamefont {Bluhm}}, \bibinfo {author}
  {\bibfnamefont {V.}~\bibnamefont {Umansky}},\ and\ \bibinfo {author}
  {\bibfnamefont {A.}~\bibnamefont {Yacoby}},\ }\bibfield  {title} {\bibinfo
  {title} {Demonstration of entanglement of electrostatically coupled
  singlet-triplet qubits},\ }\href {https://doi.org/10.1126/science.1217692}
  {\bibfield  {journal} {\bibinfo  {journal} {Science}\ }\textbf {\bibinfo
  {volume} {336}},\ \bibinfo {pages} {202} (\bibinfo {year}
  {2012})}\BibitemShut {NoStop}%
\bibitem [{\citenamefont {Nichol}\ \emph {et~al.}(2017)\citenamefont {Nichol},
  \citenamefont {Orona}, \citenamefont {Harvey}, \citenamefont {Fallahi},
  \citenamefont {Gardner}, \citenamefont {Manfra},\ and\ \citenamefont
  {Yacoby}}]{nicholHighfidelityEntanglingGate2017}%
  \BibitemOpen
  \bibfield  {author} {\bibinfo {author} {\bibfnamefont {J.~M.}\ \bibnamefont
  {Nichol}}, \bibinfo {author} {\bibfnamefont {L.~A.}\ \bibnamefont {Orona}},
  \bibinfo {author} {\bibfnamefont {S.~P.}\ \bibnamefont {Harvey}}, \bibinfo
  {author} {\bibfnamefont {S.}~\bibnamefont {Fallahi}}, \bibinfo {author}
  {\bibfnamefont {G.~C.}\ \bibnamefont {Gardner}}, \bibinfo {author}
  {\bibfnamefont {M.~J.}\ \bibnamefont {Manfra}},\ and\ \bibinfo {author}
  {\bibfnamefont {A.}~\bibnamefont {Yacoby}},\ }\bibfield  {title} {\bibinfo
  {title} {High-fidelity entangling gate for double-quantum-dot spin qubits},\
  }\href {https://doi.org/10.1038/s41534-016-0003-1} {\bibfield  {journal}
  {\bibinfo  {journal} {npj Quantum Information}\ }\textbf {\bibinfo {volume}
  {3}},\ \bibinfo {pages} {3} (\bibinfo {year} {2017})}\BibitemShut {NoStop}%
\bibitem [{\citenamefont {Mills}\ \emph {et~al.}(2019)\citenamefont {Mills},
  \citenamefont {Zajac}, \citenamefont {Gullans}, \citenamefont {Schupp},
  \citenamefont {Hazard},\ and\ \citenamefont
  {Petta}}]{millsShuttlingSingleCharge2019}%
  \BibitemOpen
  \bibfield  {author} {\bibinfo {author} {\bibfnamefont {A.~R.}\ \bibnamefont
  {Mills}}, \bibinfo {author} {\bibfnamefont {D.~M.}\ \bibnamefont {Zajac}},
  \bibinfo {author} {\bibfnamefont {M.~J.}\ \bibnamefont {Gullans}}, \bibinfo
  {author} {\bibfnamefont {F.~J.}\ \bibnamefont {Schupp}}, \bibinfo {author}
  {\bibfnamefont {T.~M.}\ \bibnamefont {Hazard}},\ and\ \bibinfo {author}
  {\bibfnamefont {J.~R.}\ \bibnamefont {Petta}},\ }\bibfield  {title} {\bibinfo
  {title} {Shuttling a single charge across a one-dimensional array of silicon
  quantum dots},\ }\href {https://doi.org/10.1038/s41467-019-08970-z}
  {\bibfield  {journal} {\bibinfo  {journal} {Nature Communications}\ }\textbf
  {\bibinfo {volume} {10}},\ \bibinfo {pages} {1063} (\bibinfo {year}
  {2019})}\BibitemShut {NoStop}%
\bibitem [{\citenamefont {Noiri}\ \emph {et~al.}(2022)\citenamefont {Noiri},
  \citenamefont {Takeda}, \citenamefont {Nakajima}, \citenamefont {Kobayashi},
  \citenamefont {Sammak}, \citenamefont {Scappucci},\ and\ \citenamefont
  {Tarucha}}]{noiriShuttlingbasedTwoqubitLogic2022}%
  \BibitemOpen
  \bibfield  {author} {\bibinfo {author} {\bibfnamefont {A.}~\bibnamefont
  {Noiri}}, \bibinfo {author} {\bibfnamefont {K.}~\bibnamefont {Takeda}},
  \bibinfo {author} {\bibfnamefont {T.}~\bibnamefont {Nakajima}}, \bibinfo
  {author} {\bibfnamefont {T.}~\bibnamefont {Kobayashi}}, \bibinfo {author}
  {\bibfnamefont {A.}~\bibnamefont {Sammak}}, \bibinfo {author} {\bibfnamefont
  {G.}~\bibnamefont {Scappucci}},\ and\ \bibinfo {author} {\bibfnamefont
  {S.}~\bibnamefont {Tarucha}},\ }\bibfield  {title} {\bibinfo {title} {A
  shuttling-based two-qubit logic gate for linking distant silicon quantum
  processors},\ }\href {https://doi.org/10.1038/s41467-022-33453-z} {\bibfield
  {journal} {\bibinfo  {journal} {Nature Communications}\ }\textbf {\bibinfo
  {volume} {13}},\ \bibinfo {pages} {5740} (\bibinfo {year}
  {2022})}\BibitemShut {NoStop}%
\bibitem [{\citenamefont {Seidler}\ \emph {et~al.}(2022)\citenamefont
  {Seidler}, \citenamefont {Struck}, \citenamefont {Xue}, \citenamefont
  {Focke}, \citenamefont {Trellenkamp}, \citenamefont {Bluhm},\ and\
  \citenamefont {Schreiber}}]{seidlerConveyormodeSingleelectronShuttling2022}%
  \BibitemOpen
  \bibfield  {author} {\bibinfo {author} {\bibfnamefont {I.}~\bibnamefont
  {Seidler}}, \bibinfo {author} {\bibfnamefont {T.}~\bibnamefont {Struck}},
  \bibinfo {author} {\bibfnamefont {R.}~\bibnamefont {Xue}}, \bibinfo {author}
  {\bibfnamefont {N.}~\bibnamefont {Focke}}, \bibinfo {author} {\bibfnamefont
  {S.}~\bibnamefont {Trellenkamp}}, \bibinfo {author} {\bibfnamefont
  {H.}~\bibnamefont {Bluhm}},\ and\ \bibinfo {author} {\bibfnamefont {L.~R.}\
  \bibnamefont {Schreiber}},\ }\bibfield  {title} {\bibinfo {title}
  {Conveyor-mode single-electron shuttling in {{Si}}/{{SiGe}} for a scalable
  quantum computing architecture},\ }\href
  {https://doi.org/10.1038/s41534-022-00615-2} {\bibfield  {journal} {\bibinfo
  {journal} {npj Quantum Information}\ }\textbf {\bibinfo {volume} {8}},\
  \bibinfo {pages} {100} (\bibinfo {year} {2022})}\BibitemShut {NoStop}%
\bibitem [{\citenamefont {Langrock}\ \emph {et~al.}(2023)\citenamefont
  {Langrock}, \citenamefont {Krzywda}, \citenamefont {Focke}, \citenamefont
  {Seidler}, \citenamefont {Schreiber},\ and\ \citenamefont
  {Cywi{\'n}ski}}]{langrockBlueprintScalableSpin2023}%
  \BibitemOpen
  \bibfield  {author} {\bibinfo {author} {\bibfnamefont {V.}~\bibnamefont
  {Langrock}}, \bibinfo {author} {\bibfnamefont {J.~A.}\ \bibnamefont
  {Krzywda}}, \bibinfo {author} {\bibfnamefont {N.}~\bibnamefont {Focke}},
  \bibinfo {author} {\bibfnamefont {I.}~\bibnamefont {Seidler}}, \bibinfo
  {author} {\bibfnamefont {L.~R.}\ \bibnamefont {Schreiber}},\ and\ \bibinfo
  {author} {\bibfnamefont {{\L}.}~\bibnamefont {Cywi{\'n}ski}},\ }\bibfield
  {title} {\bibinfo {title} {Blueprint of a {{Scalable Spin Qubit Shuttle
  Device}} for {{Coherent Mid-Range Qubit Transfer}} in {{Disordered}}
  {${\text{Si/SiGe/SiO}}_{2}$}},\ }\href
  {https://doi.org/10.1103/PRXQuantum.4.020305} {\bibfield  {journal} {\bibinfo
   {journal} {PRX Quantum}\ }\textbf {\bibinfo {volume} {4}},\ \bibinfo {pages}
  {020305} (\bibinfo {year} {2023})}\BibitemShut {NoStop}%
\bibitem [{\citenamefont {Struck}\ \emph {et~al.}(2024)\citenamefont {Struck},
  \citenamefont {Volmer}, \citenamefont {Visser}, \citenamefont {Offermann},
  \citenamefont {Xue}, \citenamefont {Tu}, \citenamefont {Trellenkamp},
  \citenamefont {Cywi{\'n}ski}, \citenamefont {Bluhm},\ and\ \citenamefont
  {Schreiber}}]{struckSpinEPRpairSeparationConveyormode2024}%
  \BibitemOpen
  \bibfield  {author} {\bibinfo {author} {\bibfnamefont {T.}~\bibnamefont
  {Struck}}, \bibinfo {author} {\bibfnamefont {M.}~\bibnamefont {Volmer}},
  \bibinfo {author} {\bibfnamefont {L.}~\bibnamefont {Visser}}, \bibinfo
  {author} {\bibfnamefont {T.}~\bibnamefont {Offermann}}, \bibinfo {author}
  {\bibfnamefont {R.}~\bibnamefont {Xue}}, \bibinfo {author} {\bibfnamefont
  {J.-S.}\ \bibnamefont {Tu}}, \bibinfo {author} {\bibfnamefont
  {S.}~\bibnamefont {Trellenkamp}}, \bibinfo {author} {\bibfnamefont
  {{\L}.}~\bibnamefont {Cywi{\'n}ski}}, \bibinfo {author} {\bibfnamefont
  {H.}~\bibnamefont {Bluhm}},\ and\ \bibinfo {author} {\bibfnamefont {L.~R.}\
  \bibnamefont {Schreiber}},\ }\bibfield  {title} {\bibinfo {title}
  {Spin-{{EPR}}-pair separation by conveyor-mode single electron shuttling in
  {{Si}}/{{SiGe}}},\ }\href {https://doi.org/10.1038/s41467-024-45583-7}
  {\bibfield  {journal} {\bibinfo  {journal} {Nature Communications}\ }\textbf
  {\bibinfo {volume} {15}},\ \bibinfo {pages} {1325} (\bibinfo {year}
  {2024})}\BibitemShut {NoStop}%
\bibitem [{\citenamefont {Mi}\ \emph {et~al.}(2018)\citenamefont {Mi},
  \citenamefont {Benito}, \citenamefont {Putz}, \citenamefont {Zajac},
  \citenamefont {Taylor}, \citenamefont {Burkard},\ and\ \citenamefont
  {Petta}}]{miCoherentSpinPhoton2018}%
  \BibitemOpen
  \bibfield  {author} {\bibinfo {author} {\bibfnamefont {X.}~\bibnamefont
  {Mi}}, \bibinfo {author} {\bibfnamefont {M.}~\bibnamefont {Benito}}, \bibinfo
  {author} {\bibfnamefont {S.}~\bibnamefont {Putz}}, \bibinfo {author}
  {\bibfnamefont {D.~M.}\ \bibnamefont {Zajac}}, \bibinfo {author}
  {\bibfnamefont {J.~M.}\ \bibnamefont {Taylor}}, \bibinfo {author}
  {\bibfnamefont {G.}~\bibnamefont {Burkard}},\ and\ \bibinfo {author}
  {\bibfnamefont {J.~R.}\ \bibnamefont {Petta}},\ }\bibfield  {title} {\bibinfo
  {title} {A coherent spin--photon interface in silicon},\ }\href
  {https://doi.org/10.1038/nature25769} {\bibfield  {journal} {\bibinfo
  {journal} {Nature}\ }\textbf {\bibinfo {volume} {555}},\ \bibinfo {pages}
  {599} (\bibinfo {year} {2018})}\BibitemShut {NoStop}%
\bibitem [{\citenamefont {Samkharadze}\ \emph {et~al.}(2018)\citenamefont
  {Samkharadze}, \citenamefont {Zheng}, \citenamefont {Kalhor}, \citenamefont
  {Brousse}, \citenamefont {Sammak}, \citenamefont {Mendes}, \citenamefont
  {Blais}, \citenamefont {Scappucci},\ and\ \citenamefont
  {Vandersypen}}]{samkharadzeStrongSpinphotonCoupling2018}%
  \BibitemOpen
  \bibfield  {author} {\bibinfo {author} {\bibfnamefont {N.}~\bibnamefont
  {Samkharadze}}, \bibinfo {author} {\bibfnamefont {G.}~\bibnamefont {Zheng}},
  \bibinfo {author} {\bibfnamefont {N.}~\bibnamefont {Kalhor}}, \bibinfo
  {author} {\bibfnamefont {D.}~\bibnamefont {Brousse}}, \bibinfo {author}
  {\bibfnamefont {A.}~\bibnamefont {Sammak}}, \bibinfo {author} {\bibfnamefont
  {U.~C.}\ \bibnamefont {Mendes}}, \bibinfo {author} {\bibfnamefont
  {A.}~\bibnamefont {Blais}}, \bibinfo {author} {\bibfnamefont
  {G.}~\bibnamefont {Scappucci}},\ and\ \bibinfo {author} {\bibfnamefont
  {L.~M.~K.}\ \bibnamefont {Vandersypen}},\ }\bibfield  {title} {\bibinfo
  {title} {Strong spin-photon coupling in silicon},\ }\href
  {https://doi.org/10.1126/science.aar4054} {\bibfield  {journal} {\bibinfo
  {journal} {Science}\ }\textbf {\bibinfo {volume} {359}},\ \bibinfo {pages}
  {1123} (\bibinfo {year} {2018})}\BibitemShut {NoStop}%
\bibitem [{\citenamefont {Borjans}\ \emph {et~al.}(2020)\citenamefont
  {Borjans}, \citenamefont {Croot}, \citenamefont {Mi}, \citenamefont
  {Gullans},\ and\ \citenamefont
  {Petta}}]{borjansResonantMicrowavemediatedInteractions2020}%
  \BibitemOpen
  \bibfield  {author} {\bibinfo {author} {\bibfnamefont {F.}~\bibnamefont
  {Borjans}}, \bibinfo {author} {\bibfnamefont {X.~G.}\ \bibnamefont {Croot}},
  \bibinfo {author} {\bibfnamefont {X.}~\bibnamefont {Mi}}, \bibinfo {author}
  {\bibfnamefont {M.~J.}\ \bibnamefont {Gullans}},\ and\ \bibinfo {author}
  {\bibfnamefont {J.~R.}\ \bibnamefont {Petta}},\ }\bibfield  {title} {\bibinfo
  {title} {Resonant microwave-mediated interactions between distant electron
  spins},\ }\href {https://doi.org/10.1038/s41586-019-1867-y} {\bibfield
  {journal} {\bibinfo  {journal} {Nature}\ }\textbf {\bibinfo {volume} {577}},\
  \bibinfo {pages} {195} (\bibinfo {year} {2020})}\BibitemShut {NoStop}%
\bibitem [{\citenamefont {{Harvey-Collard}}\ \emph {et~al.}(2022)\citenamefont
  {{Harvey-Collard}}, \citenamefont {Dijkema}, \citenamefont {Zheng},
  \citenamefont {Sammak}, \citenamefont {Scappucci},\ and\ \citenamefont
  {Vandersypen}}]{harvey-collardCoherentSpinSpinCoupling2022}%
  \BibitemOpen
  \bibfield  {author} {\bibinfo {author} {\bibfnamefont {P.}~\bibnamefont
  {{Harvey-Collard}}}, \bibinfo {author} {\bibfnamefont {J.}~\bibnamefont
  {Dijkema}}, \bibinfo {author} {\bibfnamefont {G.}~\bibnamefont {Zheng}},
  \bibinfo {author} {\bibfnamefont {A.}~\bibnamefont {Sammak}}, \bibinfo
  {author} {\bibfnamefont {G.}~\bibnamefont {Scappucci}},\ and\ \bibinfo
  {author} {\bibfnamefont {L.~M.~K.}\ \bibnamefont {Vandersypen}},\ }\bibfield
  {title} {\bibinfo {title} {Coherent {{Spin-Spin Coupling Mediated}} by
  {{Virtual Microwave Photons}}},\ }\href
  {https://doi.org/10.1103/PhysRevX.12.021026} {\bibfield  {journal} {\bibinfo
  {journal} {Physical Review X}\ }\textbf {\bibinfo {volume} {12}},\ \bibinfo
  {pages} {021026} (\bibinfo {year} {2022})}\BibitemShut {NoStop}%
\bibitem [{\citenamefont {Dijkema}\ \emph {et~al.}(2025)\citenamefont
  {Dijkema}, \citenamefont {Xue}, \citenamefont {{Harvey-Collard}},
  \citenamefont {{Rimbach-Russ}}, \citenamefont {{de Snoo}}, \citenamefont
  {Zheng}, \citenamefont {Sammak}, \citenamefont {Scappucci},\ and\
  \citenamefont {Vandersypen}}]{dijkemaCavitymediatedISWAPOscillations2025}%
  \BibitemOpen
  \bibfield  {author} {\bibinfo {author} {\bibfnamefont {J.}~\bibnamefont
  {Dijkema}}, \bibinfo {author} {\bibfnamefont {X.}~\bibnamefont {Xue}},
  \bibinfo {author} {\bibfnamefont {P.}~\bibnamefont {{Harvey-Collard}}},
  \bibinfo {author} {\bibfnamefont {M.}~\bibnamefont {{Rimbach-Russ}}},
  \bibinfo {author} {\bibfnamefont {S.~L.}\ \bibnamefont {{de Snoo}}}, \bibinfo
  {author} {\bibfnamefont {G.}~\bibnamefont {Zheng}}, \bibinfo {author}
  {\bibfnamefont {A.}~\bibnamefont {Sammak}}, \bibinfo {author} {\bibfnamefont
  {G.}~\bibnamefont {Scappucci}},\ and\ \bibinfo {author} {\bibfnamefont
  {L.~M.~K.}\ \bibnamefont {Vandersypen}},\ }\bibfield  {title} {\bibinfo
  {title} {Cavity-mediated {{iSWAP}} oscillations between distant spins},\
  }\href {https://doi.org/10.1038/s41567-024-02694-8} {\bibfield  {journal}
  {\bibinfo  {journal} {Nature Physics}\ }\textbf {\bibinfo {volume} {21}},\
  \bibinfo {pages} {168} (\bibinfo {year} {2025})}\BibitemShut {NoStop}%
\bibitem [{\citenamefont {B{\o}ttcher}\ \emph {et~al.}(2022)\citenamefont
  {B{\o}ttcher}, \citenamefont {Harvey}, \citenamefont {Fallahi}, \citenamefont
  {Gardner}, \citenamefont {Manfra}, \citenamefont {Vool}, \citenamefont
  {Bartlett},\ and\ \citenamefont
  {Yacoby}}]{bottcherParametricLongitudinalCoupling2022}%
  \BibitemOpen
  \bibfield  {author} {\bibinfo {author} {\bibfnamefont {C.~G.~L.}\
  \bibnamefont {B{\o}ttcher}}, \bibinfo {author} {\bibfnamefont {S.~P.}\
  \bibnamefont {Harvey}}, \bibinfo {author} {\bibfnamefont {S.}~\bibnamefont
  {Fallahi}}, \bibinfo {author} {\bibfnamefont {G.~C.}\ \bibnamefont
  {Gardner}}, \bibinfo {author} {\bibfnamefont {M.~J.}\ \bibnamefont {Manfra}},
  \bibinfo {author} {\bibfnamefont {U.}~\bibnamefont {Vool}}, \bibinfo {author}
  {\bibfnamefont {S.~D.}\ \bibnamefont {Bartlett}},\ and\ \bibinfo {author}
  {\bibfnamefont {A.}~\bibnamefont {Yacoby}},\ }\bibfield  {title} {\bibinfo
  {title} {Parametric longitudinal coupling between a high-impedance
  superconducting resonator and a semiconductor quantum dot singlet-triplet
  spin qubit},\ }\href {https://doi.org/10.1038/s41467-022-32236-w} {\bibfield
  {journal} {\bibinfo  {journal} {Nature Communications}\ }\textbf {\bibinfo
  {volume} {13}},\ \bibinfo {pages} {4773} (\bibinfo {year}
  {2022})}\BibitemShut {NoStop}%
\bibitem [{\citenamefont {Ungerer}\ \emph {et~al.}(2024)\citenamefont
  {Ungerer}, \citenamefont {Pally}, \citenamefont {Kononov}, \citenamefont
  {Lehmann}, \citenamefont {Ridderbos}, \citenamefont {Potts}, \citenamefont
  {Thelander}, \citenamefont {Dick}, \citenamefont {Maisi}, \citenamefont
  {Scarlino}, \citenamefont {Baumgartner},\ and\ \citenamefont
  {Sch{\"o}nenberger}}]{ungererStrongCouplingMicrowave2024}%
  \BibitemOpen
  \bibfield  {author} {\bibinfo {author} {\bibfnamefont {J.~H.}\ \bibnamefont
  {Ungerer}}, \bibinfo {author} {\bibfnamefont {A.}~\bibnamefont {Pally}},
  \bibinfo {author} {\bibfnamefont {A.}~\bibnamefont {Kononov}}, \bibinfo
  {author} {\bibfnamefont {S.}~\bibnamefont {Lehmann}}, \bibinfo {author}
  {\bibfnamefont {J.}~\bibnamefont {Ridderbos}}, \bibinfo {author}
  {\bibfnamefont {P.~P.}\ \bibnamefont {Potts}}, \bibinfo {author}
  {\bibfnamefont {C.}~\bibnamefont {Thelander}}, \bibinfo {author}
  {\bibfnamefont {K.~A.}\ \bibnamefont {Dick}}, \bibinfo {author}
  {\bibfnamefont {V.~F.}\ \bibnamefont {Maisi}}, \bibinfo {author}
  {\bibfnamefont {P.}~\bibnamefont {Scarlino}}, \bibinfo {author}
  {\bibfnamefont {A.}~\bibnamefont {Baumgartner}},\ and\ \bibinfo {author}
  {\bibfnamefont {C.}~\bibnamefont {Sch{\"o}nenberger}},\ }\bibfield  {title}
  {\bibinfo {title} {Strong coupling between a microwave photon and a
  singlet-triplet qubit},\ }\href {https://doi.org/10.1038/s41467-024-45235-w}
  {\bibfield  {journal} {\bibinfo  {journal} {Nature Communications}\ }\textbf
  {\bibinfo {volume} {15}},\ \bibinfo {pages} {1068} (\bibinfo {year}
  {2024})}\BibitemShut {NoStop}%
\bibitem [{\citenamefont {Harvey}\ \emph {et~al.}(2018)\citenamefont {Harvey},
  \citenamefont {B{\o}ttcher}, \citenamefont {Orona}, \citenamefont {Bartlett},
  \citenamefont {Doherty},\ and\ \citenamefont
  {Yacoby}}]{harveyCouplingTwoSpin2018}%
  \BibitemOpen
  \bibfield  {author} {\bibinfo {author} {\bibfnamefont {S.~P.}\ \bibnamefont
  {Harvey}}, \bibinfo {author} {\bibfnamefont {C.~G.~L.}\ \bibnamefont
  {B{\o}ttcher}}, \bibinfo {author} {\bibfnamefont {L.~A.}\ \bibnamefont
  {Orona}}, \bibinfo {author} {\bibfnamefont {S.~D.}\ \bibnamefont {Bartlett}},
  \bibinfo {author} {\bibfnamefont {A.~C.}\ \bibnamefont {Doherty}},\ and\
  \bibinfo {author} {\bibfnamefont {A.}~\bibnamefont {Yacoby}},\ }\bibfield
  {title} {\bibinfo {title} {Coupling two spin qubits with a high-impedance
  resonator},\ }\href {https://doi.org/10.1103/PhysRevB.97.235409} {\bibfield
  {journal} {\bibinfo  {journal} {Physical Review B}\ }\textbf {\bibinfo
  {volume} {97}},\ \bibinfo {pages} {235409} (\bibinfo {year}
  {2018})}\BibitemShut {NoStop}%
\bibitem [{\citenamefont {Chtchelkatchev}\ and\ \citenamefont
  {Nazarov}(2003)}]{chtchelkatchevAndreevQuantumDots2003}%
  \BibitemOpen
  \bibfield  {author} {\bibinfo {author} {\bibfnamefont {N.~M.}\ \bibnamefont
  {Chtchelkatchev}}\ and\ \bibinfo {author} {\bibfnamefont {{\relax Yu}.~V.}\
  \bibnamefont {Nazarov}},\ }\bibfield  {title} {\bibinfo {title} {Andreev
  {{Quantum Dots}} for {{Spin Manipulation}}},\ }\href
  {https://doi.org/10.1103/PhysRevLett.90.226806} {\bibfield  {journal}
  {\bibinfo  {journal} {Physical Review Letters}\ }\textbf {\bibinfo {volume}
  {90}},\ \bibinfo {pages} {226806} (\bibinfo {year} {2003})}\BibitemShut
  {NoStop}%
\bibitem [{\citenamefont {Padurariu}\ and\ \citenamefont
  {Nazarov}(2010)}]{padurariuTheoreticalProposalSuperconducting2010}%
  \BibitemOpen
  \bibfield  {author} {\bibinfo {author} {\bibfnamefont {C.}~\bibnamefont
  {Padurariu}}\ and\ \bibinfo {author} {\bibfnamefont {{\relax Yu}.~V.}\
  \bibnamefont {Nazarov}},\ }\bibfield  {title} {\bibinfo {title} {Theoretical
  proposal for superconducting spin qubits},\ }\href
  {https://doi.org/10.1103/PhysRevB.81.144519} {\bibfield  {journal} {\bibinfo
  {journal} {Physical Review B}\ }\textbf {\bibinfo {volume} {81}},\ \bibinfo
  {pages} {144519} (\bibinfo {year} {2010})}\BibitemShut {NoStop}%
\bibitem [{\citenamefont {Hays}\ \emph {et~al.}(2021)\citenamefont {Hays},
  \citenamefont {Fatemi}, \citenamefont {Bouman}, \citenamefont {Cerrillo},
  \citenamefont {Diamond}, \citenamefont {Serniak}, \citenamefont {Connolly},
  \citenamefont {Krogstrup}, \citenamefont {Nyg{\aa}rd}, \citenamefont
  {Levy~Yeyati}, \citenamefont {Geresdi},\ and\ \citenamefont
  {Devoret}}]{haysCoherentManipulationAndreev2021}%
  \BibitemOpen
  \bibfield  {author} {\bibinfo {author} {\bibfnamefont {M.}~\bibnamefont
  {Hays}}, \bibinfo {author} {\bibfnamefont {V.}~\bibnamefont {Fatemi}},
  \bibinfo {author} {\bibfnamefont {D.}~\bibnamefont {Bouman}}, \bibinfo
  {author} {\bibfnamefont {J.}~\bibnamefont {Cerrillo}}, \bibinfo {author}
  {\bibfnamefont {S.}~\bibnamefont {Diamond}}, \bibinfo {author} {\bibfnamefont
  {K.}~\bibnamefont {Serniak}}, \bibinfo {author} {\bibfnamefont
  {T.}~\bibnamefont {Connolly}}, \bibinfo {author} {\bibfnamefont
  {P.}~\bibnamefont {Krogstrup}}, \bibinfo {author} {\bibfnamefont
  {J.}~\bibnamefont {Nyg{\aa}rd}}, \bibinfo {author} {\bibfnamefont
  {A.}~\bibnamefont {Levy~Yeyati}}, \bibinfo {author} {\bibfnamefont
  {A.}~\bibnamefont {Geresdi}},\ and\ \bibinfo {author} {\bibfnamefont {M.~H.}\
  \bibnamefont {Devoret}},\ }\bibfield  {title} {\bibinfo {title} {Coherent
  manipulation of an {{Andreev}} spin qubit},\ }\href
  {https://doi.org/10.1126/science.abf0345} {\bibfield  {journal} {\bibinfo
  {journal} {Science}\ }\textbf {\bibinfo {volume} {373}},\ \bibinfo {pages}
  {430} (\bibinfo {year} {2021})}\BibitemShut {NoStop}%
\bibitem [{\citenamefont {{Pita-Vidal}}\ \emph {et~al.}(2023)\citenamefont
  {{Pita-Vidal}}, \citenamefont {Bargerbos}, \citenamefont {{\v Z}itko},
  \citenamefont {Splitthoff}, \citenamefont {Gr{\"u}nhaupt}, \citenamefont
  {Wesdorp}, \citenamefont {Liu}, \citenamefont {Kouwenhoven}, \citenamefont
  {Aguado}, \citenamefont {{van Heck}}, \citenamefont {Kou},\ and\
  \citenamefont {Andersen}}]{pita-vidalDirectManipulationSuperconducting2023}%
  \BibitemOpen
  \bibfield  {author} {\bibinfo {author} {\bibfnamefont {M.}~\bibnamefont
  {{Pita-Vidal}}}, \bibinfo {author} {\bibfnamefont {A.}~\bibnamefont
  {Bargerbos}}, \bibinfo {author} {\bibfnamefont {R.}~\bibnamefont {{\v
  Z}itko}}, \bibinfo {author} {\bibfnamefont {L.~J.}\ \bibnamefont
  {Splitthoff}}, \bibinfo {author} {\bibfnamefont {L.}~\bibnamefont
  {Gr{\"u}nhaupt}}, \bibinfo {author} {\bibfnamefont {J.~J.}\ \bibnamefont
  {Wesdorp}}, \bibinfo {author} {\bibfnamefont {Y.}~\bibnamefont {Liu}},
  \bibinfo {author} {\bibfnamefont {L.~P.}\ \bibnamefont {Kouwenhoven}},
  \bibinfo {author} {\bibfnamefont {R.}~\bibnamefont {Aguado}}, \bibinfo
  {author} {\bibfnamefont {B.}~\bibnamefont {{van Heck}}}, \bibinfo {author}
  {\bibfnamefont {A.}~\bibnamefont {Kou}},\ and\ \bibinfo {author}
  {\bibfnamefont {C.~K.}\ \bibnamefont {Andersen}},\ }\bibfield  {title}
  {\bibinfo {title} {Direct manipulation of a superconducting spin qubit
  strongly coupled to a transmon qubit},\ }\href
  {https://doi.org/10.1038/s41567-023-02071-x} {\bibfield  {journal} {\bibinfo
  {journal} {Nature Physics}\ }\textbf {\bibinfo {volume} {19}},\ \bibinfo
  {pages} {1110} (\bibinfo {year} {2023})}\BibitemShut {NoStop}%
\bibitem [{\citenamefont {{Pita-Vidal}}\ \emph {et~al.}(2024)\citenamefont
  {{Pita-Vidal}}, \citenamefont {Wesdorp}, \citenamefont {Splitthoff},
  \citenamefont {Bargerbos}, \citenamefont {Liu}, \citenamefont {Kouwenhoven},\
  and\ \citenamefont {Andersen}}]{pita-vidalStrongTunableCoupling2024}%
  \BibitemOpen
  \bibfield  {author} {\bibinfo {author} {\bibfnamefont {M.}~\bibnamefont
  {{Pita-Vidal}}}, \bibinfo {author} {\bibfnamefont {J.~J.}\ \bibnamefont
  {Wesdorp}}, \bibinfo {author} {\bibfnamefont {L.~J.}\ \bibnamefont
  {Splitthoff}}, \bibinfo {author} {\bibfnamefont {A.}~\bibnamefont
  {Bargerbos}}, \bibinfo {author} {\bibfnamefont {Y.}~\bibnamefont {Liu}},
  \bibinfo {author} {\bibfnamefont {L.~P.}\ \bibnamefont {Kouwenhoven}},\ and\
  \bibinfo {author} {\bibfnamefont {C.~K.}\ \bibnamefont {Andersen}},\
  }\bibfield  {title} {\bibinfo {title} {Strong tunable coupling between two
  distant superconducting spin qubits},\ }\href
  {https://doi.org/10.1038/s41567-024-02497-x} {\bibfield  {journal} {\bibinfo
  {journal} {Nature Physics}\ }\textbf {\bibinfo {volume} {20}},\ \bibinfo
  {pages} {1158} (\bibinfo {year} {2024})}\BibitemShut {NoStop}%
\bibitem [{\citenamefont {{Pita-Vidal}}\ \emph {et~al.}(2025)\citenamefont
  {{Pita-Vidal}}, \citenamefont {Wesdorp},\ and\ \citenamefont
  {Andersen}}]{pita-vidalBlueprintAlltoAllConnectedSuperconducting2025a}%
  \BibitemOpen
  \bibfield  {author} {\bibinfo {author} {\bibfnamefont {M.}~\bibnamefont
  {{Pita-Vidal}}}, \bibinfo {author} {\bibfnamefont {J.~J.}\ \bibnamefont
  {Wesdorp}},\ and\ \bibinfo {author} {\bibfnamefont {C.~K.}\ \bibnamefont
  {Andersen}},\ }\bibfield  {title} {\bibinfo {title} {Blueprint for
  {{All}}-to-{{All-Connected Superconducting Spin Qubits}}},\ }\href
  {https://doi.org/10.1103/PRXQuantum.6.010308} {\bibfield  {journal} {\bibinfo
   {journal} {PRX Quantum}\ }\textbf {\bibinfo {volume} {6}},\ \bibinfo {pages}
  {010308} (\bibinfo {year} {2025})}\BibitemShut {NoStop}%
\bibitem [{\citenamefont {Dvir}\ \emph {et~al.}(2023)\citenamefont {Dvir},
  \citenamefont {Wang}, \citenamefont {{van Loo}}, \citenamefont {Liu},
  \citenamefont {Mazur}, \citenamefont {Bordin}, \citenamefont {Ten~Haaf},
  \citenamefont {Wang}, \citenamefont {{van Driel}}, \citenamefont {Zatelli},
  \citenamefont {Li}, \citenamefont {Malinowski}, \citenamefont {Gazibegovic},
  \citenamefont {Badawy}, \citenamefont {Bakkers}, \citenamefont {Wimmer},\
  and\ \citenamefont {Kouwenhoven}}]{dvirRealizationMinimalKitaev2023}%
  \BibitemOpen
  \bibfield  {author} {\bibinfo {author} {\bibfnamefont {T.}~\bibnamefont
  {Dvir}}, \bibinfo {author} {\bibfnamefont {G.}~\bibnamefont {Wang}}, \bibinfo
  {author} {\bibfnamefont {N.}~\bibnamefont {{van Loo}}}, \bibinfo {author}
  {\bibfnamefont {C.-X.}\ \bibnamefont {Liu}}, \bibinfo {author} {\bibfnamefont
  {G.~P.}\ \bibnamefont {Mazur}}, \bibinfo {author} {\bibfnamefont
  {A.}~\bibnamefont {Bordin}}, \bibinfo {author} {\bibfnamefont {S.~L.~D.}\
  \bibnamefont {Ten~Haaf}}, \bibinfo {author} {\bibfnamefont {J.-Y.}\
  \bibnamefont {Wang}}, \bibinfo {author} {\bibfnamefont {D.}~\bibnamefont
  {{van Driel}}}, \bibinfo {author} {\bibfnamefont {F.}~\bibnamefont
  {Zatelli}}, \bibinfo {author} {\bibfnamefont {X.}~\bibnamefont {Li}},
  \bibinfo {author} {\bibfnamefont {F.~K.}\ \bibnamefont {Malinowski}},
  \bibinfo {author} {\bibfnamefont {S.}~\bibnamefont {Gazibegovic}}, \bibinfo
  {author} {\bibfnamefont {G.}~\bibnamefont {Badawy}}, \bibinfo {author}
  {\bibfnamefont {E.~P. A.~M.}\ \bibnamefont {Bakkers}}, \bibinfo {author}
  {\bibfnamefont {M.}~\bibnamefont {Wimmer}},\ and\ \bibinfo {author}
  {\bibfnamefont {L.~P.}\ \bibnamefont {Kouwenhoven}},\ }\bibfield  {title}
  {\bibinfo {title} {Realization of a minimal {{Kitaev}} chain in coupled
  quantum dots},\ }\href {https://doi.org/10.1038/s41586-022-05585-1}
  {\bibfield  {journal} {\bibinfo  {journal} {Nature}\ }\textbf {\bibinfo
  {volume} {614}},\ \bibinfo {pages} {445} (\bibinfo {year}
  {2023})}\BibitemShut {NoStop}%
\bibitem [{\citenamefont {Wang}\ \emph {et~al.}(2022)\citenamefont {Wang},
  \citenamefont {Dvir}, \citenamefont {Mazur}, \citenamefont {Liu},
  \citenamefont {{van Loo}}, \citenamefont {Ten~Haaf}, \citenamefont {Bordin},
  \citenamefont {Gazibegovic}, \citenamefont {Badawy}, \citenamefont {Bakkers},
  \citenamefont {Wimmer},\ and\ \citenamefont
  {Kouwenhoven}}]{wangSingletTripletCooper2022}%
  \BibitemOpen
  \bibfield  {author} {\bibinfo {author} {\bibfnamefont {G.}~\bibnamefont
  {Wang}}, \bibinfo {author} {\bibfnamefont {T.}~\bibnamefont {Dvir}}, \bibinfo
  {author} {\bibfnamefont {G.~P.}\ \bibnamefont {Mazur}}, \bibinfo {author}
  {\bibfnamefont {C.-X.}\ \bibnamefont {Liu}}, \bibinfo {author} {\bibfnamefont
  {N.}~\bibnamefont {{van Loo}}}, \bibinfo {author} {\bibfnamefont {S.~L.~D.}\
  \bibnamefont {Ten~Haaf}}, \bibinfo {author} {\bibfnamefont {A.}~\bibnamefont
  {Bordin}}, \bibinfo {author} {\bibfnamefont {S.}~\bibnamefont {Gazibegovic}},
  \bibinfo {author} {\bibfnamefont {G.}~\bibnamefont {Badawy}}, \bibinfo
  {author} {\bibfnamefont {E.~P. A.~M.}\ \bibnamefont {Bakkers}}, \bibinfo
  {author} {\bibfnamefont {M.}~\bibnamefont {Wimmer}},\ and\ \bibinfo {author}
  {\bibfnamefont {L.~P.}\ \bibnamefont {Kouwenhoven}},\ }\bibfield  {title}
  {\bibinfo {title} {Singlet and triplet {{Cooper}} pair splitting in hybrid
  superconducting nanowires},\ }\href
  {https://doi.org/10.1038/s41586-022-05352-2} {\bibfield  {journal} {\bibinfo
  {journal} {Nature}\ }\textbf {\bibinfo {volume} {612}},\ \bibinfo {pages}
  {448} (\bibinfo {year} {2022})}\BibitemShut {NoStop}%
\bibitem [{\citenamefont {Choi}\ \emph {et~al.}(2000)\citenamefont {Choi},
  \citenamefont {Bruder},\ and\ \citenamefont
  {Loss}}]{choiSpindependentJosephsonCurrent2000}%
  \BibitemOpen
  \bibfield  {author} {\bibinfo {author} {\bibfnamefont {M.-S.}\ \bibnamefont
  {Choi}}, \bibinfo {author} {\bibfnamefont {C.}~\bibnamefont {Bruder}},\ and\
  \bibinfo {author} {\bibfnamefont {D.}~\bibnamefont {Loss}},\ }\bibfield
  {title} {\bibinfo {title} {Spin-dependent {{Josephson}} current through
  double quantum dots and measurement of entangled electron states},\ }\href
  {https://doi.org/10.1103/PhysRevB.62.13569} {\bibfield  {journal} {\bibinfo
  {journal} {Physical Review B}\ }\textbf {\bibinfo {volume} {62}},\ \bibinfo
  {pages} {13569} (\bibinfo {year} {2000})}\BibitemShut {NoStop}%
\bibitem [{\citenamefont {Bouman}\ \emph {et~al.}(2020)\citenamefont {Bouman},
  \citenamefont {{van Gulik}}, \citenamefont {Steffensen}, \citenamefont
  {Pataki}, \citenamefont {Boross}, \citenamefont {Krogstrup}, \citenamefont
  {Nyg{\aa}rd}, \citenamefont {Paaske}, \citenamefont {P{\'a}lyi},\ and\
  \citenamefont {Geresdi}}]{boumanTripletblockadedJosephsonSupercurrent2020}%
  \BibitemOpen
  \bibfield  {author} {\bibinfo {author} {\bibfnamefont {D.}~\bibnamefont
  {Bouman}}, \bibinfo {author} {\bibfnamefont {R.~J.~J.}\ \bibnamefont {{van
  Gulik}}}, \bibinfo {author} {\bibfnamefont {G.}~\bibnamefont {Steffensen}},
  \bibinfo {author} {\bibfnamefont {D.}~\bibnamefont {Pataki}}, \bibinfo
  {author} {\bibfnamefont {P.}~\bibnamefont {Boross}}, \bibinfo {author}
  {\bibfnamefont {P.}~\bibnamefont {Krogstrup}}, \bibinfo {author}
  {\bibfnamefont {J.}~\bibnamefont {Nyg{\aa}rd}}, \bibinfo {author}
  {\bibfnamefont {J.}~\bibnamefont {Paaske}}, \bibinfo {author} {\bibfnamefont
  {A.}~\bibnamefont {P{\'a}lyi}},\ and\ \bibinfo {author} {\bibfnamefont
  {A.}~\bibnamefont {Geresdi}},\ }\bibfield  {title} {\bibinfo {title}
  {Triplet-blockaded {{Josephson}} supercurrent in double quantum dots},\
  }\href {https://doi.org/10.1103/PhysRevB.102.220505} {\bibfield  {journal}
  {\bibinfo  {journal} {Physical Review B}\ }\textbf {\bibinfo {volume}
  {102}},\ \bibinfo {pages} {220505} (\bibinfo {year} {2020})}\BibitemShut
  {NoStop}%
\bibitem [{\citenamefont {Spethmann}\ \emph {et~al.}(2022)\citenamefont
  {Spethmann}, \citenamefont {Zhang}, \citenamefont {Klinovaja},\ and\
  \citenamefont {Loss}}]{spethmannCoupledSuperconductingSpin2022}%
  \BibitemOpen
  \bibfield  {author} {\bibinfo {author} {\bibfnamefont {M.}~\bibnamefont
  {Spethmann}}, \bibinfo {author} {\bibfnamefont {X.-P.}\ \bibnamefont
  {Zhang}}, \bibinfo {author} {\bibfnamefont {J.}~\bibnamefont {Klinovaja}},\
  and\ \bibinfo {author} {\bibfnamefont {D.}~\bibnamefont {Loss}},\ }\bibfield
  {title} {\bibinfo {title} {Coupled superconducting spin qubits with
  spin-orbit interaction},\ }\href
  {https://doi.org/10.1103/PhysRevB.106.115411} {\bibfield  {journal} {\bibinfo
   {journal} {Physical Review B}\ }\textbf {\bibinfo {volume} {106}},\ \bibinfo
  {pages} {115411} (\bibinfo {year} {2022})}\BibitemShut {NoStop}%
\bibitem [{\citenamefont {Smithson}\ and\ \citenamefont
  {Legg}(2026)}]{smithsonQuantumStateSuperconducting2026}%
  \BibitemOpen
  \bibfield  {author} {\bibinfo {author} {\bibfnamefont {B.~A.}\ \bibnamefont
  {Smithson}}\ and\ \bibinfo {author} {\bibfnamefont {H.~F.}\ \bibnamefont
  {Legg}},\ }\href@noop {} {\bibinfo {title} {Quantum state superconducting
  diode effect through a pair of {{Andreev}} spin qubits}} (\bibinfo {year}
  {2026}),\ \Eprint {https://arxiv.org/abs/2612.25387} {arXiv:2612.25387}
  \BibitemShut {NoStop}%
\bibitem [{\citenamefont {Leijnse}\ and\ \citenamefont
  {Flensberg}(2013)}]{leijnseCouplingSpinQubits2013}%
  \BibitemOpen
  \bibfield  {author} {\bibinfo {author} {\bibfnamefont {M.}~\bibnamefont
  {Leijnse}}\ and\ \bibinfo {author} {\bibfnamefont {K.}~\bibnamefont
  {Flensberg}},\ }\bibfield  {title} {\bibinfo {title} {Coupling {{Spin
  Qubits}} via {{Superconductors}}},\ }\href
  {https://doi.org/10.1103/PhysRevLett.111.060501} {\bibfield  {journal}
  {\bibinfo  {journal} {Physical Review Letters}\ }\textbf {\bibinfo {volume}
  {111}},\ \bibinfo {pages} {060501} (\bibinfo {year} {2013})}\BibitemShut
  {NoStop}%
\bibitem [{\citenamefont {Spethmann}\ \emph {et~al.}(2024)\citenamefont
  {Spethmann}, \citenamefont {Bosco}, \citenamefont {Hofmann}, \citenamefont
  {Klinovaja},\ and\ \citenamefont
  {Loss}}]{spethmannHighfidelityTwoqubitGates2024}%
  \BibitemOpen
  \bibfield  {author} {\bibinfo {author} {\bibfnamefont {M.}~\bibnamefont
  {Spethmann}}, \bibinfo {author} {\bibfnamefont {S.}~\bibnamefont {Bosco}},
  \bibinfo {author} {\bibfnamefont {A.}~\bibnamefont {Hofmann}}, \bibinfo
  {author} {\bibfnamefont {J.}~\bibnamefont {Klinovaja}},\ and\ \bibinfo
  {author} {\bibfnamefont {D.}~\bibnamefont {Loss}},\ }\bibfield  {title}
  {\bibinfo {title} {High-fidelity two-qubit gates of hybrid
  superconducting-semiconducting singlet-triplet qubits},\ }\href
  {https://doi.org/10.1103/PhysRevB.109.085303} {\bibfield  {journal} {\bibinfo
   {journal} {Physical Review B}\ }\textbf {\bibinfo {volume} {109}},\ \bibinfo
  {pages} {085303} (\bibinfo {year} {2024})}\BibitemShut {NoStop}%
\bibitem [{\citenamefont {Geier}\ \emph {et~al.}(2024)\citenamefont {Geier},
  \citenamefont {Souto}, \citenamefont {Schulenborg}, \citenamefont {Asaad},
  \citenamefont {Leijnse},\ and\ \citenamefont
  {Flensberg}}]{geierFermionparityQubitProximitized2024}%
  \BibitemOpen
  \bibfield  {author} {\bibinfo {author} {\bibfnamefont {M.}~\bibnamefont
  {Geier}}, \bibinfo {author} {\bibfnamefont {R.~S.}\ \bibnamefont {Souto}},
  \bibinfo {author} {\bibfnamefont {J.}~\bibnamefont {Schulenborg}}, \bibinfo
  {author} {\bibfnamefont {S.}~\bibnamefont {Asaad}}, \bibinfo {author}
  {\bibfnamefont {M.}~\bibnamefont {Leijnse}},\ and\ \bibinfo {author}
  {\bibfnamefont {K.}~\bibnamefont {Flensberg}},\ }\bibfield  {title} {\bibinfo
  {title} {Fermion-parity qubit in a proximitized double quantum dot},\ }\href
  {https://doi.org/10.1103/PhysRevResearch.6.023281} {\bibfield  {journal}
  {\bibinfo  {journal} {Physical Review Research}\ }\textbf {\bibinfo {volume}
  {6}},\ \bibinfo {pages} {023281} (\bibinfo {year} {2024})}\BibitemShut
  {NoStop}%
\bibitem [{\citenamefont {Steffensen}\ and\ \citenamefont
  {Yeyati}(2025)}]{steffensenYuShibaRusinovBondQubitDouble2025}%
  \BibitemOpen
  \bibfield  {author} {\bibinfo {author} {\bibfnamefont {G.~O.}\ \bibnamefont
  {Steffensen}}\ and\ \bibinfo {author} {\bibfnamefont {A.~L.}\ \bibnamefont
  {Yeyati}},\ }\bibfield  {title} {\bibinfo {title}
  {Yu-{{Shiba-Rusinov}}--{{Bond Qubit}} in a {{Double Quantum Dot}} with
  {{Circuit-QED Operation}}},\ }\href
  {https://doi.org/10.1103/PRXQuantum.6.020329} {\bibfield  {journal} {\bibinfo
   {journal} {PRX Quantum}\ }\textbf {\bibinfo {volume} {6}},\ \bibinfo {pages}
  {020329} (\bibinfo {year} {2025})}\BibitemShut {NoStop}%
\bibitem [{\citenamefont {Lotkov}\ \emph {et~al.}(2026)\citenamefont {Lotkov},
  \citenamefont {Spethmann},\ and\ \citenamefont
  {Loss}}]{lotkovSuperconductingSinglettripletQubits2026}%
  \BibitemOpen
  \bibfield  {author} {\bibinfo {author} {\bibfnamefont {A.}~\bibnamefont
  {Lotkov}}, \bibinfo {author} {\bibfnamefont {M.}~\bibnamefont {Spethmann}},\
  and\ \bibinfo {author} {\bibfnamefont {D.}~\bibnamefont {Loss}},\ }\href@noop
  {} {\bibinfo {title} {Superconducting singlet-triplet qubits}} (\bibinfo
  {year} {2026}),\ \Eprint {https://arxiv.org/abs/2607.09508}
  {arXiv:2607.09508} \BibitemShut {NoStop}%
\bibitem [{\citenamefont {Burkard}(1999)}]{burkardCoupledQuantumDots1999}%
  \BibitemOpen
  \bibfield  {author} {\bibinfo {author} {\bibfnamefont {G.}~\bibnamefont
  {Burkard}},\ }\bibfield  {title} {\bibinfo {title} {Coupled quantum dots as
  quantum gates},\ }\href {https://doi.org/10.1103/PhysRevB.59.2070} {\bibfield
   {journal} {\bibinfo  {journal} {Physical Review B}\ }\textbf {\bibinfo
  {volume} {59}},\ \bibinfo {pages} {2070} (\bibinfo {year}
  {1999})}\BibitemShut {NoStop}%
\bibitem [{\citenamefont
  {Dzyaloshinsky}(1958)}]{dzyaloshinskyThermodynamicTheoryWeak1958}%
  \BibitemOpen
  \bibfield  {author} {\bibinfo {author} {\bibfnamefont {I.}~\bibnamefont
  {Dzyaloshinsky}},\ }\bibfield  {title} {\bibinfo {title} {A thermodynamic
  theory of ``weak'' ferromagnetism of antiferromagnetics},\ }\href
  {https://doi.org/10.1016/0022-3697(58)90076-3} {\bibfield  {journal}
  {\bibinfo  {journal} {Journal of Physics and Chemistry of Solids}\ }\textbf
  {\bibinfo {volume} {4}},\ \bibinfo {pages} {241} (\bibinfo {year}
  {1958})}\BibitemShut {NoStop}%
\bibitem [{\citenamefont
  {Moriya}(1960)}]{moriyaAnisotropicSuperexchangeInteraction1960}%
  \BibitemOpen
  \bibfield  {author} {\bibinfo {author} {\bibfnamefont {T.}~\bibnamefont
  {Moriya}},\ }\bibfield  {title} {\bibinfo {title} {Anisotropic
  {{Superexchange Interaction}} and {{Weak Ferromagnetism}}},\ }\href
  {https://doi.org/10.1103/PhysRev.120.91} {\bibfield  {journal} {\bibinfo
  {journal} {Physical Review}\ }\textbf {\bibinfo {volume} {120}},\ \bibinfo
  {pages} {91} (\bibinfo {year} {1960})}\BibitemShut {NoStop}%
\bibitem [{\citenamefont
  {Kavokin}(2001)}]{kavokinAnisotropicExchangeInteraction2001}%
  \BibitemOpen
  \bibfield  {author} {\bibinfo {author} {\bibfnamefont {K.~V.}\ \bibnamefont
  {Kavokin}},\ }\bibfield  {title} {\bibinfo {title} {Anisotropic exchange
  interaction of localized conduction-band electrons in semiconductors},\
  }\href {https://doi.org/10.1103/PhysRevB.64.075305} {\bibfield  {journal}
  {\bibinfo  {journal} {Physical Review B}\ }\textbf {\bibinfo {volume} {64}},\
  \bibinfo {pages} {075305} (\bibinfo {year} {2001})}\BibitemShut {NoStop}%
\bibitem [{\citenamefont {Stepanenko}\ \emph {et~al.}(2003)\citenamefont
  {Stepanenko}, \citenamefont {Bonesteel}, \citenamefont {DiVincenzo},
  \citenamefont {Burkard},\ and\ \citenamefont
  {Loss}}]{stepanenkoSpinorbitCouplingTimereversal2003}%
  \BibitemOpen
  \bibfield  {author} {\bibinfo {author} {\bibfnamefont {D.}~\bibnamefont
  {Stepanenko}}, \bibinfo {author} {\bibfnamefont {N.~E.}\ \bibnamefont
  {Bonesteel}}, \bibinfo {author} {\bibfnamefont {D.~P.}\ \bibnamefont
  {DiVincenzo}}, \bibinfo {author} {\bibfnamefont {G.}~\bibnamefont
  {Burkard}},\ and\ \bibinfo {author} {\bibfnamefont {D.}~\bibnamefont
  {Loss}},\ }\bibfield  {title} {\bibinfo {title} {Spin-orbit coupling and
  time-reversal symmetry in quantum gates},\ }\href
  {https://doi.org/10.1103/PhysRevB.68.115306} {\bibfield  {journal} {\bibinfo
  {journal} {Physical Review B}\ }\textbf {\bibinfo {volume} {68}},\ \bibinfo
  {pages} {115306} (\bibinfo {year} {2003})}\BibitemShut {NoStop}%
\bibitem [{\citenamefont {Jock}\ \emph {et~al.}(2018)\citenamefont {Jock},
  \citenamefont {Jacobson}, \citenamefont {{Harvey-Collard}}, \citenamefont
  {Mounce}, \citenamefont {Srinivasa}, \citenamefont {Ward}, \citenamefont
  {Anderson}, \citenamefont {Manginell}, \citenamefont {Wendt}, \citenamefont
  {Rudolph}, \citenamefont {Pluym}, \citenamefont {Gamble}, \citenamefont
  {Baczewski}, \citenamefont {Witzel},\ and\ \citenamefont
  {Carroll}}]{jockSiliconMetaloxidesemiconductorElectron2018}%
  \BibitemOpen
  \bibfield  {author} {\bibinfo {author} {\bibfnamefont {R.~M.}\ \bibnamefont
  {Jock}}, \bibinfo {author} {\bibfnamefont {N.~T.}\ \bibnamefont {Jacobson}},
  \bibinfo {author} {\bibfnamefont {P.}~\bibnamefont {{Harvey-Collard}}},
  \bibinfo {author} {\bibfnamefont {A.~M.}\ \bibnamefont {Mounce}}, \bibinfo
  {author} {\bibfnamefont {V.}~\bibnamefont {Srinivasa}}, \bibinfo {author}
  {\bibfnamefont {D.~R.}\ \bibnamefont {Ward}}, \bibinfo {author}
  {\bibfnamefont {J.}~\bibnamefont {Anderson}}, \bibinfo {author}
  {\bibfnamefont {R.}~\bibnamefont {Manginell}}, \bibinfo {author}
  {\bibfnamefont {J.~R.}\ \bibnamefont {Wendt}}, \bibinfo {author}
  {\bibfnamefont {M.}~\bibnamefont {Rudolph}}, \bibinfo {author} {\bibfnamefont
  {T.}~\bibnamefont {Pluym}}, \bibinfo {author} {\bibfnamefont {J.~K.}\
  \bibnamefont {Gamble}}, \bibinfo {author} {\bibfnamefont {A.~D.}\
  \bibnamefont {Baczewski}}, \bibinfo {author} {\bibfnamefont {W.~M.}\
  \bibnamefont {Witzel}},\ and\ \bibinfo {author} {\bibfnamefont {M.~S.}\
  \bibnamefont {Carroll}},\ }\bibfield  {title} {\bibinfo {title} {A silicon
  metal-oxide-semiconductor electron spin-orbit qubit},\ }\href
  {https://doi.org/10.1038/s41467-018-04200-0} {\bibfield  {journal} {\bibinfo
  {journal} {Nature Communications}\ }\textbf {\bibinfo {volume} {9}},\
  \bibinfo {pages} {1768} (\bibinfo {year} {2018})}\BibitemShut {NoStop}%
\bibitem [{\citenamefont {Jirovec}\ \emph {et~al.}(2022)\citenamefont
  {Jirovec}, \citenamefont {Mutter}, \citenamefont {Hofmann}, \citenamefont
  {Crippa}, \citenamefont {Rychetsky}, \citenamefont {Craig}, \citenamefont
  {Kukucka}, \citenamefont {Martins}, \citenamefont {Ballabio}, \citenamefont
  {Ares}, \citenamefont {Chrastina}, \citenamefont {Isella}, \citenamefont
  {Burkard},\ and\ \citenamefont
  {Katsaros}}]{jirovecDynamicsHoleSinglettriplet2022}%
  \BibitemOpen
  \bibfield  {author} {\bibinfo {author} {\bibfnamefont {D.}~\bibnamefont
  {Jirovec}}, \bibinfo {author} {\bibfnamefont {P.~M.}\ \bibnamefont {Mutter}},
  \bibinfo {author} {\bibfnamefont {A.}~\bibnamefont {Hofmann}}, \bibinfo
  {author} {\bibfnamefont {A.}~\bibnamefont {Crippa}}, \bibinfo {author}
  {\bibfnamefont {M.}~\bibnamefont {Rychetsky}}, \bibinfo {author}
  {\bibfnamefont {D.~L.}\ \bibnamefont {Craig}}, \bibinfo {author}
  {\bibfnamefont {J.}~\bibnamefont {Kukucka}}, \bibinfo {author} {\bibfnamefont
  {F.}~\bibnamefont {Martins}}, \bibinfo {author} {\bibfnamefont
  {A.}~\bibnamefont {Ballabio}}, \bibinfo {author} {\bibfnamefont
  {N.}~\bibnamefont {Ares}}, \bibinfo {author} {\bibfnamefont {D.}~\bibnamefont
  {Chrastina}}, \bibinfo {author} {\bibfnamefont {G.}~\bibnamefont {Isella}},
  \bibinfo {author} {\bibfnamefont {G.}~\bibnamefont {Burkard}},\ and\ \bibinfo
  {author} {\bibfnamefont {G.}~\bibnamefont {Katsaros}},\ }\bibfield  {title}
  {\bibinfo {title} {Dynamics of {{Hole Singlet-Triplet Qubits}} with {{Large}}
  {$g$}-{{Factor Differences}}},\ }\href
  {https://doi.org/10.1103/PhysRevLett.128.126803} {\bibfield  {journal}
  {\bibinfo  {journal} {Physical Review Letters}\ }\textbf {\bibinfo {volume}
  {128}},\ \bibinfo {pages} {126803} (\bibinfo {year} {2022})}\BibitemShut
  {NoStop}%
\bibitem [{\citenamefont {Scappucci}\ \emph {et~al.}(2021)\citenamefont
  {Scappucci}, \citenamefont {Kloeffel}, \citenamefont {Zwanenburg},
  \citenamefont {Loss}, \citenamefont {Myronov}, \citenamefont {Zhang},
  \citenamefont {De~Franceschi}, \citenamefont {Katsaros},\ and\ \citenamefont
  {Veldhorst}}]{scappucciGermaniumQuantumInformation2021a}%
  \BibitemOpen
  \bibfield  {author} {\bibinfo {author} {\bibfnamefont {G.}~\bibnamefont
  {Scappucci}}, \bibinfo {author} {\bibfnamefont {C.}~\bibnamefont {Kloeffel}},
  \bibinfo {author} {\bibfnamefont {F.~A.}\ \bibnamefont {Zwanenburg}},
  \bibinfo {author} {\bibfnamefont {D.}~\bibnamefont {Loss}}, \bibinfo {author}
  {\bibfnamefont {M.}~\bibnamefont {Myronov}}, \bibinfo {author} {\bibfnamefont
  {J.-J.}\ \bibnamefont {Zhang}}, \bibinfo {author} {\bibfnamefont
  {S.}~\bibnamefont {De~Franceschi}}, \bibinfo {author} {\bibfnamefont
  {G.}~\bibnamefont {Katsaros}},\ and\ \bibinfo {author} {\bibfnamefont
  {M.}~\bibnamefont {Veldhorst}},\ }\bibfield  {title} {\bibinfo {title} {The
  germanium quantum information route},\ }\href
  {https://doi.org/10.1038/s41578-020-00262-z} {\bibfield  {journal} {\bibinfo
  {journal} {Nature Reviews Materials}\ }\textbf {\bibinfo {volume} {6}},\
  \bibinfo {pages} {926} (\bibinfo {year} {2021})}\BibitemShut {NoStop}%
\bibitem [{\citenamefont {Johnson}\ \emph
  {et~al.}(2005{\natexlab{a}})\citenamefont {Johnson}, \citenamefont {Petta},
  \citenamefont {Taylor}, \citenamefont {Yacoby}, \citenamefont {Lukin},
  \citenamefont {Marcus}, \citenamefont {Hanson},\ and\ \citenamefont
  {Gossard}}]{johnsonTripletSingletSpin2005}%
  \BibitemOpen
  \bibfield  {author} {\bibinfo {author} {\bibfnamefont {A.~C.}\ \bibnamefont
  {Johnson}}, \bibinfo {author} {\bibfnamefont {J.~R.}\ \bibnamefont {Petta}},
  \bibinfo {author} {\bibfnamefont {J.~M.}\ \bibnamefont {Taylor}}, \bibinfo
  {author} {\bibfnamefont {A.}~\bibnamefont {Yacoby}}, \bibinfo {author}
  {\bibfnamefont {M.~D.}\ \bibnamefont {Lukin}}, \bibinfo {author}
  {\bibfnamefont {C.~M.}\ \bibnamefont {Marcus}}, \bibinfo {author}
  {\bibfnamefont {M.~P.}\ \bibnamefont {Hanson}},\ and\ \bibinfo {author}
  {\bibfnamefont {A.~C.}\ \bibnamefont {Gossard}},\ }\bibfield  {title}
  {\bibinfo {title} {Triplet--singlet spin relaxation via nuclei in a double
  quantum dot},\ }\href {https://doi.org/10.1038/nature03815} {\bibfield
  {journal} {\bibinfo  {journal} {Nature}\ }\textbf {\bibinfo {volume} {435}},\
  \bibinfo {pages} {925} (\bibinfo {year} {2005}{\natexlab{a}})}\BibitemShut
  {NoStop}%
\bibitem [{\citenamefont {{Nadj-Perge}}\ \emph
  {et~al.}(2010{\natexlab{a}})\citenamefont {{Nadj-Perge}}, \citenamefont
  {Frolov}, \citenamefont {{van Tilburg}}, \citenamefont {Danon}, \citenamefont
  {Nazarov}, \citenamefont {Algra}, \citenamefont {Bakkers},\ and\
  \citenamefont {Kouwenhoven}}]{nadj-pergeDisentanglingEffectsSpinorbit2010}%
  \BibitemOpen
  \bibfield  {author} {\bibinfo {author} {\bibfnamefont {S.}~\bibnamefont
  {{Nadj-Perge}}}, \bibinfo {author} {\bibfnamefont {S.~M.}\ \bibnamefont
  {Frolov}}, \bibinfo {author} {\bibfnamefont {J.~W.~W.}\ \bibnamefont {{van
  Tilburg}}}, \bibinfo {author} {\bibfnamefont {J.}~\bibnamefont {Danon}},
  \bibinfo {author} {\bibfnamefont {{\relax Yu}.~V.}\ \bibnamefont {Nazarov}},
  \bibinfo {author} {\bibfnamefont {R.}~\bibnamefont {Algra}}, \bibinfo
  {author} {\bibfnamefont {E.~P. A.~M.}\ \bibnamefont {Bakkers}},\ and\
  \bibinfo {author} {\bibfnamefont {L.~P.}\ \bibnamefont {Kouwenhoven}},\
  }\bibfield  {title} {\bibinfo {title} {Disentangling the effects of
  spin-orbit and hyperfine interactions on spin blockade},\ }\href
  {https://doi.org/10.1103/PhysRevB.81.201305} {\bibfield  {journal} {\bibinfo
  {journal} {Physical Review B}\ }\textbf {\bibinfo {volume} {81}},\ \bibinfo
  {pages} {201305} (\bibinfo {year} {2010}{\natexlab{a}})}\BibitemShut
  {NoStop}%
\bibitem [{\citenamefont {Johnson}\ \emph
  {et~al.}(2005{\natexlab{b}})\citenamefont {Johnson}, \citenamefont {Petta},
  \citenamefont {Marcus}, \citenamefont {Hanson},\ and\ \citenamefont
  {Gossard}}]{johnsonSinglettripletSpinBlockade2005}%
  \BibitemOpen
  \bibfield  {author} {\bibinfo {author} {\bibfnamefont {A.~C.}\ \bibnamefont
  {Johnson}}, \bibinfo {author} {\bibfnamefont {J.~R.}\ \bibnamefont {Petta}},
  \bibinfo {author} {\bibfnamefont {C.~M.}\ \bibnamefont {Marcus}}, \bibinfo
  {author} {\bibfnamefont {M.~P.}\ \bibnamefont {Hanson}},\ and\ \bibinfo
  {author} {\bibfnamefont {A.~C.}\ \bibnamefont {Gossard}},\ }\bibfield
  {title} {\bibinfo {title} {Singlet-triplet spin blockade and charge sensing
  in a few-electron double quantum dot},\ }\href
  {https://doi.org/10.1103/PhysRevB.72.165308} {\bibfield  {journal} {\bibinfo
  {journal} {Physical Review B}\ }\textbf {\bibinfo {volume} {72}},\ \bibinfo
  {pages} {165308} (\bibinfo {year} {2005}{\natexlab{b}})}\BibitemShut
  {NoStop}%
\bibitem [{\citenamefont {Petersson}\ \emph {et~al.}(2010)\citenamefont
  {Petersson}, \citenamefont {Smith}, \citenamefont {Anderson}, \citenamefont
  {Atkinson}, \citenamefont {Jones},\ and\ \citenamefont
  {Ritchie}}]{peterssonChargeSpinState2010}%
  \BibitemOpen
  \bibfield  {author} {\bibinfo {author} {\bibfnamefont {K.~D.}\ \bibnamefont
  {Petersson}}, \bibinfo {author} {\bibfnamefont {C.~G.}\ \bibnamefont
  {Smith}}, \bibinfo {author} {\bibfnamefont {D.}~\bibnamefont {Anderson}},
  \bibinfo {author} {\bibfnamefont {P.}~\bibnamefont {Atkinson}}, \bibinfo
  {author} {\bibfnamefont {G.~A.~C.}\ \bibnamefont {Jones}},\ and\ \bibinfo
  {author} {\bibfnamefont {D.~A.}\ \bibnamefont {Ritchie}},\ }\bibfield
  {title} {\bibinfo {title} {Charge and {{Spin State Readout}} of a {{Double
  Quantum Dot Coupled}} to a {{Resonator}}},\ }\href
  {https://doi.org/10.1021/nl100663w} {\bibfield  {journal} {\bibinfo
  {journal} {Nano Letters}\ }\textbf {\bibinfo {volume} {10}},\ \bibinfo
  {pages} {2789} (\bibinfo {year} {2010})}\BibitemShut {NoStop}%
\bibitem [{\citenamefont {West}\ \emph {et~al.}(2019)\citenamefont {West},
  \citenamefont {Hensen}, \citenamefont {Jouan}, \citenamefont {Tanttu},
  \citenamefont {Yang}, \citenamefont {Rossi}, \citenamefont
  {{Gonzalez-Zalba}}, \citenamefont {Hudson}, \citenamefont {Morello},
  \citenamefont {Reilly},\ and\ \citenamefont
  {Dzurak}}]{westGatebasedSingleshotReadout2019}%
  \BibitemOpen
  \bibfield  {author} {\bibinfo {author} {\bibfnamefont {A.}~\bibnamefont
  {West}}, \bibinfo {author} {\bibfnamefont {B.}~\bibnamefont {Hensen}},
  \bibinfo {author} {\bibfnamefont {A.}~\bibnamefont {Jouan}}, \bibinfo
  {author} {\bibfnamefont {T.}~\bibnamefont {Tanttu}}, \bibinfo {author}
  {\bibfnamefont {C.-H.}\ \bibnamefont {Yang}}, \bibinfo {author}
  {\bibfnamefont {A.}~\bibnamefont {Rossi}}, \bibinfo {author} {\bibfnamefont
  {M.~F.}\ \bibnamefont {{Gonzalez-Zalba}}}, \bibinfo {author} {\bibfnamefont
  {F.}~\bibnamefont {Hudson}}, \bibinfo {author} {\bibfnamefont
  {A.}~\bibnamefont {Morello}}, \bibinfo {author} {\bibfnamefont {D.~J.}\
  \bibnamefont {Reilly}},\ and\ \bibinfo {author} {\bibfnamefont {A.~S.}\
  \bibnamefont {Dzurak}},\ }\bibfield  {title} {\bibinfo {title} {Gate-based
  single-shot readout of spins in silicon},\ }\href
  {https://doi.org/10.1038/s41565-019-0400-7} {\bibfield  {journal} {\bibinfo
  {journal} {Nature Nanotechnology}\ }\textbf {\bibinfo {volume} {14}},\
  \bibinfo {pages} {437} (\bibinfo {year} {2019})}\BibitemShut {NoStop}%
\bibitem [{\citenamefont {Foletti}\ \emph {et~al.}(2009)\citenamefont
  {Foletti}, \citenamefont {Bluhm}, \citenamefont {Mahalu}, \citenamefont
  {Umansky},\ and\ \citenamefont
  {Yacoby}}]{folettiUniversalQuantumControl2009}%
  \BibitemOpen
  \bibfield  {author} {\bibinfo {author} {\bibfnamefont {S.}~\bibnamefont
  {Foletti}}, \bibinfo {author} {\bibfnamefont {H.}~\bibnamefont {Bluhm}},
  \bibinfo {author} {\bibfnamefont {D.}~\bibnamefont {Mahalu}}, \bibinfo
  {author} {\bibfnamefont {V.}~\bibnamefont {Umansky}},\ and\ \bibinfo {author}
  {\bibfnamefont {A.}~\bibnamefont {Yacoby}},\ }\bibfield  {title} {\bibinfo
  {title} {Universal quantum control of two-electron spin quantum bits using
  dynamic nuclear polarization},\ }\href {https://doi.org/10.1038/nphys1424}
  {\bibfield  {journal} {\bibinfo  {journal} {Nature Physics}\ }\textbf
  {\bibinfo {volume} {5}},\ \bibinfo {pages} {903} (\bibinfo {year}
  {2009})}\BibitemShut {NoStop}%
\bibitem [{\citenamefont {Martins}\ \emph {et~al.}(2016)\citenamefont
  {Martins}, \citenamefont {Malinowski}, \citenamefont {Nissen}, \citenamefont
  {Barnes}, \citenamefont {Fallahi}, \citenamefont {Gardner}, \citenamefont
  {Manfra}, \citenamefont {Marcus},\ and\ \citenamefont
  {Kuemmeth}}]{martinsNoiseSuppressionUsing2016}%
  \BibitemOpen
  \bibfield  {author} {\bibinfo {author} {\bibfnamefont {F.}~\bibnamefont
  {Martins}}, \bibinfo {author} {\bibfnamefont {F.~K.}\ \bibnamefont
  {Malinowski}}, \bibinfo {author} {\bibfnamefont {P.~D.}\ \bibnamefont
  {Nissen}}, \bibinfo {author} {\bibfnamefont {E.}~\bibnamefont {Barnes}},
  \bibinfo {author} {\bibfnamefont {S.}~\bibnamefont {Fallahi}}, \bibinfo
  {author} {\bibfnamefont {G.~C.}\ \bibnamefont {Gardner}}, \bibinfo {author}
  {\bibfnamefont {M.~J.}\ \bibnamefont {Manfra}}, \bibinfo {author}
  {\bibfnamefont {C.~M.}\ \bibnamefont {Marcus}},\ and\ \bibinfo {author}
  {\bibfnamefont {F.}~\bibnamefont {Kuemmeth}},\ }\bibfield  {title} {\bibinfo
  {title} {Noise {{Suppression Using Symmetric Exchange Gates}} in {{Spin
  Qubits}}},\ }\href {https://doi.org/10.1103/PhysRevLett.116.116801}
  {\bibfield  {journal} {\bibinfo  {journal} {Physical Review Letters}\
  }\textbf {\bibinfo {volume} {116}},\ \bibinfo {pages} {116801} (\bibinfo
  {year} {2016})}\BibitemShut {NoStop}%
\bibitem [{\citenamefont {Reed}\ \emph {et~al.}(2016)\citenamefont {Reed},
  \citenamefont {Maune}, \citenamefont {Andrews}, \citenamefont {Borselli},
  \citenamefont {Eng}, \citenamefont {Jura}, \citenamefont {Kiselev},
  \citenamefont {Ladd}, \citenamefont {Merkel}, \citenamefont {Milosavljevic},
  \citenamefont {Pritchett}, \citenamefont {Rakher}, \citenamefont {Ross},
  \citenamefont {Schmitz}, \citenamefont {Smith}, \citenamefont {Wright},
  \citenamefont {Gyure},\ and\ \citenamefont
  {Hunter}}]{reedReducedSensitivityCharge2016}%
  \BibitemOpen
  \bibfield  {author} {\bibinfo {author} {\bibfnamefont {M.~D.}\ \bibnamefont
  {Reed}}, \bibinfo {author} {\bibfnamefont {B.~M.}\ \bibnamefont {Maune}},
  \bibinfo {author} {\bibfnamefont {R.~W.}\ \bibnamefont {Andrews}}, \bibinfo
  {author} {\bibfnamefont {M.~G.}\ \bibnamefont {Borselli}}, \bibinfo {author}
  {\bibfnamefont {K.}~\bibnamefont {Eng}}, \bibinfo {author} {\bibfnamefont
  {M.~P.}\ \bibnamefont {Jura}}, \bibinfo {author} {\bibfnamefont {A.~A.}\
  \bibnamefont {Kiselev}}, \bibinfo {author} {\bibfnamefont {T.~D.}\
  \bibnamefont {Ladd}}, \bibinfo {author} {\bibfnamefont {S.~T.}\ \bibnamefont
  {Merkel}}, \bibinfo {author} {\bibfnamefont {I.}~\bibnamefont
  {Milosavljevic}}, \bibinfo {author} {\bibfnamefont {E.~J.}\ \bibnamefont
  {Pritchett}}, \bibinfo {author} {\bibfnamefont {M.~T.}\ \bibnamefont
  {Rakher}}, \bibinfo {author} {\bibfnamefont {R.~S.}\ \bibnamefont {Ross}},
  \bibinfo {author} {\bibfnamefont {A.~E.}\ \bibnamefont {Schmitz}}, \bibinfo
  {author} {\bibfnamefont {A.}~\bibnamefont {Smith}}, \bibinfo {author}
  {\bibfnamefont {J.~A.}\ \bibnamefont {Wright}}, \bibinfo {author}
  {\bibfnamefont {M.~F.}\ \bibnamefont {Gyure}},\ and\ \bibinfo {author}
  {\bibfnamefont {A.~T.}\ \bibnamefont {Hunter}},\ }\bibfield  {title}
  {\bibinfo {title} {Reduced {{Sensitivity}} to {{Charge Noise}} in
  {{Semiconductor Spin Qubits}} via {{Symmetric Operation}}},\ }\href
  {https://doi.org/10.1103/PhysRevLett.116.110402} {\bibfield  {journal}
  {\bibinfo  {journal} {Physical Review Letters}\ }\textbf {\bibinfo {volume}
  {116}},\ \bibinfo {pages} {110402} (\bibinfo {year} {2016})}\BibitemShut
  {NoStop}%
\bibitem [{\citenamefont {McKay}\ \emph {et~al.}(2017)\citenamefont {McKay},
  \citenamefont {Wood}, \citenamefont {Sheldon}, \citenamefont {Chow},\ and\
  \citenamefont {Gambetta}}]{mckayEfficient$Z$Gates2017}%
  \BibitemOpen
  \bibfield  {author} {\bibinfo {author} {\bibfnamefont {D.~C.}\ \bibnamefont
  {McKay}}, \bibinfo {author} {\bibfnamefont {C.~J.}\ \bibnamefont {Wood}},
  \bibinfo {author} {\bibfnamefont {S.}~\bibnamefont {Sheldon}}, \bibinfo
  {author} {\bibfnamefont {J.~M.}\ \bibnamefont {Chow}},\ and\ \bibinfo
  {author} {\bibfnamefont {J.~M.}\ \bibnamefont {Gambetta}},\ }\bibfield
  {title} {\bibinfo {title} {Efficient {$Z$} gates for quantum computing},\
  }\href {https://doi.org/10.1103/PhysRevA.96.022330} {\bibfield  {journal}
  {\bibinfo  {journal} {Physical Review A}\ }\textbf {\bibinfo {volume} {96}},\
  \bibinfo {pages} {022330} (\bibinfo {year} {2017})}\BibitemShut {NoStop}%
\bibitem [{\citenamefont {Huang}\ \emph {et~al.}(2021)\citenamefont {Huang},
  \citenamefont {Mundada}, \citenamefont {Gyenis}, \citenamefont {Schuster},
  \citenamefont {Houck},\ and\ \citenamefont
  {Koch}}]{huangEngineeringDynamicalSweet2021}%
  \BibitemOpen
  \bibfield  {author} {\bibinfo {author} {\bibfnamefont {Z.}~\bibnamefont
  {Huang}}, \bibinfo {author} {\bibfnamefont {P.~S.}\ \bibnamefont {Mundada}},
  \bibinfo {author} {\bibfnamefont {A.}~\bibnamefont {Gyenis}}, \bibinfo
  {author} {\bibfnamefont {D.~I.}\ \bibnamefont {Schuster}}, \bibinfo {author}
  {\bibfnamefont {A.~A.}\ \bibnamefont {Houck}},\ and\ \bibinfo {author}
  {\bibfnamefont {J.}~\bibnamefont {Koch}},\ }\bibfield  {title} {\bibinfo
  {title} {Engineering {{Dynamical Sweet Spots}} to {{Protect Qubits}} from
  {$1/f$} {{Noise}}},\ }\href
  {https://doi.org/10.1103/PhysRevApplied.15.034065} {\bibfield  {journal}
  {\bibinfo  {journal} {Physical Review Applied}\ }\textbf {\bibinfo {volume}
  {15}},\ \bibinfo {pages} {034065} (\bibinfo {year} {2021})}\BibitemShut
  {NoStop}%
\bibitem [{\citenamefont {Bauer}\ \emph {et~al.}(2007)\citenamefont {Bauer},
  \citenamefont {Oguri},\ and\ \citenamefont
  {Hewson}}]{bauerSpectralPropertiesLocally2007}%
  \BibitemOpen
  \bibfield  {author} {\bibinfo {author} {\bibfnamefont {J.}~\bibnamefont
  {Bauer}}, \bibinfo {author} {\bibfnamefont {A.}~\bibnamefont {Oguri}},\ and\
  \bibinfo {author} {\bibfnamefont {A.~C.}\ \bibnamefont {Hewson}},\ }\bibfield
   {title} {\bibinfo {title} {Spectral properties of locally correlated
  electrons in a {{Bardeen}}--{{Cooper}}--{{Schrieffer}} superconductor},\
  }\href {https://doi.org/10.1088/0953-8984/19/48/486211} {\bibfield  {journal}
  {\bibinfo  {journal} {Journal of Physics: Condensed Matter}\ }\textbf
  {\bibinfo {volume} {19}},\ \bibinfo {pages} {486211} (\bibinfo {year}
  {2007})}\BibitemShut {NoStop}%
\bibitem [{\citenamefont {Meng}\ \emph {et~al.}(2009)\citenamefont {Meng},
  \citenamefont {Florens},\ and\ \citenamefont
  {Simon}}]{mengSelfconsistentDescriptionAndreev2009}%
  \BibitemOpen
  \bibfield  {author} {\bibinfo {author} {\bibfnamefont {T.}~\bibnamefont
  {Meng}}, \bibinfo {author} {\bibfnamefont {S.}~\bibnamefont {Florens}},\ and\
  \bibinfo {author} {\bibfnamefont {P.}~\bibnamefont {Simon}},\ }\bibfield
  {title} {\bibinfo {title} {Self-consistent description of {{Andreev}} bound
  states in {{Josephson}} quantum dot devices},\ }\href
  {https://doi.org/10.1103/PhysRevB.79.224521} {\bibfield  {journal} {\bibinfo
  {journal} {Physical Review B}\ }\textbf {\bibinfo {volume} {79}},\ \bibinfo
  {pages} {224521} (\bibinfo {year} {2009})}\BibitemShut {NoStop}%
\bibitem [{\citenamefont {Estrada~Salda{\~n}a}\ \emph
  {et~al.}(2018)\citenamefont {Estrada~Salda{\~n}a}, \citenamefont {Vekris},
  \citenamefont {Steffensen}, \citenamefont {{\v Z}itko}, \citenamefont
  {Krogstrup}, \citenamefont {Paaske}, \citenamefont {{Grove-Rasmussen}},\ and\
  \citenamefont {Nyg{\aa}rd}}]{estradasaldanaSupercurrentDoubleQuantum2018}%
  \BibitemOpen
  \bibfield  {author} {\bibinfo {author} {\bibfnamefont {J.~C.}\ \bibnamefont
  {Estrada~Salda{\~n}a}}, \bibinfo {author} {\bibfnamefont {A.}~\bibnamefont
  {Vekris}}, \bibinfo {author} {\bibfnamefont {G.}~\bibnamefont {Steffensen}},
  \bibinfo {author} {\bibfnamefont {R.}~\bibnamefont {{\v Z}itko}}, \bibinfo
  {author} {\bibfnamefont {P.}~\bibnamefont {Krogstrup}}, \bibinfo {author}
  {\bibfnamefont {J.}~\bibnamefont {Paaske}}, \bibinfo {author} {\bibfnamefont
  {K.}~\bibnamefont {{Grove-Rasmussen}}},\ and\ \bibinfo {author}
  {\bibfnamefont {J.}~\bibnamefont {Nyg{\aa}rd}},\ }\bibfield  {title}
  {\bibinfo {title} {Supercurrent in a {{Double Quantum Dot}}},\ }\href
  {https://doi.org/10.1103/PhysRevLett.121.257701} {\bibfield  {journal}
  {\bibinfo  {journal} {Physical Review Letters}\ }\textbf {\bibinfo {volume}
  {121}},\ \bibinfo {pages} {257701} (\bibinfo {year} {2018})}\BibitemShut
  {NoStop}%
\bibitem [{\citenamefont {Estrada~Salda{\~n}a}\ \emph
  {et~al.}(2020)\citenamefont {Estrada~Salda{\~n}a}, \citenamefont {Vekris},
  \citenamefont {{\v Z}itko}, \citenamefont {Steffensen}, \citenamefont
  {Krogstrup}, \citenamefont {Paaske}, \citenamefont {{Grove-Rasmussen}},\ and\
  \citenamefont
  {Nyg{\aa}rd}}]{estradasaldanaTwoimpurityYuShibaRusinovStates2020}%
  \BibitemOpen
  \bibfield  {author} {\bibinfo {author} {\bibfnamefont {J.~C.}\ \bibnamefont
  {Estrada~Salda{\~n}a}}, \bibinfo {author} {\bibfnamefont {A.}~\bibnamefont
  {Vekris}}, \bibinfo {author} {\bibfnamefont {R.}~\bibnamefont {{\v Z}itko}},
  \bibinfo {author} {\bibfnamefont {G.}~\bibnamefont {Steffensen}}, \bibinfo
  {author} {\bibfnamefont {P.}~\bibnamefont {Krogstrup}}, \bibinfo {author}
  {\bibfnamefont {J.}~\bibnamefont {Paaske}}, \bibinfo {author} {\bibfnamefont
  {K.}~\bibnamefont {{Grove-Rasmussen}}},\ and\ \bibinfo {author}
  {\bibfnamefont {J.}~\bibnamefont {Nyg{\aa}rd}},\ }\bibfield  {title}
  {\bibinfo {title} {Two-impurity {{Yu-Shiba-Rusinov}} states in coupled
  quantum dots},\ }\href {https://doi.org/10.1103/PhysRevB.102.195143}
  {\bibfield  {journal} {\bibinfo  {journal} {Physical Review B}\ }\textbf
  {\bibinfo {volume} {102}},\ \bibinfo {pages} {195143} (\bibinfo {year}
  {2020})}\BibitemShut {NoStop}%
\bibitem [{\citenamefont {Bargerbos}\ \emph {et~al.}(2022)\citenamefont
  {Bargerbos}, \citenamefont {{Pita-Vidal}}, \citenamefont {{\v Z}itko},
  \citenamefont {{\'A}vila}, \citenamefont {Splitthoff}, \citenamefont
  {Gr{\"u}nhaupt}, \citenamefont {Wesdorp}, \citenamefont {Andersen},
  \citenamefont {Liu}, \citenamefont {Kouwenhoven}, \citenamefont {Aguado},
  \citenamefont {Kou},\ and\ \citenamefont {{van
  Heck}}}]{bargerbosSingletDoubletTransitionsQuantum2022}%
  \BibitemOpen
  \bibfield  {author} {\bibinfo {author} {\bibfnamefont {A.}~\bibnamefont
  {Bargerbos}}, \bibinfo {author} {\bibfnamefont {M.}~\bibnamefont
  {{Pita-Vidal}}}, \bibinfo {author} {\bibfnamefont {R.}~\bibnamefont {{\v
  Z}itko}}, \bibinfo {author} {\bibfnamefont {J.}~\bibnamefont {{\'A}vila}},
  \bibinfo {author} {\bibfnamefont {L.~J.}\ \bibnamefont {Splitthoff}},
  \bibinfo {author} {\bibfnamefont {L.}~\bibnamefont {Gr{\"u}nhaupt}}, \bibinfo
  {author} {\bibfnamefont {J.~J.}\ \bibnamefont {Wesdorp}}, \bibinfo {author}
  {\bibfnamefont {C.~K.}\ \bibnamefont {Andersen}}, \bibinfo {author}
  {\bibfnamefont {Y.}~\bibnamefont {Liu}}, \bibinfo {author} {\bibfnamefont
  {L.~P.}\ \bibnamefont {Kouwenhoven}}, \bibinfo {author} {\bibfnamefont
  {R.}~\bibnamefont {Aguado}}, \bibinfo {author} {\bibfnamefont
  {A.}~\bibnamefont {Kou}},\ and\ \bibinfo {author} {\bibfnamefont
  {B.}~\bibnamefont {{van Heck}}},\ }\bibfield  {title} {\bibinfo {title}
  {Singlet-{{Doublet Transitions}} of a {{Quantum Dot Josephson Junction
  Detected}} in a {{Transmon Circuit}}},\ }\href
  {https://doi.org/10.1103/PRXQuantum.3.030311} {\bibfield  {journal} {\bibinfo
   {journal} {PRX Quantum}\ }\textbf {\bibinfo {volume} {3}},\ \bibinfo {pages}
  {030311} (\bibinfo {year} {2022})}\BibitemShut {NoStop}%
\bibitem [{\citenamefont {{ten Haaf}}\ \emph {et~al.}(2024)\citenamefont {{ten
  Haaf}}, \citenamefont {Wang}, \citenamefont {Bozkurt}, \citenamefont {Liu},
  \citenamefont {Kulesh}, \citenamefont {Kim}, \citenamefont {Xiao},
  \citenamefont {Thomas}, \citenamefont {Manfra}, \citenamefont {Dvir},
  \citenamefont {Wimmer},\ and\ \citenamefont
  {Goswami}}]{tenhaafTwositeKitaevChain2024}%
  \BibitemOpen
  \bibfield  {author} {\bibinfo {author} {\bibfnamefont {S.~L.~D.}\
  \bibnamefont {{ten Haaf}}}, \bibinfo {author} {\bibfnamefont
  {Q.}~\bibnamefont {Wang}}, \bibinfo {author} {\bibfnamefont {A.~M.}\
  \bibnamefont {Bozkurt}}, \bibinfo {author} {\bibfnamefont {C.-X.}\
  \bibnamefont {Liu}}, \bibinfo {author} {\bibfnamefont {I.}~\bibnamefont
  {Kulesh}}, \bibinfo {author} {\bibfnamefont {P.}~\bibnamefont {Kim}},
  \bibinfo {author} {\bibfnamefont {D.}~\bibnamefont {Xiao}}, \bibinfo {author}
  {\bibfnamefont {C.}~\bibnamefont {Thomas}}, \bibinfo {author} {\bibfnamefont
  {M.~J.}\ \bibnamefont {Manfra}}, \bibinfo {author} {\bibfnamefont
  {T.}~\bibnamefont {Dvir}}, \bibinfo {author} {\bibfnamefont {M.}~\bibnamefont
  {Wimmer}},\ and\ \bibinfo {author} {\bibfnamefont {S.}~\bibnamefont
  {Goswami}},\ }\bibfield  {title} {\bibinfo {title} {A two-site {{Kitaev}}
  chain in a two-dimensional electron gas},\ }\href
  {https://doi.org/10.1038/s41586-024-07434-9} {\bibfield  {journal} {\bibinfo
  {journal} {Nature}\ }\textbf {\bibinfo {volume} {630}},\ \bibinfo {pages}
  {329} (\bibinfo {year} {2024})}\BibitemShut {NoStop}%
\bibitem [{\citenamefont {Liu}\ \emph {et~al.}(2022)\citenamefont {Liu},
  \citenamefont {Wang}, \citenamefont {Dvir},\ and\ \citenamefont
  {Wimmer}}]{liuTunableSuperconductingCoupling2022}%
  \BibitemOpen
  \bibfield  {author} {\bibinfo {author} {\bibfnamefont {C.-X.}\ \bibnamefont
  {Liu}}, \bibinfo {author} {\bibfnamefont {G.}~\bibnamefont {Wang}}, \bibinfo
  {author} {\bibfnamefont {T.}~\bibnamefont {Dvir}},\ and\ \bibinfo {author}
  {\bibfnamefont {M.}~\bibnamefont {Wimmer}},\ }\bibfield  {title} {\bibinfo
  {title} {Tunable {{Superconducting Coupling}} of {{Quantum Dots}} via
  {{Andreev Bound States}} in {{Semiconductor-Superconductor Nanowires}}},\
  }\href {https://doi.org/10.1103/PhysRevLett.129.267701} {\bibfield  {journal}
  {\bibinfo  {journal} {Physical Review Letters}\ }\textbf {\bibinfo {volume}
  {129}},\ \bibinfo {pages} {267701} (\bibinfo {year} {2022})}\BibitemShut
  {NoStop}%
\bibitem [{\citenamefont {{Nadj-Perge}}\ \emph
  {et~al.}(2010{\natexlab{b}})\citenamefont {{Nadj-Perge}}, \citenamefont
  {Frolov}, \citenamefont {Bakkers},\ and\ \citenamefont
  {Kouwenhoven}}]{nadj-pergeSpinorbitQubitSemiconductor2010}%
  \BibitemOpen
  \bibfield  {author} {\bibinfo {author} {\bibfnamefont {S.}~\bibnamefont
  {{Nadj-Perge}}}, \bibinfo {author} {\bibfnamefont {S.~M.}\ \bibnamefont
  {Frolov}}, \bibinfo {author} {\bibfnamefont {E.~P. a.~M.}\ \bibnamefont
  {Bakkers}},\ and\ \bibinfo {author} {\bibfnamefont {L.~P.}\ \bibnamefont
  {Kouwenhoven}},\ }\bibfield  {title} {\bibinfo {title} {Spin-orbit qubit in a
  semiconductor nanowire},\ }\href {https://doi.org/10.1038/nature09682}
  {\bibfield  {journal} {\bibinfo  {journal} {Nature}\ }\textbf {\bibinfo
  {volume} {468}},\ \bibinfo {pages} {1084} (\bibinfo {year}
  {2010}{\natexlab{b}})}\BibitemShut {NoStop}%
\bibitem [{\citenamefont {Schroer}\ \emph {et~al.}(2011)\citenamefont
  {Schroer}, \citenamefont {Petersson}, \citenamefont {Jung},\ and\
  \citenamefont {Petta}}]{schroerFieldTuning$g$2011}%
  \BibitemOpen
  \bibfield  {author} {\bibinfo {author} {\bibfnamefont {M.~D.}\ \bibnamefont
  {Schroer}}, \bibinfo {author} {\bibfnamefont {K.~D.}\ \bibnamefont
  {Petersson}}, \bibinfo {author} {\bibfnamefont {M.}~\bibnamefont {Jung}},\
  and\ \bibinfo {author} {\bibfnamefont {J.~R.}\ \bibnamefont {Petta}},\
  }\bibfield  {title} {\bibinfo {title} {Field {{Tuning}} the {$g$} {{Factor}}
  in {{InAs Nanowire Double Quantum Dots}}},\ }\href
  {https://doi.org/10.1103/PhysRevLett.107.176811} {\bibfield  {journal}
  {\bibinfo  {journal} {Physical Review Letters}\ }\textbf {\bibinfo {volume}
  {107}},\ \bibinfo {pages} {176811} (\bibinfo {year} {2011})}\BibitemShut
  {NoStop}%
\end{thebibliography}%

\end{document}